\pdfoutput=1
\documentclass[10pt,twocolumn]{article}

\usepackage[utf8]{inputenc}
\usepackage[T1]{fontenc}
\usepackage{lmodern}
\usepackage{microtype}
\usepackage[margin=0.75in]{geometry}
\usepackage{amsmath,amssymb,amsfonts}
\usepackage[numbers,sort&compress]{natbib}
\usepackage{array}
\usepackage{booktabs}
\usepackage{graphicx}
\usepackage{hyperref}
\usepackage{url}
\usepackage{xcolor}
\usepackage{enumitem}
\usepackage{caption}
\usepackage{placeins}
\usepackage{multirow}
\usepackage{pdflscape}
\usepackage{bm}

\hypersetup{
    colorlinks=true,
    linkcolor=blue!70!black,
    citecolor=blue!70!black,
    urlcolor=blue!70!black,
    pdftitle={FlaxSpeaker: An Open-Source Speaker Verification Framework in JAX and Flax},
    pdfauthor={Quan Wang},
    pdfsubject={Open-Source Speaker Verification and Multi-Domain Representation Learning in JAX/Flax},
    pdfkeywords={speaker verification, speaker recognition, speaker diarization, JAX, Flax, Conformer, ERes2Net, multi-domain learning, ONNX, TFLite}
}

\newcommand{\codeidunderscore}{\textunderscore\penalty\exhyphenpenalty\hskip0pt\relax}
\DeclareRobustCommand{\codeid}[1]{{\ttfamily\let\_\codeidunderscore #1}}
\makeatletter
\renewcommand\section{\@startsection {section}{1}{\z@}%
                                   {-2.6ex \@plus -0.8ex \@minus -.2ex}%
                                   {1.4ex \@plus.2ex}%
                                   {\normalfont\large\bfseries\raggedright}}
\renewcommand\subsection{\@startsection{subsection}{2}{\z@}%
                                     {-2.0ex\@plus -0.6ex \@minus -.2ex}%
                                     {0.9ex \@plus .2ex}%
                                     {\normalfont\normalsize\bfseries\raggedright}}
\makeatother

\setlist[itemize]{label=$\bullet$}
\newcommand{\numModels}{44}
\newcommand{\numUnivTierOne}{19}
\newcommand{\numSingleTierOne}{25}
\newcommand{\numTotalModels}{61}
\newcommand{\numFlagshipModels}{17}

\newcommand{\trainTotalHours}{47.51}
\newcommand{\trainFlagshipWallHours}{88.17}
\newcommand{\trainFlagshipTpuHours}{687.07}

\newcommand{\allParamsMaxM}{77.05}

\newcommand{\univSmallLsOne}{13.47}

\newcommand{\univSmallPooledOne}{17.54}

\newcommand{\univSmallFinalLoss}{1.04}

\newcommand{\univSmallFinalLossFour}{1.0398}

\newcommand{\lsSmallPooledOne}{20.20}

\newcommand{\lsSmallFinalLossFour}{0.9906}

\newcommand{\lsArcCnOne}{21.80}

\newcommand{\lsCosLsOne}{8.03}

\newcommand{\univArcPooledOne}{14.80}

\newcommand{\univCosPooledOne}{13.94}

\newcommand{\univCosPooledThree}{9.67}

\newcommand{\univSpherePooledOne}{14.20}

\newcommand{\univContrastPooledOne}{16.56}

\newcommand{\univDrPooledOne}{19.43}

\newcommand{\univPfasPooledOne}{17.60}

\newcommand{\univLstmPooledOne}{19.14}

\newcommand{\univEcapaSPooledOne}{17.62}

\newcommand{\univResnetPooledOne}{16.79}

\newcommand{\flagEresParamsM}{31.83}

\newcommand{\flagEresPfasPooledOne}{2.96}

\newcommand{\flagEresPfasPooledThree}{1.73}

\newcommand{\flagVtwoParamsM}{36.32}

\newcommand{\flagXlParamsM}{64.38}

\newcommand{\flagXlDiarPfasParamsM}{77.05}

\newcommand{\flagXlAdaptParamsM}{64.38}

\newcommand{\flagshipSpks}{12,193}
\newcommand{\flagshipClasses}{36,579}

\newcommand{\sevenCorpSpks}{24,110}
\newcommand{\sevenCorpClasses}{72,330}

\newcommand{\sevenCorpItems}{7,435,874}
\newcommand{\sevenCorpShards}{212}
\newcommand{\diarSpks}{11,917}

\newcommand{\diarUtts}{772,690}

\newcommand{\diarShards}{67}

\newcommand{\flagConfVoxQmf}{2.46}

\newcommand{\flagConfCnMulti}{10.43}

\newcommand{\flagConfUttsM}{0.46}

\newcommand{\flagEcapaVoxQmf}{2.29}

\newcommand{\flagEcapaCnMulti}{10.82}

\newcommand{\flagResnetVoxQmf}{1.60}

\newcommand{\flagResnetCnMulti}{9.79}

\newcommand{\flagEresUttsM}{0.97}

\newcommand{\flagEresShards}{93}

\newcommand{\flagVtwoPfasCnQmf}{6.25}
\newcommand{\flagVtwoPfasCnDcf}{0.4002}
\newcommand{\flagVtwoPfasCnDcfQmf}{0.4681}
\newcommand{\flagVtwoPfasCnMulti}{5.82}
\newcommand{\flagVtwoPfasCnMultiDcf}{0.3347}

\newcommand{\flagXlVoxRaw}{0.44}
\newcommand{\flagXlVoxRawLo}{0.38}
\newcommand{\flagXlVoxRawHi}{0.51}
\newcommand{\flagXlVoxQmf}{0.40}
\newcommand{\flagXlVoxQmfLo}{0.33}
\newcommand{\flagXlVoxQmfHi}{0.47}
\newcommand{\flagXlVoxDcf}{0.0510}
\newcommand{\flagXlVoxDcfQmf}{0.0556}

\newcommand{\flagXlCnDcf}{0.3770}
\newcommand{\flagXlCnDcfQmf}{0.4275}

\newcommand{\flagXlCnMultiDcf}{0.3277}

\newcommand{\flagXlLsQmf}{0.34}

\newcommand{\flagXlLsMulti}{0.13}

\newcommand{\flagXlUttsM}{1.71}

\newcommand{\flagXlShards}{145}

\newcommand{\flagXlDiarVoxQmf}{0.52}

\newcommand{\flagXlDiarCnMulti}{6.48}

\newcommand{\flagXlDiarPfasVoxQmf}{0.48}

\newcommand{\flagXlDiarPfasCnMulti}{6.00}

\newcommand{\flagXlAdaptVoxRaw}{0.47}

\newcommand{\flagXlAdaptVoxQmf}{0.39}

\newcommand{\flagXlAdaptVoxDcf}{0.0447}

\newcommand{\flagXlAdaptUttsM}{2.48}

\newcommand{\flagDrVoxQmf}{2.36}

\newcommand{\fusionSixHybCnQmf}{5.67}

\newcommand{\fusionSixMeCnMulti}{5.60}

\newcommand{\zsVtwoPfasMacroWsQmf}{6.08}

\newcommand{\zsXlFisherWsQmf}{5.90}

\newcommand{\zsXlCallhomeWsQmf}{7.75}

\newcommand{\zsXlMacroWsQmf}{7.14}

\newcommand{\zsXlMacroShortQmf}{10.90}

\newcommand{\flagXlDiarFisherWsQmf}{1.24}

\newcommand{\flagXlDiarCallhomeWsQmf}{2.43}

\newcommand{\flagXlDiarAmiWsQmf}{6.36}

\newcommand{\flagXlDiarMacroWsQmf}{5.03}

\newcommand{\flagXlDiarPfasFisherWsQmf}{1.15}
\newcommand{\flagXlDiarPfasFisherStdQmf}{0.74}

\newcommand{\flagXlDiarPfasCallhomeWsQmf}{2.32}

\newcommand{\flagXlDiarPfasMacroWsQmf}{3.93}

\newcommand{\flagXlDiarPfasMacroStdQmf}{4.96}

\newcommand{\flagXlDiarPfasMacroShortQmf}{5.98}

\newcommand{\flagXlAdaptFisherWsQmf}{1.31}
\newcommand{\flagXlAdaptFisherStdQmf}{0.93}

\newcommand{\flagXlAdaptAmiWsQmf}{5.40}

\newcommand{\flagXlAdaptMacroWsQmf}{4.51}

\newcommand{\vZeroBaseVoxRaw}{1.20}
\newcommand{\vZeroBaseVoxQmf}{1.07}
\newcommand{\vZeroBaseCnMulti}{6.47}

\newcommand{\vZeroBaseValOne}{3.83}

\newcommand{\vZeroMedoidCnMulti}{8.49}
\newcommand{\vZeroMedoidLoss}{16.30}

\newcommand{\vZeroKeepSwaVoxRaw}{1.07}
\newcommand{\vZeroKeepSwaVoxQmf}{0.99}

\newcommand{\vZeroKeepSwaLoss}{4.26}
\newcommand{\vZeroKeepSwaValOne}{4.10}

\newcommand{\vZeroInterShortVoxQmf}{1.07}

\newcommand{\lhVtwoCleanVal}{3.33}
\newcommand{\lhVtwoCleanValComp}{3.07}

\newcommand{\lhVtwoCleanVoxQmf}{0.55}
\newcommand{\lhVtwoCleanCnMulti}{6.42}
\newcommand{\lhVtwoCleanLsQmf}{0.47}
\newcommand{\lhVtwoInterVal}{3.27}
\newcommand{\lhVtwoInterValComp}{2.87}

\newcommand{\lhVtwoInterVoxQmf}{0.58}
\newcommand{\lhVtwoInterCnMulti}{6.68}
\newcommand{\lhVtwoInterLsQmf}{0.45}
\newcommand{\lhXlCleanVal}{4.83}
\newcommand{\lhXlCleanValComp}{4.02}
\newcommand{\lhXlCleanLoss}{1.01}
\newcommand{\lhXlCleanVoxRaw}{0.59}
\newcommand{\lhXlCleanVoxQmf}{0.47}
\newcommand{\lhXlCleanCnMulti}{7.15}

\newcommand{\lhXlInterVal}{3.40}
\newcommand{\lhXlInterValComp}{3.23}
\newcommand{\lhXlInterLoss}{1.62}
\newcommand{\lhXlInterVoxRaw}{0.44}
\newcommand{\lhXlInterVoxQmf}{0.40}
\newcommand{\lhXlInterCnMulti}{7.06}

\newcommand{\ablEresSgdVoxQmf}{1.61}

\newcommand{\ablEresAdamVoxQmf}{1.90}

\newcommand{\ablEresNoConfVoxQmf}{1.85}

\newcommand{\pfasSweepNumCands}{16}
\newcommand{\pfasSweepWarmup}{250}
\newcommand{\pfasSweepJoint}{150}
\newcommand{\pfasSweepSteps}{400}

\newcommand{\pfasWinnerValComp}{12.17}
\newcommand{\pfasRankFourComp}{13.17}
\newcommand{\pfasRankSevenComp}{13.47}

\newcommand{\numMatchedPairs}{19}

\newcommand{\univWinsPooledOne}{19}

\newcommand{\univGainPooledOneMin}{0.92}
\newcommand{\univGainPooledOneMax}{3.71}

\newcommand{\voxSubsetTrials}{2,500}

\newcommand{\voxSubsetTargetPct}{71.6}

\newcommand{\voxSubsetVadDb}{26}

\newcommand{\spearmanPooledVox}{0.59}
\newcommand{\spearmanPooledVoxP}{2.7\times10^{-5}}

\newcommand{\spearmanAllPooledVox}{0.84}
\newcommand{\spearmanAllPooledVoxP}{5.2\times10^{-17}}

\newcommand{\mixZeroPooledOne}{18.98}

\newcommand{\mixZeroPooledThree}{15.27}

\newcommand{\mixDefaultPooledOne}{17.54}

\newcommand{\mixDefaultPooledThree}{13.87}

\newcommand{\mixOnePooledOne}{17.44}

\newcommand{\mixOnePooledThree}{13.27}

\newcommand{\xsPurePooledOne}{18.80}

\newcommand{\xsBlendPooledOne}{18.61}

\newcommand{\pfasMlpAnchorPooledOne}{17.60}

\newcommand{\pfasMlpNoAnchorPooledOne}{19.15}

\newcommand{\vlVarShortPooledOne}{23.44}

\newcommand{\vlFixedShortPooledOne}{23.69}

\newcommand{\ownFourPooledOne}{24.25}

\newcommand{\ownFortySixPooledOne}{17.54}

\newcommand{\mambaUnivUniPooledOne}{19.57}

\newcommand{\mambaUnivUniPooledThree}{16.57}

\newcommand{\mambaUnivBiPooledOne}{18.94}

\newcommand{\mambaUnivBiPooledThree}{15.83}

\newcommand{\ecapaLnBeforePooledOne}{18.32}

\newcommand{\ecapaLnBeforePooledThree}{15.30}

\newcommand{\ecapaLnAfterPooledOne}{17.62}

\newcommand{\ecapaLnAfterPooledThree}{14.07}
\newcommand{\vadDefaultLsOne}{13.47}

\newcommand{\vadDefaultPooledOne}{17.54}

\newcommand{\vadNoAgcLsOne}{8.27}

\newcommand{\vadNoAgcPooledOne}{15.46}

\newcommand{\vadTwentyNoAgcLsOne}{7.87}

\newcommand{\vadTwentyNoAgcPooledOne}{16.16}

\newcommand{\pfGePooledOne}{30.52}

\newcommand{\pfGePooledThree}{29.13}

\newcommand{\pfDrPooledOne}{18.30}

\newcommand{\pfDrPooledThree}{14.07}

\newcommand{\pfAtpPooledOne}{18.98}

\newcommand{\pfPfasPooledOne}{23.02}

\newcommand{\fpTotal}{61}

\newcommand{\fpNumVariableExact}{44}
\newcommand{\fpNumVariableApprox}{16}
\newcommand{\fpNumBothApprox}{1}

\newcommand{\numTflite}{34}
\newcommand{\numExportedModels}{17}

\newcommand{\tfliteRatioMin}{3.44}
\newcommand{\tfliteRatioMax}{3.94}

\newcommand{\tfliteWindowFrames}{180}
\newcommand{\tfliteWindowSec}{1.8}

\newcommand{\tfliteCosMeanMin}{0.999187}
\newcommand{\tfliteCosMeanMax}{0.999988}

\newcommand{\tfliteEerDeltaMax}{0.14}

\newcommand{\univSeedPooledOneStd}{0.05}

\newcommand{\ecapaSeedPooledOneStd}{0.29}

\newcommand{\lsSeedPooledOneStd}{0.41}

\newcommand{\matchedUtts}{5,788}
\newcommand{\matchedSpeakers}{381}

\newcommand{\matchedTwentyFourPooledOne}{16.32}

\newcommand{\matchedGainPooledOne}{3.88}
\newcommand{\matchedFortySixLsOne}{7.83}

\newcommand{\matchedFortySixPooledOne}{15.29}

\newcommand{\vNineDerNumModels}{11}

\newcommand{\derEcapaMacroAuto}{8.94}

\newcommand{\derXlZsMacroAuto}{5.67}

\newcommand{\derXlAdaptCh}{1.35}
\newcommand{\derXlAdaptFi}{0.49}
\newcommand{\derXlAdaptAmi}{1.48}
\newcommand{\derXlAdaptIcsi}{5.14}
\newcommand{\derXlAdaptMacroAuto}{2.12}

\newcommand{\derBaseDiarMacroAuto}{3.22}

\newcommand{\derXlVoxTwoFi}{0.44}

\newcommand{\derXlVoxTwoMacroAuto}{2.72}

\newcommand{\vNineOnnxNumModels}{6}
\newcommand{\vNineCalibNumModels}{11}

\newcommand{\edgeVtwoDiarOnnxFpEer}{0.63}
\newcommand{\edgeVtwoDiarOnnxIntEer}{0.65}

\newcommand{\edgeVtwoDiarOnnxIntMB}{36.70}

\newcommand{\edgeXlOnnxFpEer}{0.44}
\newcommand{\edgeXlOnnxIntEer}{0.46}

\newcommand{\edgeXlOnnxIntMB}{63.89}
\newcommand{\edgeXlTflMwFpEer}{0.59}
\newcommand{\edgeXlTflMwIntEer}{0.60}
\newcommand{\edgeXlTflSwFpEer}{1.67}
\newcommand{\edgeXlCalibQmfEer}{0.39}
\newcommand{\edgeXlAdaptOnnxFpEer}{0.47}
\newcommand{\edgeXlAdaptOnnxIntEer}{0.49}

\newcommand{\edgeXlAdaptTflMwFpEer}{0.69}
\newcommand{\edgeXlAdaptTflMwIntEer}{0.68}
\newcommand{\edgeXlAdaptTflSwFpEer}{1.58}
\newcommand{\edgeXlAdaptCalibQmfEer}{0.39}
\newcommand{\edgeBaseDiarOnnxFpEer}{1.12}
\newcommand{\edgeBaseDiarOnnxIntEer}{1.14}

\newcommand{\edgeBaseDiarOnnxIntMB}{8.20}
\newcommand{\edgeBaseDiarTflMwFpEer}{1.41}
\newcommand{\edgeBaseDiarTflMwIntEer}{1.42}
\newcommand{\edgeBaseDiarTflSwFpEer}{2.73}
\newcommand{\edgeBaseDiarCalibQmfEer}{0.96}
\newcommand{\edgeXlVoxTwoCalibQmfEer}{0.75}
\newcommand{\flagBaseDiarParamsM}{7.25}

\newcommand{\flagBaseDiarVoxRaw}{1.12}
\newcommand{\flagBaseDiarVoxQmf}{0.98}

\newcommand{\flagBaseDiarCnMulti}{6.78}

\newcommand{\flagBaseDiarVoxORaw}{1.12}

\newcommand{\flagBaseDiarVoxEAsn}{1.28}

\newcommand{\flagBaseDiarVoxHRaw}{2.30}

\newcommand{\flagXlVoxTwoParamsM}{64.38}

\newcommand{\flagXlVoxTwoVoxRaw}{0.87}
\newcommand{\flagXlVoxTwoVoxQmf}{0.74}

\newcommand{\flagXlVoxTwoCnMulti}{6.26}

\newcommand{\flagXlVoxTwoVoxORaw}{0.87}

\newcommand{\flagXlVoxTwoVoxEAsn}{0.97}

\newcommand{\flagXlVoxTwoVoxHRaw}{1.76}

\newcommand{\sig}{\sigma}            
\newcommand{\ind}{m}                 
\newcommand{\EER}{\mathrm{EER}}
\newcommand{\minDCF}{\mathrm{minDCF}}
\newcommand{\pct}{\%}

\title{\textbf{FlaxSpeaker: An Open-Source Speaker Verification Framework in JAX and Flax}}

\author{\textbf{Quan Wang}}

\date{}

\begin{document}

\maketitle

\begin{abstract}
FlaxSpeaker is an open-source JAX/Flax framework for speaker verification and diarization offering seven padding-mask-invariant backbones, ten pooling heads, ten objectives, four scorers, \texttt{jax.pmap} training, spectral diarization, bundled zero-Vox1 calibration, multi-window TFLite, and zero-JAX dynamic ONNX deployment. To serve read speech, interviews, multi-genre Chinese, 8\,kHz telephone calls, and multi-party meetings from unified encoders, we introduce SimAM-ERes2Conformer---pairing a 2-D multi-scale CNN stem with global Conformer blocks and Context-ATP---alongside Hybrid-PFAS and two-phase Classifier-Aligned Continual Adaptation. Trained from scratch across up to \sevenCorpSpks{} speakers (2.48\,M utterances, seven public corpora), XL-Diar-Adapt (\flagXlAdaptParamsM\,M) achieves \flagXlAdaptVoxQmf\pct{} EER (\flagXlAdaptVoxRaw\pct{} raw) on VoxCeleb1-O and \derXlAdaptMacroAuto\pct{} 4-corpus Auto-$K$ NIST DER across 59 recordings (16.83\,h; $4.2\times$ lower than ECAPA-c1024), while Hybrid-PFAS reaches \flagVtwoPfasCnMulti\pct{} CN-Celeb-E Multi-Enroll and \flagXlDiarPfasMacroWsQmf\pct{} diarization SV EER. Under strict zero-VoxCeleb1 training (1.17\,M VoxCeleb1-O/E/H trials), XL-Vox2-Diar (\flagXlVoxTwoParamsM\,M) reaches \flagXlVoxTwoVoxQmf\pct/\flagXlVoxTwoVoxEAsn\pct/\flagXlVoxTwoVoxHRaw\pct{} EER (\flagXlVoxTwoCnMulti\pct{} CN-Celeb-E, \derXlVoxTwoMacroAuto\pct{} DER) and compact Base-Diar (\flagBaseDiarParamsM\,M) reaches \flagBaseDiarVoxQmf\pct/\flagBaseDiarVoxEAsn\pct/\flagBaseDiarVoxHRaw\pct{} EER, \derBaseDiarMacroAuto\pct{} DER, and \edgeBaseDiarOnnxIntEer\pct{} in an \edgeBaseDiarOnnxIntMB\,MB INT8 ONNX binary. Dynamic ONNX matches JAX ($\cos{=}1.000000$), multi-window TFLite cuts TFLite EER by $2.2$--$2.8\times$, and multi-domain training beats single-domain specialists in all \univWinsPooledOne/\numMatchedPairs{} controlled pairs.
\end{abstract}

\vspace{0.25em}
{\raggedright\footnotesize
\noindent\textbf{Code:} \url{https://github.com/wq2012/FlaxSpeaker}\\
\textbf{PyPI:} \url{https://pypi.org/project/flaxspeaker/}\\
\textbf{Flagship models (6):} \url{https://huggingface.co/collections/wq2012/flaxspeaker}\\
\textbf{Ablation models (55):} \url{https://huggingface.co/collections/wq2012/flaxspeaker-ablation-zoo}\par}

\section{Introduction}
\label{sec:intro}

Speaker verification---determining whether an enrollment recording and a test recording come from the same speaker---underpins voice authentication, personalized speech interfaces, and speaker diarization \cite{variani2014dvectors,snyder2018xvectors,wan2018generalized,desplanques2020ecapa}. While JAX \cite{bradbury2018jax} and Flax \cite{heek2024flax} have become standard tools for functional, \texttt{jit}-compiled accelerator workloads, major open-source speaker verification toolkits remain PyTorch-based \cite{ravanelli2021speechbrain,wang2023wespeaker,chen2023threedspeaker,jung2024espnetspk,kuchaiev2019nemo,bredin2020pyannote}. Moreover, several widely cited speaker and language recognition methods---generalized end-to-end (GE2E) loss \cite{wan2018generalized}, decision residual networks with extended-set softmax (Dr-Vectors) \cite{pelecanos2021dr}, attentive temporal pooling (ATP) \cite{wang2022attentive}, and parameter-free attentive scoring (PFAS) \cite{pelecanos2022parameter}---lack a unified public reference implementation, and standard speaker encoders trained solely on wideband interviews and audiobooks degrade sharply on narrowband telephone and reverberant multi-party diarization turns \cite{cieri2004fisher,carletta2005ami}.

\textbf{FlaxSpeaker} (\texttt{v0.9}) addresses these gaps through an Apache-2.0 JAX/Flax toolkit and a \numTotalModels-checkpoint model zoo trained entirely from scratch on public speech corpora. Rather than maintaining separate domain-specific encoders for read English, in-the-wild interviews, multi-genre Chinese, and conversational diarization, we target \emph{universal multi-domain speaker recognition}: serving diverse acoustic conditions and languages from unified shared models. Our main contributions are:
\begin{enumerate}[leftmargin=*,nosep,label=(\arabic*)]
    \item \textbf{Universal SimAM-ERes2Conformer, Hybrid-PFAS, 7-corpus diarization \& strict zero-Vox1 flagships:} Across \numFlagshipModels{} full-data flagships (up to \sevenCorpSpks{} speakers), \texttt{XL-Diar-Adapt} (\flagXlAdaptParamsM\,M) reaches \textbf{\flagXlAdaptVoxQmf\pct{} EER} on VoxCeleb1-O and \textbf{\derXlAdaptMacroAuto\pct{} 4-corpus Macro Auto-$K$ NIST DER}, \texttt{XL-Diar-PFAS} (\flagXlDiarPfasParamsM\,M) reaches \textbf{\flagXlDiarPfasMacroWsQmf\pct{} 4-corpus diarization WS QMF EER}, \texttt{V2-PFAS} reaches \textbf{\flagVtwoPfasCnMulti\pct{}} CN-Celeb-E multi-enrollment EER, and two strict zero-VoxCeleb1 flagships ($22{,}929$ speakers, zero VoxCeleb1 exposure)---full-scale \texttt{XL-Vox2-Diar} (\flagXlVoxTwoParamsM\,M) and compact edge \texttt{Base-Diar} (\flagBaseDiarParamsM\,M)---benchmark strictly zero-shot across all $1{,}168{,}323$ \textbf{VoxCeleb1-O / E / H} trials (\textbf{\flagXlVoxTwoVoxQmf\pct{} / \flagXlVoxTwoVoxEAsn\pct{} / \flagXlVoxTwoVoxHRaw\pct} and \textbf{\flagBaseDiarVoxQmf\pct{} / \flagBaseDiarVoxEAsn\pct{} / \flagBaseDiarVoxHRaw\pct}; Sections~\ref{sec:eval_flagships}--\ref{sec:eval_diarization}).
    \item \textbf{Production-ready JAX/Flax toolkit, CLI, recipes \& end-to-end diarization:} Seven mask-invariant backbones, ten pooling heads, ten objectives, four scorers, RTTM/CTM/JSONL overlap-subtracted turn extraction (\codeid{flaxspeaker.diarization\_prep}), end-to-end adaptive spectral speaker diarization with NIST RTTM/DER evaluation (\codeid{flaxspeaker.diarization}), a unified \codeid{flaxspeaker} CLI and \codeid{Trainer} with WeSpeaker-style \codeid{recipes/}, and zero-config bundled AS-Norm + pure-NumPy QMF calibration (\vNineCalibNumModels{} flagships; Section~\ref{sec:arch}).
    \item \textbf{Controlled \numModels-model multi-domain benchmark:} Across \numModels{} CPU-trained checkpoints ($\le 381$ speakers), universal multi-domain training beats single-domain specialists in all \univWinsPooledOne/\numMatchedPairs{} augmentation-matched shard pairs by \univGainPooledOneMin--\univGainPooledOneMax{} percentage points, as well as by \matchedGainPooledOne{} percentage points in a matched-utterance control (Section~\ref{sec:eval_controlled}).
    \item \textbf{Zero-JAX dynamic ONNX and multi-window TFLite deployment:} Alongside clean-room \codeid{pure\_paper\_mode=True} presets (Appendix~\ref{app:codebase}), true dynamic-length $(B,T,80)$ ONNX export (\codeid{ONNXSpeakerRunner}) matches full-sequence JAX to $\cos{=}1.000000$ (\textbf{\edgeXlOnnxFpEer\pct{} FP32 / \edgeXlOnnxIntEer\pct{} INT8} on \texttt{XL}; \textbf{\edgeBaseDiarOnnxFpEer\pct{} / \edgeBaseDiarOnnxIntEer\pct{}} at \edgeBaseDiarOnnxIntMB\,MB on \texttt{Base-Diar}), while overlapping multi-window TFLite cuts fixed-window TFLite EER by $2.2$--$2.8\times$ (\edgeXlTflSwFpEer\pct{} $\to$ \edgeXlTflMwFpEer\pct/\edgeXlTflMwIntEer\pct; Section~\ref{sec:eval_tflite}).
\end{enumerate}

\section{Related Work}
\label{sec:related}
PyTorch ecosystems including SpeechBrain \cite{ravanelli2021speechbrain}, WeSpeaker \cite{wang2023wespeaker}, 3D-Speaker \cite{chen2023threedspeaker}, ESPnet-SPK \cite{jung2024espnetspk}, NeMo \cite{kuchaiev2019nemo}, and pyannote.audio \cite{bredin2020pyannote} provide strong single-corpus baselines on VoxCeleb2 \cite{chung2018voxceleb2} or CN-Celeb \cite{fan2020cnceleb,li2022cnceleb}, spanning 1-D TDNNs such as ECAPA-TDNN \cite{desplanques2020ecapa} and CAM++ \cite{wang2023campp}, MFA-Conformer \cite{zhang2022mfaconformer}, 2-D ResNets \cite{he2016deep,wang2023wespeaker}, and ERes2Net/ERes2NetV2 \cite{gao2021res2net,chen2023eres2net,chen2024eres2netv2}, alongside self-supervised frontends such as WavLM \cite{chen2022wavlm}. FlaxSpeaker complements these frameworks with (i) a pure functional JAX/Flax implementation supporting native non-XLA \texttt{jax2tf} TFLite conversion \cite{jax2tf}, (ii) clean-room implementations of GE2E \cite{wan2018generalized}, Dr-Vectors \cite{pelecanos2021dr}, ATP \cite{wang2022attentive}, and PFAS \cite{pelecanos2022parameter}, and (iii) a universal multi-domain hybrid encoder (\texttt{SimAM-ERes2Conformer}) combining Attentional Feature Fusion (AFF) \cite{dai2021attentional}, parameter-free SimAM \cite{yang2021simam,qin2022simam}, 2-D frequency-wise Squeeze-and-Excitation (\texttt{2D-fwSE}) \cite{hu2018squeeze,thienpondt2021fwse}, Rotary Position Embedding (RoPE) + QK-RMSNorm Conformers \cite{gulati2020conformer,vaswani2017attention,su2024roformer,henry2020qknorm,zhang2019rmsnorm,touvron2021layerscale}, Mamba state-space models \cite{gu2023mamba}, attentive statistics pooling \cite{cai2018sap,okabe2018attentive}, Inter-TopK Sub-Center ArcFace \cite{deng2019arcface,deng2020subcenter,zhao2022intertopk,wang2018cosface,liu2017sphereface,schroff2015facenet}, Stochastic Weight Averaging (SWA) \cite{izmailov2018swa,loshchilov2019adamw}, and LMFT/QMF score calibration \cite{thienpondt2021idlab,matejka2017analysis}.

\begin{figure*}[t]
    \centering
    \includegraphics[width=0.98\textwidth]{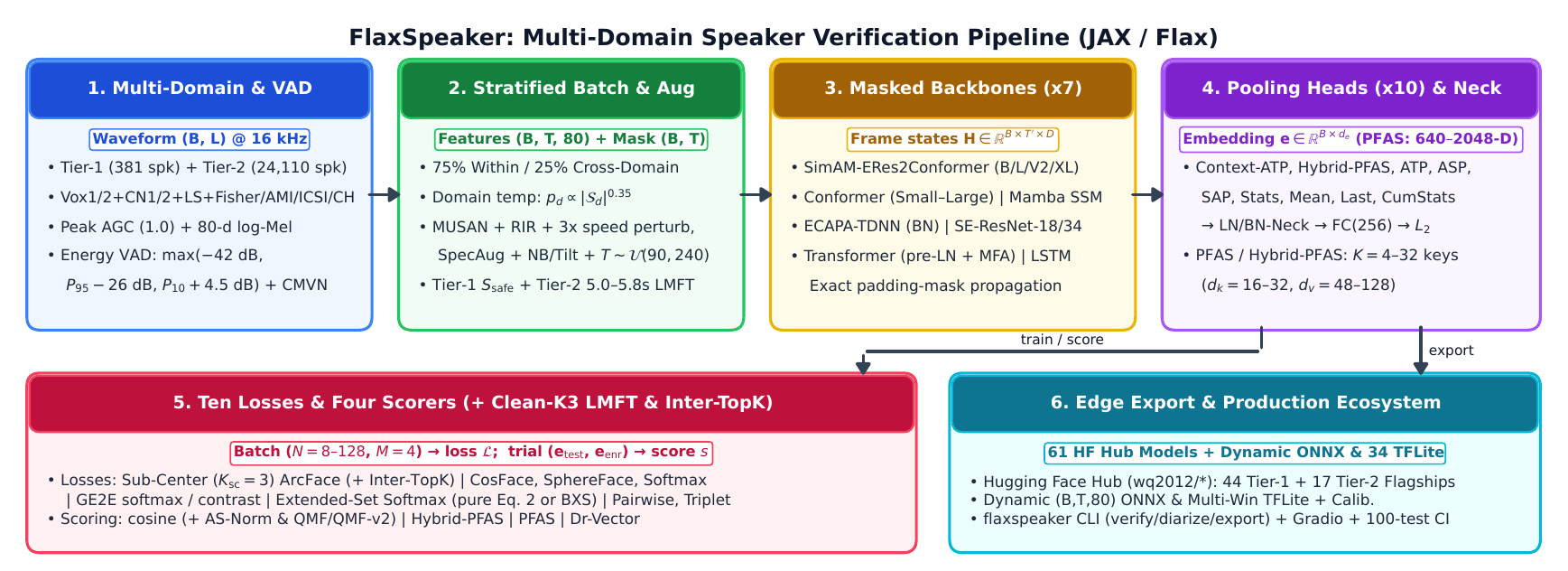}
    \caption{Overview of \textbf{FlaxSpeaker} (\texttt{v0.9}): (1) 16\,kHz multi-corpus \& overlap-subtracted diarization ingestion with adaptive energy VAD and 80-D log-Mel + CMVN; (2) domain-balanced stratified batching with variable-length masked crops and MUSAN/RIR/SpecAugment; (3) seven mask-invariant sequence backbones led by \texttt{SimAM-ERes2Conformer} (\texttt{Base-7.25M}/\texttt{Large}/\texttt{V2}/\texttt{XL}); (4) ten pooling heads including \texttt{Context-ATP} and \texttt{Hybrid-PFAS}; (5) ten objectives and four scorers with Clean-$K_{\text{sc}}{=}3$ LMFT, Inter-TopK, AS-Norm, and bundled QMF calibration; and (6) dynamic ONNX, multi-window TFLite, end-to-end diarization, and CLI deployment across \numTotalModels{} Hugging Face checkpoints.}
    \label{fig:architecture}
\end{figure*}

\section{System Architecture}
\label{sec:arch}

Figure~\ref{fig:architecture} illustrates the six-stage pipeline. Every experiment is governed by a validated \texttt{ExperimentConfig}; full module mappings, source-paper deviations, and configuration flags appear in Appendices~\ref{app:codebase}--\ref{app:flags}.

\subsection{Audio Frontend, Augmentation, and Multi-Domain Sampling}
\label{sec:frontend}
Given a 16\,kHz waveform, \texttt{AudioFrontend} optionally applies peak automatic gain control (AGC), extracts $F{=}80$ natural-log Mel filterbank frames (25\,ms Hann window, 10\,ms hop), and filters silence using an adaptive energy voice activity detection (VAD) threshold over frame log-RMS energies $E = (E_1, \dots, E_T)$ in dB,
\begin{equation}
    \label{eq:vad_thresh}
    \tau_{\text{VAD}} = \max\!\big(-42,\; P_{95}(E) - 26,\; P_{10}(E) + 4.5\big)\ \text{dB},
\end{equation}
where $P_q(E)$ denotes the $q$-th percentile of $E$, followed by hangover smoothing and utterance-level cepstral mean normalization (CMVN). Training batches sample variable-length crops of $T$ frames paired with a binary frame validity mask $\ind_t \in \{0,1\}$.

All \numTotalModels{} released Tier-1 (\codeid{controlled\_v050}) and Tier-2 (\codeid{universal\_full} / \codeid{diar\_full\_v080}) checkpoints train from memory-mapped \texttt{float16} \texttt{ShardedFeatureStore} shards containing clean speech plus offline additive MUSAN noise, music, and babble \cite{snyder2015musan}, simulated room impulse responses (RIRs) \cite{ko2017rir}, and 3-way speed perturbation ($\{0.9, 1.0, 1.1\}\times$ for angular-margin classifiers, expanding \flagshipSpks{} 3-corpus speakers to \flagshipClasses{} classes and \sevenCorpSpks{} 7-corpus speakers to \sevenCorpClasses{} classes), combined with online SpecAugment \cite{park2019specaugment}. To ingest multi-speaker diarization corpora (\codeid{flaxspeaker.diarization\_prep}), \codeid{extract\_clean\_speaker\_segments} parses RTTM/CTM/JSONL speaker turns, subtracts any multi-speaker overlap interval expanded symmetrically by an overlap collar ($0.10$\,s), merges intra-turn same-speaker pauses $\le 0.30$\,s, and resamples narrowband 8\,kHz recordings to 16\,kHz via polyphase filtering. For lightweight un-sharded \texttt{FeatureCache} runs (\texttt{sharded\_cache\_dir = ""}), the trainer applies online feature-domain noise (SNR 12--20\,dB) or SpecAugment. Across multiple corpora, speaker IDs are domain-prefixed: Tier-1 samples domains via $p_d \propto |\mathcal{S}_d|^{\alpha_{\text{dom}}}$ ($\alpha_{\text{dom}}{=}0.35$) with within-domain batch probability $p_{\text{within}}{=}0.75$, whereas Tier-2's \texttt{WindowedMultiDomainSampler} uses explicit corpus weights---$(0.52, 0.36, 0.12)$ over VoxCeleb, CN-Celeb, and LibriSpeech on 3-corpus \texttt{ERes2Conformer} runs, $(0.33, 0.24, 0.08, 0.20, 0.15)$ when adding telephone (Fisher/CallHome) and meeting (AMI/ICSI) shards---and pure within-domain metric episodes ($p_{\text{within}}{=}1.0$).

\subsection{Sequence Backbones and SimAM-ERes2Conformer}
\label{sec:backbones}
All seven backbones map masked Mel inputs $(\mathbf{X}, \mathbf{\ind})$ with $\mathbf{X} \in \mathbb{R}^{B \times T \times F}$ and $\mathbf{\ind} \in \{0,1\}^{B \times T}$ to frame representations $(\mathbf{H}, \mathbf{\ind}')$ with $\mathbf{H} \in \mathbb{R}^{B \times T' \times D}$ and subsampled mask $\mathbf{\ind}' \in \{0,1\}^{B \times T'}$, zeroing padded frames at every normalization, convolution, recurrence, and attention layer:
\begin{itemize}[leftmargin=*,nosep]
    \item \textbf{SimAM-ERes2Conformer} (\flagBaseDiarParamsM\,M in \texttt{Base}, \flagEresParamsM\,M in \texttt{Large}, \flagVtwoParamsM\,M in \texttt{V2-Large}, \flagXlParamsM\,M in \texttt{XL}; key \texttt{eres2conformer}): Unites local 2-D harmonic shift-equivariance with global utterance self-attention while remaining exportable to pure-builtin TFLite and dynamic ONNX. A stride-$(1,2)$ 2-D Conv+BN stem feeds four stages ($(3,4,6,3)$ at $C_0{=}32$ in \texttt{Base}, $C_0{=}64$ in \texttt{Large}/\texttt{V2-Large}; $(3,4,8,3)$ at $C_0{=}80$ in \texttt{XL}; width $2.0\times$, scale $4$) with $(\text{time}, \text{freq})$ strides $[(1,1), (1,2), (2,2), (2,2)]$, yielding $T' = \lceil T/4 \rceil$ and $16\times$ frequency reduction ($F{=}80 \to 5$). Each block integrates multi-scale \texttt{SERes2Net} branches \cite{chen2023eres2net,chen2024eres2netv2}, AFF \cite{dai2021attentional}, and parameter-free 3-D SimAM \cite{yang2021simam,qin2022simam}. Whereas \texttt{Large} uses 1-D channel SE, 2-stage MFA (Stages $3{+}4$), and 2 Conformer blocks, \texttt{Base}, \texttt{V2-Large}, and \texttt{XL} integrate padding-invariant \texttt{2D-fwSE} \cite{thienpondt2021fwse}, 3-stage MFA (Stages $2{+}3{+}4$) \cite{zhang2022mfaconformer}, and 2--4 Macaron Conformer blocks ($256$--$640$\,D) with RoPE \cite{su2024roformer}, QK-RMSNorm \cite{henry2020qknorm,zhang2019rmsnorm}, BatchNorm depthwise conv ($k{=}15$), and LayerScale \cite{touvron2021layerscale}.
    \item \textbf{Reference Backbones}: We also provide 2-D \textbf{SE-ResNet-18/34} \cite{he2016deep,hu2018squeeze}, 1-D \textbf{ECAPA-TDNN} with running-statistics \texttt{BatchNorm} after activation \cite{desplanques2020ecapa}, \textbf{Conformer} \cite{gulati2020conformer}, \textbf{Transformer} \cite{vaswani2017attention}, linear-time \textbf{Mamba} state-space encoders via \texttt{jax.lax.associative\_scan} \cite{gu2023mamba}, and mask-aware uni-/bidirectional \textbf{LSTM}s \cite{hochreiter1997long} across \texttt{tiny}, \texttt{small}, \texttt{base}, \texttt{large}, and \texttt{xl} presets.
\end{itemize}

\subsection{Temporal Pooling Heads}
\label{sec:pooling}
Alongside \texttt{mean}, \texttt{last}, \texttt{stats}, \texttt{sap} \cite{cai2018sap}, \texttt{asp} \cite{okabe2018attentive}, and causal \texttt{cumulative\_stats}, we highlight four attentive heads over encoder frames $h_t \in \mathbb{R}^D$ ($t \in \{1,\dots,T'\}$):

\paragraph{ATP and Context-ATP (\texttt{catp}).} Extending sigmoid attentive temporal pooling \cite{wang2022attentive}, multi-head subspace ATP partitions $h_t = [h_t^{(1)}; \dots; h_t^{(N_h)}]$ into $N_h$ channel subspaces ($N_h \mid D$, $h_t^{(r)} \in \mathbb{R}^{D/N_h}$) and maps $h_t$ via $z_t = \tanh(W_1 h_t + b_1)$ with $W_1 \in \mathbb{R}^{d_a \times D}$ ($z_t = h_t$ when $d_a{=}0$) to subspace gates $r \in \{1,\dots,N_h\}$:
\begin{equation}
    \label{eq:atp_weights}
    \begin{aligned}
        u_{t,r} &= \ind'_t\big(\sig(w_{2,r}^\top z_t + b_{2,r}) + \epsilon\big), \\
        a_{t,r} &= \frac{u_{t,r}}{\max\!\big(\sum_{\tau=1}^{T'} u_{\tau,r},\, \epsilon\big)},
    \end{aligned}
\end{equation}
\begin{equation}
    \label{eq:atp_stats}
    \begin{aligned}
        \mu_r &= \sum_{t=1}^{T'} a_{t,r}\, h_t^{(r)}, \\
        \varsigma_r &= \sqrt{\max\!\Big(\sum_{t=1}^{T'} a_{t,r}\,\big(h_t^{(r)}\big)^{\odot 2} - \mu_r^{\odot 2},\, \epsilon\Big)}.
    \end{aligned}
\end{equation}
Setting $d_a{=}0, N_h{=}1$ recovers the exact form of \cite{wang2022attentive}. \textbf{Context-ATP (\texttt{catp})} conditions $N_h{=}16$ gates on utterance-level masked unweighted mean and standard deviation $[h_t;\,\bar{\mu};\,\bar{\varsigma}]$ \cite{desplanques2020ecapa} before projecting $[\mu_1, \dots, \mu_{N_h};\, \varsigma_1, \dots, \varsigma_{N_h}] \in \mathbb{R}^{2D}$ through a \texttt{BatchNorm} neck \cite{luo2019bnneck} into $d_e{=}256$.

\paragraph{PFAS and Hybrid-PFAS (\texttt{hybrid\_pfas}).} PFAS \cite{pelecanos2022parameter} maps an utterance to $K$ $L_2$-normalized keys $\hat{k}_i \in \mathbb{R}^{d_k}$ and globally normalized values $v_i \in \mathbb{R}^{d_v}$, supporting both the paper's \texttt{atp\_ffn} projection and our frame-attentive \textbf{PFAS-SN} head ($v_i = v_{\text{global}} + 0.25\,v_{\text{local},i}$). \textbf{Hybrid-PFAS} concatenates the frozen $256$-D \texttt{Context-ATP} cosine embedding ($e_{:256}$) with an episodic $8$-key PFAS-SN tail ($e_{256:}$) trained atop a frozen angular-margin trunk, scoring trials via $s_{\text{hyb}} = (1-\alpha_{\text{hyb}})\langle \hat{e}_{\text{test}}, \hat{e}_{\text{enr}} \rangle + \alpha_{\text{hyb}}\,s_{\text{PFAS}}(\text{test}, \text{enr})$.

\subsection{Training Objectives, Scoring, and Calibration}
\label{sec:losses}
\paragraph{Sub-Center ArcFace, Inter-TopK, and Clean-$K_{\text{sc}}{=}3$ LMFT.} FlaxSpeaker implements ten training objectives: \texttt{arcface}, \texttt{subcenter\_arcface}, \texttt{cosface}, \texttt{sphereface}, \texttt{softmax}, \texttt{ge2e\_softmax}, \texttt{ge2e\_contrast}, \texttt{extended\_set\_softmax}, \texttt{pairwise}, and \texttt{triplet}. For open-set classification over $C$ classes with $K_{\text{sc}}{=}3$ unit-norm sub-centers $\{\hat{w}_{c,k}\}_{k=1}^{K_{\text{sc}}}$ \cite{deng2019arcface,deng2020subcenter}, additive margin $\gamma(\tau)$ ramps linearly over $T_{\text{mw}}$ warm-up steps at step $\tau$,
\begin{equation}
    \label{eq:margin_warmup}
    \gamma(\tau) = \gamma \cdot \min\!\big(1,\; \tau / \max(T_{\text{mw}}, 1)\big).
\end{equation}
Letting $\cos\theta_c = \max_{k=1}^{K_{\text{sc}}} \langle \hat{e}, \hat{w}_{c,k} \rangle$ and $\mathcal{N}_{K_{\text{neg}}}(y)$ denote the $K_{\text{neg}}{=}5$ largest non-target cosines for ground-truth class $y$, \texttt{v0.7.0} adds an \textbf{Inter-TopK} hard-impostor angular penalty $\psi(\theta_c) = \cos(\max(\theta_c - \gamma_{\text{inter}}, 0))$ ($\gamma_{\text{inter}}{=}0.06$) \cite{zhao2022intertopk} alongside target $\phi(\theta_y) = \cos(\theta_y + \gamma(\tau))$ and logit scale $s$:
\begin{equation}
    \label{eq:subcenter_intertopk}
    \begin{aligned}
        \mathcal{L}_{\text{SC-ITK}} &= -\log \frac{\exp\!\big(s\,\phi(\theta_y)\big)}{Z_y}, \\
        Z_y &= \exp\!\big(s\,\phi(\theta_y)\big) + \sum_{c \in \mathcal{N}_{K_{\text{neg}}}(y)} \exp\!\big(s\,\psi(\theta_c)\big) \\
            &\quad + \sum_{c \notin \mathcal{N}_{K_{\text{neg}}}(y) \cup \{y\}} \exp(s\cos\theta_c).
    \end{aligned}
\end{equation}
Nesterov SGD with prototype weight decay (\codeid{decay\_class\_weights}) regularizes the $(\flagshipClasses \times 3)$ sub-centers, followed by 5.0--5.8\,s \textbf{Clean-$K_{\text{sc}}{=}3$ LMFT} \cite{thienpondt2021idlab} ($\gamma \to 0.40$--$0.45$, pruning \texttt{@sp0.9/@sp1.1} self-impostor classes to \flagshipSpks{} speakers while retaining $K_{\text{sc}}{=}3$ sub-centers) and validation selection among the best single checkpoint, SWA \cite{izmailov2018swa}, and exact population \texttt{BatchNorm} recalibration.

At evaluation time, disjoint-cohort \textbf{AS-Norm} \cite{matejka2017analysis} uses Top-180 impostors over 1,800 cohort speakers on SimAM-ERes2Conformer models (Top-300 over 600 speakers on \texttt{v0.5.0} flagships). Single-utterance scores are optionally calibrated via balanced $L_2$-regularized logistic regression \cite{thienpondt2021idlab} fit strictly out-of-sample on \codeid{universal\_full\_val}: \textbf{QMF-v1} uses 4 duration features $[s_{\text{base}},\,\allowbreak \min(\ell_{\text{enr}}, \ell_{\text{test}}),\,\allowbreak \max(\ell_{\text{enr}}, \ell_{\text{test}}),\,\allowbreak |\ell_{\text{enr}} - \ell_{\text{test}}|]$ with $\ell = \log(1 + T_{\text{valid}})$, while \textbf{QMF-v2} (\texttt{v0.7.0}) appends pre-normalization magnitudes $[\min(\|e_{\text{enr}}\|_2, \|e_{\text{test}}\|_2),\,\allowbreak \bigl|\|e_{\text{enr}}\|_2 - \|e_{\text{test}}\|_2\bigr|]$ and cohort statistics $[\max(\mu_{\text{enr}}^{\text{c}}, \mu_{\text{test}}^{\text{c}}),\,\allowbreak \tfrac{1}{2}(\mu_{\text{enr}}^{\text{c}} + \mu_{\text{test}}^{\text{c}}),\,\allowbreak \tfrac{1}{2}(\sigma_{\text{enr}}^{\text{c}} + \sigma_{\text{test}}^{\text{c}})] \in \mathbb{R}^9$.

\paragraph{Metric losses and attentive scorers.} For $N \times M$ episodic batches with scaled similarity blocks $S^{(b)}_{r,c} = |w|\,\mathrm{sim}(e^{(b)}_r, \tilde{e}_c) + b$ ($b \in \{1,\dots,M_{\text{test}}\}$; $(w,b)$ initialized at $(w_0, b_0)$), we implement leave-one-out \textbf{GE2E} \cite{wan2018generalized}, pure \textbf{Extended-Set Softmax} \cite{pelecanos2021dr}
\begin{equation}
    \label{eq:ext_softmax}
    \begin{aligned}
        \mathcal{L}_{\text{XS}} &= -\frac{1}{M_{\text{test}} N}\sum_{b=1}^{M_{\text{test}}}\sum_{j=1}^N \log \frac{\exp S^{(b)}_{j,j}}{\exp S^{(b)}_{j,j} + D^{(b)}_{\text{off}}}, \\
        D^{(b)}_{\text{off}} &= \sum_{r=1}^N \sum_{c \neq r} \exp S^{(b)}_{r,c},
    \end{aligned}
\end{equation}
and \textbf{Blended Extended-Set Softmax (BXS)},
\begin{equation}
    \label{eq:bxs}
    \mathcal{L}_{\text{BXS}} = 0.5\,\mathcal{L}_{\text{row}} + 0.5\,\mathcal{L}_{\text{XS}}^{(-\log N)},
\end{equation}
which averages row-wise cross-entropy $\mathcal{L}_{\text{row}}$ with an extended-set term replacing $D^{(b)}_{\text{off}}$ by $\tfrac{1}{N} D^{(b)}_{\text{off}}$ for small-$N$ stability. For non-cosine scoring, \textbf{Dr-Vectors} \cite{pelecanos2021dr} add a learned residual network to base cosine $c = \langle \hat{e}_{\text{test}}, \hat{e}_{\text{enr}} \rangle$,
\begin{equation}
    \label{eq:dr_vectors}
    s_{\text{DR}}(e_{\text{test}}, e_{\text{enr}}) = c + \lambda_{\text{res}}\, g_\theta\big([\hat{e}_{\text{test}};\, \hat{e}_{\text{enr}};\, c]\big),
\end{equation}
while \textbf{PFAS} \cite{pelecanos2022parameter} computes parameter-free cross-attention with inverse temperature $\beta$ (initialized at $\beta_0{=}16$) over $K$ test keys and $K_e = n_e K$ stacked $n_e$-utterance enrollment keys/values:
\begin{equation}
    \label{eq:pfas_attn}
    A_{ij} = \frac{\exp\!\big(\beta\, \langle \hat{k}_i^{(\text{test})}, \hat{k}_j^{(\text{enr})} \rangle\big)}{\sum_{p=1}^{K} \sum_{q=1}^{K_e} \exp\!\big(\beta\, \langle \hat{k}_p^{(\text{test})}, \hat{k}_q^{(\text{enr})} \rangle\big)},
\end{equation}
\begin{equation}
    \label{eq:pfas_norms}
    \begin{aligned}
    \nu_{\text{test}} &= \Big(\sum_{i=1}^{K}\sum_{j=1}^{K_e} A_{ij} \|v_i^{(\text{test})}\|_2^2 + \epsilon\Big)^{1/2}, \\
    \nu_{\text{enr}} &= \Big(\sum_{i=1}^{K}\sum_{j=1}^{K_e} A_{ij} \|v_j^{(\text{enr})}\|_2^2 + \epsilon\Big)^{1/2},
    \end{aligned}
\end{equation}
\begin{equation}
    \label{eq:pfas_score}
    s_{\text{PFAS}}(\text{test}, \text{enr}) = \sum_{i=1}^{K} \sum_{j=1}^{K_e} A_{ij} \Big\langle \frac{v_i^{(\text{test})}}{\nu_{\text{test}}}, \frac{v_j^{(\text{enr})}}{\nu_{\text{enr}}} \Big\rangle .
\end{equation}

\section{Experimental Results}
\label{sec:eval}

\subsection{Two-Tier Benchmark and Calibration Protocol}
\label{sec:eval_setup}

\begin{table}[!t]
\centering
\caption{Speaker-disjoint training, validation, and evaluation splits (speakers / clean utterances; trial counts).}
\label{tab:datasets}
{\scriptsize
\setlength{\tabcolsep}{1.6pt}
\begin{tabular}{@{}lrrrr@{}}
\toprule
\textbf{Split / Corpus} & \textbf{Train} & \textbf{Eval} & \textbf{1-utt} & \textbf{3u/Multi} \\
\midrule
\textbf{\texttt{univ\_full}}\textsuperscript{$\ddagger$} & $12.2\text{k}/1.71\text{M}$ & Official & $3.53\text{M}$ & $3.49\text{M}$ \\
\;\;Vox1-O \cite{nagrani2017voxceleb} & --- & $40/4{,}708$ & $37{,}611$ & --- \\
\;\;Vox1-E/H\textsuperscript{$\natural$} & --- & $1{,}251/145\text{k}$ & $580\text{k}/551\text{k}$ & --- \\
\;\;CN-E \cite{fan2020cnceleb,li2022cnceleb} & --- & $200/17{,}973$ & $3.48\text{M}$ & $3.48\text{M}$ \\
\;\;LS \texttt{clean} \cite{panayotov2015librispeech} & --- & $40/2{,}616$ & $10{,}000$ & $3{,}000$ \\
\;\;\texttt{univ\_val} & --- & $2{,}394\text{ utts}$ & $3{,}000$ & $1{,}500$ \\
\textbf{\texttt{diar\_full}}\textsuperscript{$\S$} & $24.1\text{k}/2.48\text{M}$ & $30{,}078\text{ utts}$ & $82{,}000$ & $59\text{ mtg.}$ \\
\textbf{\texttt{0-Vox1}}\textsuperscript{$\natural$} & $22.9\text{k}/2.35\text{M}$ & All Official & $1.17\text{M}$ & $59\text{ mtg.}$ \\
\midrule
\texttt{librispeech} & $232/5{,}788$ & $40/1{,}000$ & $3{,}000$ & $1{,}000$ \\
\texttt{cnceleb2} & $119/2{,}909$ & $30/739$ & $3{,}000$ & $1{,}000$ \\
\texttt{voxceleb1} & $30/750$ & $10/250$ & $2{,}000$\textsuperscript{$\dagger$} & $1{,}000$ \\
\textbf{\texttt{universal}} & $\mathbf{381/9{,}447}$ & $\mathbf{80/1{,}989}$ & $\mathbf{8{,}000}$ & $\mathbf{3{,}000}$ \\
\bottomrule
\end{tabular}%
\vspace{0.2em}

\noindent\parbox{\columnwidth}{\scriptsize $\ddagger$Tier~2 combines VoxCeleb2-dev, VoxCeleb1-dev (1,211 speakers; speaker-disjoint from VoxCeleb1-O), CN-Celeb1/2, and LibriSpeech-960h across \flagConfUttsM\,M (\texttt{v0.5.0}), \flagEresUttsM\,M / \flagEresShards{} shards (\texttt{v0.6.0}), and \flagXlUttsM\,M / \flagXlShards{} shards (\texttt{v0.7.0}). $\S$\texttt{v0.8.0} adds \diarUtts{} overlap-subtracted ($0.10$\,s collar) turns across \diarSpks{} speakers (\diarShards{} shards) from Fisher \cite{cieri2004fisher}, CallHome \cite{canavan1997callhome}, AMI \cite{carletta2005ami}, and ICSI \cite{janin2003icsi} (82,000 SV test trials + 59 full-recording NIST DER sessions totaling 16.83\,h; Section~\ref{sec:eval_diarization}). $\natural$\texttt{v0.9.0} strict zero-VoxCeleb1 7-corpus regime ($22{,}929$ speakers, $2.35\text{M}$ clean utts) excludes all VoxCeleb1 speakers, enabling zero-shot evaluation across all $1{,}168{,}323$ VoxCeleb1-O/E/H trials. $\dagger$Plus 10-speaker, \voxSubsetTrials-trial Vox1-O subset.}
}
\end{table}

Table~\ref{tab:datasets} summarizes our two evaluation tiers:
\begin{itemize}[leftmargin=*,nosep]
    \item \textbf{Tier~2 (Full-Data Universal \& Diarization Flagships, \numFlagshipModels{} models):} Trained from scratch via \texttt{jax.pmap} on TPU accelerators across \flagshipSpks--\sevenCorpSpks{} speakers and evaluated zero-shot (up to 30\,s full-sequence masked inference) on \textbf{VoxCeleb1-O} (plus \textbf{VoxCeleb1-E/H} on strict zero-Vox1 models), \textbf{CN-Celeb-E}, \textbf{LibriSpeech \texttt{test-clean}}, \textbf{4-Corpus Diarization SV} (82,000 test trials across Fisher, CallHome, AMI, and ICSI), \textbf{4-Corpus End-to-End NIST DER} (59 held-out recordings, 16.83\,h), and our 80-speaker controlled suite. On CN-Celeb-E, single-enrollment (\emph{Raw/QMF}) scores official concatenated \texttt{enroll.lst} waveforms (single CMVN, $\le 30$\,s), whereas multi-enrollment (\emph{Multi}) scores variable-count \texttt{enroll.map} constituent clips via per-utterance CMVN, length-weighted $L_2$ centroids ($\gamma_{\text{len}}{=}0.4$, max weight $0.20$) or stacked $U \times 8$ PFAS slots, and AS-Norm. All QMF weights, \texttt{Hybrid-PFAS} $\alpha_{\text{hyb}}$, post-LMFT checkpoint variants, and fusion weights are fit strictly out-of-sample on speaker-disjoint validation splits (zero test leakage).
    \item \textbf{Tier~1 (Controlled Ablation Zoo, \numModels{} models):} Trained on CPU over speaker-disjoint splits ($\le 381$ speakers, 9,447 clean utterances) to empirically calibrated convergence budgets ($4{,}600$ steps on Universal; Appendix~\ref{app:controls}) for matched architectural and multi-domain comparisons.
\end{itemize}

\begin{figure*}[!t]
    \centering
    \includegraphics[width=0.98\textwidth]{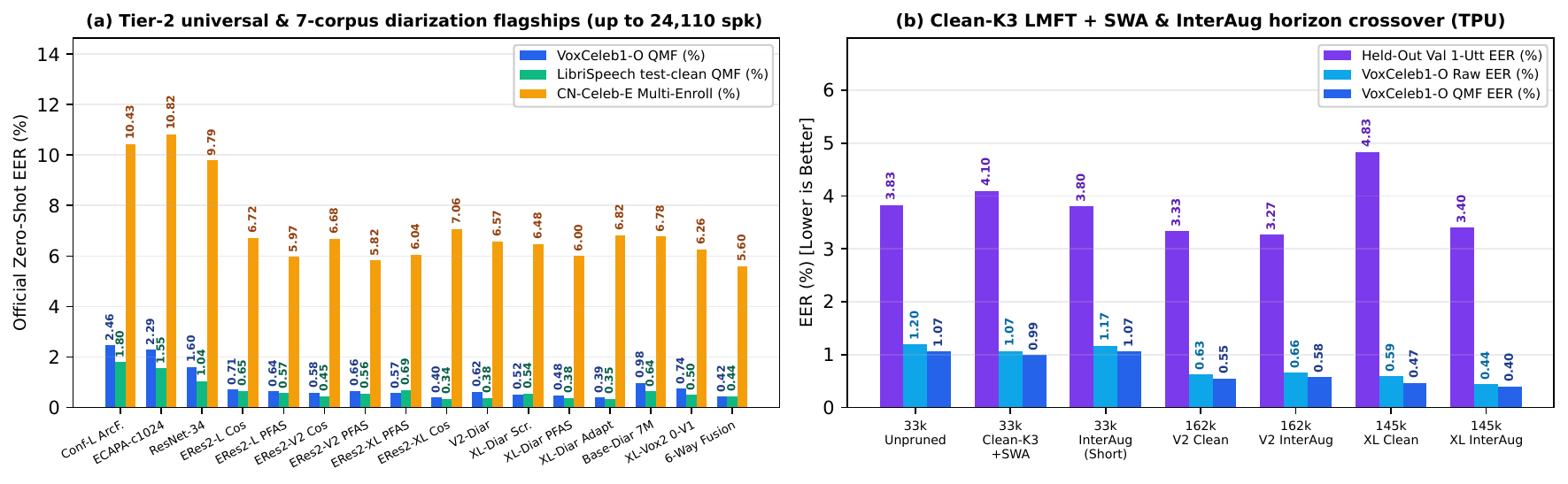}
    \caption{Full-data universal \& diarization flagships (up to \sevenCorpSpks{} speakers) and \texttt{v0.7.0} horizon-regularization crossover. \textbf{(a)} Official zero-shot EER (\pct) across Tier-2 flagships and 6-way fusion on VoxCeleb1-O, LibriSpeech \texttt{test-clean}, and CN-Celeb-E; \textbf{(b)} controlled 33k-step vs.\ 145k--162k-step TPU runs showing 1-utterance validation EER alongside VoxCeleb1-O raw and QMF EER.}
    \label{fig:flagships}
\end{figure*}

\begin{table*}[!t]
\centering
\caption{Tier-2 full-data universal \& diarization flagships (\texttt{wq2012/univ\_full\_*}; \flagshipSpks--\sevenCorpSpks{} speakers; corpus scale in clean utterances) and out-of-sample AS-Norm score fusions on official zero-shot benchmarks and the controlled 3-domain benchmark (EER in \pct, $\minDCF_{0.01}$: Raw/QMF on standalone models, ASN/QMF on fusion rows; bold = block best; $^{\dagger}$ = FP32/INT8 TFLite exported; $^{\sharp}$balanced-prior QMF optimizes equal-prior EER at the cost of low-FAR $\minDCF_{0.01}$).}
\label{tab:flagships}
{\scriptsize
\setlength{\tabcolsep}{0.9pt}
\resizebox{0.99\textwidth}{!}{
\begin{tabular}{@{}lcrrccccc@{}}
\toprule
\textbf{Flagship / Score Fusion} & \textbf{Utts} & \textbf{M par.} & \textbf{Steps} & \textbf{Vox1-O EER} & \textbf{Vox1-O DCF} & \textbf{CN-E EER} & \textbf{LS-clean} & \textbf{Pooled 1/3} \\
 & (M) & & & (Raw/ASN/QMF) & (Raw|ASN/QMF$^{\sharp}$) & (Raw/QMF/Multi) & (Raw/QMF/3u) & (Raw) \\
\midrule
\href{https://huggingface.co/wq2012/univ_full_conformer_large_dr_vectors}{\texttt{conformer\_large\_dr\_vectors}} & 0.46 & 22.17 & 16k & 2.58/2.51/2.36 & 0.287/0.295 & 12.89/11.83/11.12 & 2.04/1.84/0.70 & 5.97/2.97 \\
\href{https://huggingface.co/wq2012/univ_full_conformer_large_pfas}{\texttt{conformer\_large\_pfas}} & 0.46 & 22.58 & 24k & 2.79/2.78/2.57 & 0.313/0.372 & 12.36/11.18/10.43 & 2.05/1.99/0.77 & 6.36/3.87 \\
\href{https://huggingface.co/wq2012/univ_full_ecapa_c1024_arcface}{\texttt{ecapa\_c1024\_arcface}}$^{\dagger}$ & 0.46 & 14.86 & 81k & 2.54/2.45/2.29 & 0.287/0.211 & 12.63/11.51/10.82 & 2.07/1.55/0.47 & 7.10/4.07 \\
\href{https://huggingface.co/wq2012/univ_full_conformer_large_arcface}{\texttt{conformer\_large\_arcface}}$^{\dagger}$ & 0.46 & 22.01 & 81k & 2.66/2.66/2.46 & 0.289/0.286 & 11.78/11.04/10.43 & 2.19/1.80/0.43 & 7.53/3.97 \\
\href{https://huggingface.co/wq2012/univ_full_resnet34_arcface}{\texttt{resnet34\_arcface}}$^{\dagger}$ & 0.46 & 24.55 & 81k & 1.81/1.73/1.60 & 0.189/0.177 & 10.48/10.26/9.79 & 1.22/1.04/0.23 & 5.81/2.97 \\
\href{https://huggingface.co/wq2012/univ_full_eres2conformer_large}{\texttt{eres2conformer\_large}}$^{\dagger}$ & 0.97 & 31.83 & 93k & 0.84/0.85/0.71 & 0.075/0.103 & 7.83/7.45/6.72 & 0.72/0.65/0.40 & 4.30/2.30 \\
\href{https://huggingface.co/wq2012/univ_full_eres2conformer_large_pfas}{\texttt{eres2conformer\_large\_pfas}} & 1.71 & 41.98 & 24k & 0.70/0.78/0.64 & 0.076/0.098 & 7.16/6.50/5.97 & 0.69/0.57/0.33 & \textbf{2.96}/1.73 \\
\href{https://huggingface.co/wq2012/univ_full_eres2conformer_v2_large}{\texttt{eres2conformer\_v2\_large}}$^{\dagger}$ & 1.71 & 36.32 & 162k & 0.66/0.66/0.58 & 0.079/0.088 & 7.58/6.92/6.68 & 0.52/0.45/\textbf{0.13} & 4.35/2.27 \\
\href{https://huggingface.co/wq2012/univ_full_eres2conformer_v2_pfas}{\texttt{eres2conformer\_v2\_pfas}} & 1.71 & 46.47 & 24k & 0.73/0.78/0.66 & 0.094/0.108 & 6.82/\textbf{6.25}/\textbf{5.82} & 0.77/0.56/0.37 & 3.40/1.87 \\
\href{https://huggingface.co/wq2012/univ_full_eres2conformer_xl_pfas}{\texttt{eres2conformer\_xl\_pfas}} & 1.71 & 77.05 & 24k & 0.63/0.66/0.57 & 0.073/0.063 & 7.13/6.41/6.04 & 0.71/0.69/0.27 & 3.29/1.80 \\
\href{https://huggingface.co/wq2012/univ_full_eres2conformer_xl}{\texttt{eres2conformer\_xl}}$^{\dagger}$ & 1.71 & 64.38 & 145k & \textbf{0.44}/\textbf{0.47}/0.40 & 0.051/0.056 & 8.04/7.37/7.06 & 0.52/\textbf{0.34}/\textbf{0.13} & 4.20/2.30 \\
\href{https://huggingface.co/wq2012/univ_full_eres2conformer_v2_diar}{\texttt{eres2conformer\_v2\_diar}}$^{\dagger}$ & 2.48 & 36.32 & 78k & 0.64/0.66/0.62 & 0.059/0.068 & 7.57/7.10/6.57 & 0.48/0.38/0.20 & 4.04/1.90 \\
\href{https://huggingface.co/wq2012/univ_full_eres2conformer_xl_diar}{\texttt{eres2conformer\_xl\_diar}}$^{\dagger}$ & 2.48 & 64.38 & 162k & 0.57/0.60/0.52 & 0.067/0.081 & 7.55/7.23/6.48 & 0.77/0.54/0.20 & 4.16/2.07 \\
\href{https://huggingface.co/wq2012/univ_full_eres2conformer_xl_diar_pfas}{\texttt{eres2conformer\_xl\_diar\_pfas}} & 2.48 & 77.05 & 24k & 0.50/0.58/0.48 & 0.058/0.068 & 7.02/6.50/6.00 & 0.50/0.38/0.20 & 3.38/1.83 \\
\href{https://huggingface.co/wq2012/univ_full_eres2conformer_xl_diar_adapt}{\texttt{eres2conformer\_xl\_diar\_adapt}}$^{\dagger}$ & 2.48 & 64.38 & 78k & 0.47/0.48/\textbf{0.39} & \textbf{0.045}/\textbf{0.051} & 7.99/7.32/6.82 & 0.44/0.35/0.23 & 3.88/2.13 \\
\href{https://huggingface.co/wq2012/univ_full_eres2conformer_base_diar}{\texttt{eres2conformer\_base\_diar}}$^{\dagger}$ & 2.35 & 7.25 & 140k & 1.12/1.06/0.98 & 0.136/0.106 & 7.69/7.24/6.78 & 0.79/0.64/0.23 & 4.20/1.93 \\
\href{https://huggingface.co/wq2012/univ_full_eres2conformer_xl_vox2_diar}{\texttt{eres2conformer\_xl\_vox2\_diar}}$^{\dagger}$ & 2.35 & 64.38 & 162k & 0.87/0.87/0.74 & 0.091/0.102 & 7.28/6.67/6.26 & 0.64/0.50/0.20 & 3.86/\textbf{1.57} \\
\midrule
2-Way ($0.3\,\text{Conf-L} + 0.7\,\text{ECAPA}$) & 0.46 & 36.86 & --- & ---/2.20/2.01 & 0.242/0.199 & ---/10.44/--- & ---/1.62/--- & --- \\
3-Way Backbone (+ ResNet-34) & 0.46 & 61.41 & --- & ---/1.62/1.43 & 0.178/0.162 & ---/9.37/--- & ---/1.14/--- & --- \\
4-Way Backbone (+ ERes2Conf-L) & $\le$0.97 & 93.25 & --- & ---/0.85/0.69 & 0.087/0.095 & ---/7.62/--- & ---/0.74/--- & --- \\
6-Way Cosine (+ V2-L + XL) & $\le$1.71 & 193.95 & --- & ---/0.51/0.44 & \textbf{0.059}/0.065 & ---/6.43/--- & ---/0.44/--- & --- \\
6-Way Flagship (Cos + HybPFAS) & $\le$1.71 & 298.03 & --- & ---/0.53/0.42 & 0.067/0.066 & ---/\textbf{5.67}/--- & ---/0.44/--- & --- \\
4-Way 7-Corpus (Diar + HybPFAS) & 2.48 & 242.13 & --- & ---/\textbf{0.47}/\textbf{0.40} & 0.061/\textbf{0.064} & ---/6.40/6.09 & ---/0.39/\textbf{0.10} & --- \\
6-Way Multi-Enroll Fusion & $\le$1.71 & 298.03 & --- & --- & --- & ---/---/\textbf{5.60} & ---/---/0.33 & --- \\
\bottomrule
\end{tabular}
}
}
\end{table*}

\begin{table}[t]
\centering
\caption{Contextual comparison against published single-corpus PyTorch and SSL systems on VoxCeleb1-O and CN-Celeb-E multi-enroll.}
\label{tab:sota_comparison}
{\scriptsize
\setlength{\tabcolsep}{1.5pt}
\begin{tabular}{@{}llrccc@{}}
\toprule
\textbf{System} & \textbf{Train} & \textbf{M par.} & \textbf{Vox1-O} & \textbf{DCF$_{.01}$} & \textbf{CN-E} \\
\midrule
ECAPA \cite{desplanques2020ecapa,wang2023wespeaker} & Vox2/CN & 14.7 & 0.87/0.73 & 0.107 & 7.45 \\
MFA-Conf.\ \cite{zhang2022mfaconformer} & Vox2 & 20.5 & 0.64 & 0.081 & --- \\
CAM++ \cite{wang2023campp,chen2023threedspeaker} & Vox2/CN & 7.2 & 0.65 & 0.087 & 6.78 \\
ERes2NetV2 \cite{chen2024eres2netv2,chen2023threedspeaker} & Vox2/CN & 17.8 & 0.61 & 0.054 & 6.14 \\
ResNet-34 \cite{wang2023wespeaker} & Vox2/CN & 6.6 & 0.72 & 0.069 & 6.49 \\
ResNet-293 \cite{wang2023wespeaker} & Vox2 & 28.6 & 0.45/0.43 & \textbf{0.043} & --- \\
WavLM+ECAPA \cite{chen2022wavlm} & SSL+Vox2 & 316.6 & \textbf{0.38} & --- & --- \\
\midrule
\texttt{ERes2-V2-L} & \texttt{univ}$^{\ddagger}$ & 36.3 & 0.66/0.58 & 0.079 & 6.68 \\
\texttt{ERes2-XL} & \texttt{univ}$^{\ddagger}$ & 64.4 & \textbf{0.44}/0.40 & 0.051 & 7.06 \\
\texttt{ERes2-V2-PFAS} & \texttt{univ}$^{\ddagger}$ & 46.5 & 0.73/0.66 & 0.094 & \textbf{5.82} \\
\texttt{XL-Diar-PFAS} & \texttt{7-corp}$^{\S}$ & 77.0 & 0.50/0.48 & 0.058 & 6.00 \\
\texttt{XL-Diar-Adapt} & \texttt{7-corp}$^{\S}$ & 64.4 & 0.47/\textbf{0.39} & \textbf{0.045} & 6.82 \\
\texttt{Base-Diar} & \texttt{0-Vox1}$^{\natural}$ & \textbf{7.25} & \flagBaseDiarVoxRaw/\flagBaseDiarVoxQmf & 0.136 & \flagBaseDiarCnMulti \\
\texttt{XL-Vox2-Diar} & \texttt{0-Vox1}$^{\natural}$ & 64.4 & \flagXlVoxTwoVoxRaw/\flagXlVoxTwoVoxQmf & 0.091 & \flagXlVoxTwoCnMulti \\
6-Way Fusion & \texttt{univ}$^{\ddagger}$ & 298.0 & 0.53/0.42 & 0.067 & \textbf{5.60} \\
\bottomrule
\end{tabular}%
\vspace{0.2em}

\noindent\parbox{\columnwidth}{\scriptsize Published rows train separate single-corpus models per column (ECAPA Vox1-O: orig.\ \cite{desplanques2020ecapa} / WeSpeaker LM+ASN \cite{wang2023wespeaker}; ResNet-293: LM+ASN / +QMF \cite{wang2023wespeaker}). Standalone FlaxSpeaker rows evaluate one shared universal model (Raw/QMF EER, raw $\minDCF_{0.01}$), whereas 6-Way Fusion reports ASN/QMF EER and ASN $\minDCF_{0.01}$ ($^{\ddagger}$3-corpus \texttt{univ\_full} incl.\ disjoint VoxCeleb1-dev; $^{\S}$7-corpus \texttt{diar\_full}; $^{\natural}$strict zero-Vox1 7-corpus, Table~\ref{tab:vox1_oeh}).}
}
\end{table}

\begin{table*}[!t]
\centering
\caption{Controlled \texttt{v0.7.0} TPU ablations (Arms 1--6: 33,000 steps on 113 shards; Arm 7: 12,000 warm-started episodes on frozen \texttt{Large}) and matched 145-shard long-horizon runs ($162{,}000$ steps on \texttt{V2-Large}, $145{,}000$ steps on \texttt{XL-64M}; $^{\star}$ = selected for release by held-out validation EER; bold = block best test EER).}
\label{tab:v070_ablation}
{\scriptsize
\setlength{\tabcolsep}{3.0pt}
\begin{tabular}{@{}lrrcccc@{}}
\toprule
\textbf{\texttt{v0.7.0} Arm (113 sh.) / Horizon Run (145 sh.)} & \textbf{M par.} & \textbf{Steps} & \textbf{Vox1-O} & \textbf{CN-E} & \textbf{LS-clean} & \textbf{Pooled 1/3} \\
 & & & (Raw/ASN/QMF) & (Raw/QMF/Multi) & (Raw/QMF/3u) & (Raw) \\
\midrule
1.\ Base ERes2Conf-L (33k, unpruned LMFT) & 31.83 & 33,000 & 1.20/1.19/1.07 & 7.42/6.80/\textbf{6.47} & 0.99/0.78/0.27 & 4.03/\textbf{2.00} \\
2.\ + Medoid $K_{\text{sc}}{=}1$ collapse (33k) & 31.83 & 33,000 & 1.47/1.34/1.25 & 9.88/8.96/8.49 & 1.19/0.72/0.17 & 5.14/2.90 \\
3.\ + Clean-$K_{\text{sc}}{=}3$ + SWA + Exact BN + QMF-v2 & 31.83 & 33,000 & 1.07/1.07/0.99 & 7.55/6.86/6.56 & 0.90/\textbf{0.57}/0.23 & 4.78/2.70 \\
4.\ + Inter-TopK ($K_{\text{neg}}{=}5, 0.06$) + NB/Tilt & 31.83 & 33,000 & 1.17/1.14/1.07 & 7.62/7.18/6.72 & 0.82/0.69/0.30 & 4.15/\textbf{2.00} \\
5.\ V2-Large (2D-fwSE + 3-MFA + $3{\times}$Conf) & 36.32 & 33,000 & 1.17/1.18/1.04 & 7.59/7.00/6.79 & 0.99/0.65/0.17 & 4.60/2.50 \\
6.\ XL-64M ($C_0{=}80, (3,4,8,3), 4{\times}640$D Conf) & 64.38 & 33,000 & 1.18/1.16/1.08 & 7.37/7.04/6.52 & 0.93/0.78/\textbf{0.13} & 4.04/2.17 \\
7.\ + Hybrid-PFAS ($12$k ep., frozen Large) & 41.98 & 12,000 & \textbf{0.78}/0.84/\textbf{0.67} & 7.31/7.11/6.58 & 0.74/0.60/0.43 & \textbf{3.74}/2.17 \\
\midrule
V2-Large (Clean; val 1u/comp $3.33/3.07\%$) & 36.32 & 162,000 & 0.63/0.63/0.55 & 7.51/\textbf{6.78}/\textbf{6.42} & 0.62/0.47/0.30 & 4.30/2.37 \\
V2-Large (InterAug; val 1u/comp $3.27/2.87\%$)$^{\star}$ & 36.32 & 162,000 & 0.66/0.66/0.58 & 7.58/6.92/6.68 & 0.52/0.45/\textbf{0.13} & 4.35/2.27 \\
XL-64M (Clean; val 1u/comp $4.83/4.02\%$) & 64.38 & 145,000 & 0.59/0.48/0.47 & 8.18/7.63/7.15 & 0.53/0.36/0.27 & 4.51/\textbf{2.20} \\
XL-64M (InterAug; val 1u/comp $3.40/3.23\%$)$^{\star}$ & 64.38 & 145,000 & \textbf{0.44}/\textbf{0.47}/\textbf{0.40} & 8.04/7.37/7.06 & 0.52/\textbf{0.34}/\textbf{0.13} & \textbf{4.20}/2.30 \\
\bottomrule
\end{tabular}

}
\end{table*}

\subsection{Full-Data Flagships and SimAM-ERes2Conformer Synthesis}
\label{sec:eval_flagships}

Figure~\ref{fig:flagships} and Tables~\ref{tab:flagships}--\ref{tab:v070_ablation} present our full-data flagship and ablation results. Note that Table~\ref{tab:flagships} spans five training-corpus scales (\flagConfUttsM\,M, \flagEresUttsM\,M, \flagXlUttsM\,M, 2.35\,M strict zero-Vox1, and \flagXlAdaptUttsM\,M 7-corpus clean utterances), whereas Table~\ref{tab:v070_ablation} and Table~\ref{tab:eres2conf_ablation} (Appendix~\ref{app:ablations}) isolate architectural and training factors at strictly matched shard counts and step budgets.

\paragraph{From 1-D Conformers to 2-D+Global ERes2Conformer.}
Among our initial \flagConfUttsM\,M-utterance models on 4 TPU devices ($81{,}000$ steps for the three ArcFace encoders; $24{,}000$ and $16{,}000$ warm-started episodes for PFAS-SN and Dr-Vectors), 2-D SE-ResNet-34 (\flagResnetVoxQmf\pct{} Vox1-O QMF, \flagResnetCnMulti\pct{} CN-Celeb-E) outperformed 1-D Conformer-Large (\flagConfVoxQmf\pct{} / \flagConfCnMulti\pct) and ECAPA-TDNN (\flagEcapaVoxQmf\pct{} / \flagEcapaCnMulti\pct) because a 1-D linear Mel projection discards local 2-D frequency shift-equivariance across formants, while batch-local metric losses ($B{=}256$) supply far fewer simultaneous impostor directions than global angular-margin classification. In our matched 27,500-step 3-arm study on SimAM-ERes2Conformer (Table~\ref{tab:eres2conf_ablation}), replacing AdamW with Nesterov SGD + prototype weight decay (\codeid{decay\_class\_weights}) lowered Vox1-O QMF EER from \ablEresAdamVoxQmf\pct{} to \ablEresSgdVoxQmf\pct{}, and adding two global Conformer blocks beat the pure 2-D stem (\ablEresNoConfVoxQmf\pct{}).

\paragraph{Sub-center preservation and capacity-dependent horizon crossover.}
Table~\ref{tab:v070_ablation} reveals two key training dynamics:
\begin{itemize}[leftmargin=*,nosep]
    \item \emph{Why Medoid $K_{\text{sc}}{=}1$ LMFT collapses:} Collapsing $K_{\text{sc}}{=}3 \to 1$ during LMFT (Arm~2) spikes final loss to \vZeroMedoidLoss{} (vs.\ \vZeroKeepSwaLoss{} in Arm~3) and degrades CN-Celeb-E from \vZeroBaseCnMulti\pct{} to \vZeroMedoidCnMulti\pct{}, because multi-genre and reverberant utterances partition across all three speaker sub-centers in Stage~1. Pruning only \texttt{@sp0.9/@sp1.1} self-impostor classes while preserving $K_{\text{sc}}{=}3$ (bundled in Arm~3 with SWA, clean population BN, and QMF-v2) lowers Vox1-O raw/QMF EER from \vZeroBaseVoxRaw/\vZeroBaseVoxQmf\pct{} to \vZeroKeepSwaVoxRaw/\vZeroKeepSwaVoxQmf\pct{} (clean BN slightly raises noisy \codeid{universal\_full\_val} 1-utt EER from \vZeroBaseValOne\pct{} to \vZeroKeepSwaValOne\pct{} while improving clean zero-shot benchmarks).
    \item \emph{InterAug horizon scaling:} Bundling Inter-TopK ($K_{\text{neg}}{=}5, \gamma_{\text{inter}}{=}0.06$) with narrowband/spectral-tilt SpecAugment is neutral at 33k steps (\vZeroInterShortVoxQmf\pct{}), where margin classification is still under-fit. At 145k steps on 64.4\,M XL-64M, however, unregularized \texttt{Clean} over-fits (\lhXlCleanLoss{} loss; 1-utt / composite val EER \lhXlCleanVal/\lhXlCleanValComp\pct{}), whereas \texttt{InterAug} (\lhXlInterLoss{} loss; val \lhXlInterVal/\lhXlInterValComp\pct{}) improves Vox1-O raw/QMF EER from \lhXlCleanVoxRaw/\lhXlCleanVoxQmf\pct{} to \textbf{\lhXlInterVoxRaw/\lhXlInterVoxQmf\pct{}} and CN-Celeb-E from \lhXlCleanCnMulti\pct{} to \lhXlInterCnMulti\pct{}. On smaller 36.3\,M V2-Large (162k steps), \texttt{InterAug} wins on held-out validation (\lhVtwoInterVal/\lhVtwoInterValComp\pct{} vs.\ \lhVtwoCleanVal/\lhVtwoCleanValComp\pct{}) and LibriSpeech (\lhVtwoInterLsQmf\pct{} vs.\ \lhVtwoCleanLsQmf\pct{})---and was selected for release strictly by validation---while trailing \texttt{Clean} slightly on Vox1-O (\lhVtwoInterVoxQmf\pct{} vs.\ \lhVtwoCleanVoxQmf\pct{}) and CN-Celeb-E (\lhVtwoInterCnMulti\pct{} vs.\ \lhVtwoCleanCnMulti\pct{}). At full 145k--162k convergence, validation also favored \codeid{best\_single} over SWA on both cosine flagships.
\end{itemize}

\paragraph{Domain specialization, published SOTA, and calibration trade-offs.}
Table~\ref{tab:sota_comparison} contextualizes our universal models against single-corpus literature baselines:
\begin{itemize}[leftmargin=*,nosep]
    \item \textbf{Cosine XL vs.\ Hybrid-PFAS:} Standalone ERes2Conformer-XL reaches \textbf{\flagXlVoxQmf\pct{} QMF EER} (95\pct{} CI $[\flagXlVoxQmfLo, \flagXlVoxQmfHi]$; \textbf{\flagXlVoxRaw\pct{} raw} $[\flagXlVoxRawLo, \flagXlVoxRawHi]$, raw $\minDCF_{0.01}{=}\flagXlVoxDcf$) on VoxCeleb1-O and \textbf{\flagXlLsQmf\pct{} / \flagXlLsMulti\pct} on LibriSpeech \texttt{test-clean}. Conversely, training an $8$-key Hybrid-PFAS head ($24{,}000$ batch-512 steps) atop frozen cosine trunks improves 11-genre CN-Celeb-E across all three sizes, reaching \textbf{\flagVtwoPfasCnMulti\pct{} multi-enroll} (\flagVtwoPfasCnQmf\pct{} single-enroll QMF) on ERes2Conformer-V2-PFAS and \textbf{\flagEresPfasPooledOne/\flagEresPfasPooledThree\pct} controlled pooled EER on Large-PFAS (\fusionSixMeCnMulti\pct{} / \fusionSixHybCnQmf\pct{} with 6-way fusion). Scaling pure cosine capacity sharpens homogeneous English boundaries, whereas stacking $U \times 8$ attentive key-value slots lets multi-genre trials match genre-consistent subspaces instead of collapsing diverse genres (singing, drama, speech) into a single centroid.
    \item \textbf{EER vs.\ $\minDCF_{0.01}$ under QMF:} While balanced-prior logistic QMF lowers EER on all \numFlagshipModels{} flagships, it optimizes log-odds calibration near equal priors ($P_{\text{target}}{=}0.5$) rather than the extreme low-FAR tail ($P_{\text{target}}{=}0.01$), increasing $\minDCF_{0.01}$ on 12/\numFlagshipModels{} Vox1-O models (\flagXlVoxDcf{} raw $\to$ \flagXlVoxDcfQmf{} QMF on \texttt{XL}) and \numFlagshipModels/\numFlagshipModels{} CN-Celeb-E models (\flagVtwoPfasCnDcf{} $\to$ \flagVtwoPfasCnDcfQmf{} on \texttt{V2-PFAS}, vs.\ \flagVtwoPfasCnMultiDcf{} under multi-enroll AS-Norm). Raw or AS-Norm scores are therefore recommended for high-security low-FAR operating points.
    \item \textbf{Strict zero-VoxCeleb1 evaluation across VoxCeleb1-O / E / H ($1.17\text{M}$ trials) and compact 7.25\,M edge scaling:} To provide apples-to-apples zero-shot evaluation across all three official VoxCeleb1 protocols without any VoxCeleb1-dev acoustic exposure, \texttt{v0.9.0} trains two 7-corpus models with \codeid{exclude\_speaker\_prefixes=["voxceleb1:"]} ($22{,}929$ speakers, $2.35\text{M}$ clean utterances; Table~\ref{tab:vox1_oeh}): \codeid{univ\_full\_eres2conformer\_xl\_vox2\_diar} (\flagXlVoxTwoParamsM\,M) achieves \textbf{\flagXlVoxTwoVoxQmf\pct{} Vox1-O QMF} (\flagXlVoxTwoVoxORaw\pct{} raw), \textbf{\flagXlVoxTwoVoxEAsn\pct{} Vox1-E} (sub-1\pct{} across 579,818 trials), \textbf{\flagXlVoxTwoVoxHRaw\pct{} Vox1-H} (550,894 trials), and our best pure-cosine CN-Celeb-E Multi-Enroll EER of \textbf{\flagXlVoxTwoCnMulti\pct{}}, while compact \codeid{univ\_full\_eres2conformer\_base\_diar} (\flagBaseDiarParamsM\,M) reaches \textbf{\flagBaseDiarVoxQmf\pct{} / \flagBaseDiarVoxEAsn\pct{} / \flagBaseDiarVoxHRaw\pct{}} on Vox1-O/E/H and \textbf{\flagBaseDiarCnMulti\pct{}} on CN-Celeb-E (matching 7.2\,M single-corpus CAM++ \cite{wang2023campp} from a single universal multi-domain + diarization checkpoint).
\end{itemize}

\begin{table*}[!t]
\centering
\caption{Strict zero-VoxCeleb1 7-corpus flagships ($22{,}929$ speakers; zero VoxCeleb1 training speakers) evaluated zero-shot across all $1{,}168{,}323$ official VoxCeleb1-O, E, and H trials (EER in \pct, $\minDCF_{0.01}$ in parentheses; 1,800-speaker zero-Vox1 Top-300 AS-Norm).}
\label{tab:vox1_oeh}
{\scriptsize
\begin{tabular}{@{}lccc@{}}
\toprule
\textbf{Strict Zero-Vox1 Model} & \textbf{VoxCeleb1-O} (37.6k) & \textbf{VoxCeleb1-E} (579.8k) & \textbf{VoxCeleb1-H} (550.9k) \\
 & Raw/ASN (DCF$_{.01}$) & Raw/ASN (DCF$_{.01}$) & Raw/ASN (DCF$_{.01}$) \\
\midrule
\href{https://huggingface.co/wq2012/univ_full_eres2conformer_base_diar}{Base-Diar (7.25M, 0-V1)} & 1.12/1.08 (0.124) & 1.31/1.28 (0.146) & 2.30/2.30 (0.214) \\
\href{https://huggingface.co/wq2012/univ_full_eres2conformer_xl_vox2_diar}{XL-Vox2-Diar (64.4M, 0-V1)} & 0.87/0.86 (0.108) & 0.99/0.97 (0.117) & 1.76/1.79 (0.173) \\
\bottomrule
\end{tabular}

}
\end{table*}

\begin{figure*}[!t]
    \centering
    \includegraphics[width=0.90\textwidth]{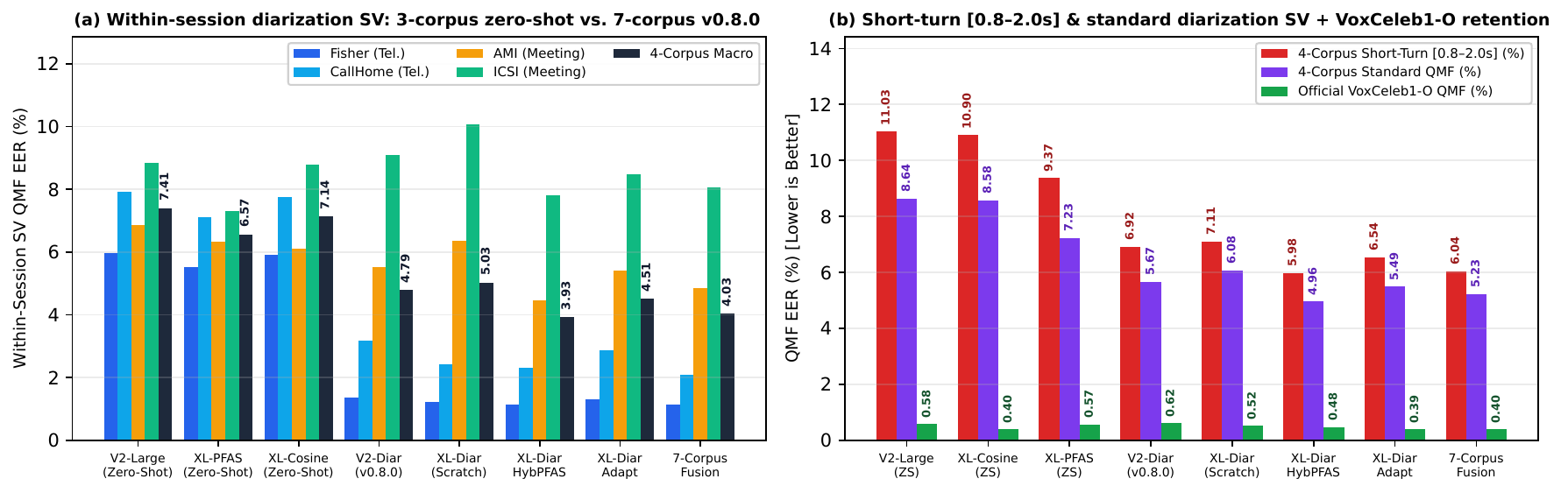}
    \caption{Conversational telephone and multi-party meeting diarization speaker verification (82,000 test trials across Fisher, CallHome, AMI, and ICSI). \textbf{(a)} Within-session QMF EER comparing 3-corpus zero-shot flagships against 7-corpus \texttt{v0.8.0}--\texttt{v0.9.0} flagships and 4-way fusion; \textbf{(b)} short-turn ($[0.8, 2.0]$\,s) and standard diarization macro EER alongside official VoxCeleb1-O QMF retention.}
    \label{fig:diarization_sv}
\end{figure*}

\begin{table*}[!t]
\centering
\caption{Zero-shot 3-corpus universal flagships vs.\ retrained \texttt{v0.8.0}--\texttt{v0.9.0} 7-corpus diarization flagships across 82,000 speaker-disjoint conversational telephone and meeting trials (Within-Session / Standard / Short-Turn $[0.8, 2.0]$\,s QMF EER in \pct; $^{\dagger}$ = FP32/INT8 TFLite exported).}
\label{tab:diarization_sv}
{\scriptsize
\resizebox{0.99\textwidth}{!}{
\begin{tabular}{@{}lccccccc@{}}
\toprule
\textbf{Model / Regime} & \textbf{Corp.\ (Spk)} & \textbf{Vox1-O} & \textbf{Fisher} & \textbf{CallHome} & \textbf{AMI} & \textbf{ICSI} & \textbf{4-Corpus Macro} \\
 & & (QMF) & (WS/Std/Sh) & (WS/Std/Sh) & (WS/Std/Sh) & (WS/Std/Sh) & (WS/Std/Sh QMF) \\
\midrule
\href{https://huggingface.co/wq2012/univ_full_ecapa_c1024_arcface}{ECAPA-c1024 (ZS)} & 3 (12.2k) & 2.29 & 11.63/11.30/16.90 & 13.55/14.17/16.20 & 12.12/13.20/18.23 & 14.35/17.53/20.70 & 12.91/14.05/18.01 \\
\href{https://huggingface.co/wq2012/univ_full_resnet34_arcface}{ResNet-34 (ZS)} & 3 (12.2k) & 1.60 & 9.89/8.70/14.29 & 10.97/12.42/14.78 & 8.91/11.11/13.43 & 11.47/14.07/16.02 & 10.31/11.57/14.63 \\
\href{https://huggingface.co/wq2012/univ_full_eres2conformer_large}{ERes2Conf-L (ZS)} & 3 (12.2k) & 0.71 & 8.41/7.41/13.29 & 8.53/9.52/12.90 & 7.25/8.30/10.23 & 9.65/11.80/13.82 & 8.46/9.26/12.56 \\
\href{https://huggingface.co/wq2012/univ_full_eres2conformer_v2_large}{ERes2Conf-V2 (ZS)} & 3 (12.2k) & 0.58 & 5.98/5.40/9.07 & 7.93/8.60/9.97 & 6.88/7.75/10.10 & 8.83/12.80/14.95 & 7.41/8.64/11.03 \\
\href{https://huggingface.co/wq2012/univ_full_eres2conformer_v2_pfas}{ERes2Conf-V2-PFAS (ZS)} & 3 (12.2k) & 0.66 & 5.25/4.61/7.58 & 6.68/7.13/8.18 & 5.33/6.80/8.60 & \textbf{7.05}/9.78/11.38 & 6.08/7.08/8.93 \\
\href{https://huggingface.co/wq2012/univ_full_eres2conformer_xl_pfas}{ERes2Conf-XL-PFAS (ZS)} & 3 (12.2k) & 0.57 & 5.52/5.07/8.34 & 7.12/6.78/9.38 & 6.33/7.64/8.78 & 7.30/9.43/10.97 & 6.57/7.23/9.37 \\
\href{https://huggingface.co/wq2012/univ_full_eres2conformer_xl}{ERes2Conf-XL (ZS)} & 3 (12.2k) & 0.40 & 5.90/5.46/9.28 & 7.75/7.97/9.88 & 6.10/8.40/9.40 & 8.80/12.48/15.05 & 7.14/8.58/10.90 \\
\midrule
\href{https://huggingface.co/wq2012/univ_full_eres2conformer_v2_diar}{\texttt{eres2conformer\_v2\_diar$^{\dagger}$}} & 7 (24.1k) & 0.62 & 1.38/0.97/1.88 & 3.17/3.08/3.50 & 5.51/5.75/7.75 & 9.08/12.87/14.57 & 4.79/5.67/6.92 \\
\href{https://huggingface.co/wq2012/univ_full_eres2conformer_xl_diar}{\texttt{eres2conformer\_xl\_diar$^{\dagger}$}} & 7 (24.1k) & 0.52 & 1.24/0.92/1.30 & 2.43/2.47/3.20 & 6.36/6.89/8.85 & 10.07/14.03/15.10 & 5.03/6.08/7.11 \\
\href{https://huggingface.co/wq2012/univ_full_eres2conformer_xl_diar_pfas}{\texttt{eres2conformer\_xl\_diar\_pfas}} & 7 (24.1k) & 0.48 & 1.15/0.74/1.39 & 2.32/2.50/3.50 & \textbf{4.45}/5.12/7.37 & 7.80/11.47/11.65 & \textbf{3.93}/\textbf{4.96}/\textbf{5.98} \\
\href{https://huggingface.co/wq2012/univ_full_eres2conformer_xl_diar_adapt}{\texttt{eres2conformer\_xl\_diar\_adapt$^{\dagger}$}} & 7 (24.1k) & \textbf{0.39} & 1.31/0.93/1.68 & 2.88/2.85/3.55 & 5.40/5.90/8.20 & 8.47/12.28/12.75 & 4.51/5.49/6.54 \\
\href{https://huggingface.co/wq2012/univ_full_eres2conformer_base_diar}{\texttt{eres2conformer\_base\_diar$^{\dagger}$}} & 7 (22.9k, 0-V1) & 0.98 & 1.76/1.46/2.25 & 3.38/3.50/4.65 & 6.12/7.05/9.95 & 9.67/13.40/13.95 & 5.23/6.35/7.70 \\
\href{https://huggingface.co/wq2012/univ_full_eres2conformer_xl_vox2_diar}{\texttt{eres2conformer\_xl\_vox2\_diar$^{\dagger}$}} & 7 (22.9k, 0-V1) & 0.74 & 1.15/0.91/1.44 & 3.07/2.70/3.62 & 5.91/6.35/8.73 & 9.63/12.90/15.30 & 4.94/5.71/7.27 \\
\midrule
4-Way 7-Corpus Score Fusion & 7 (24.1k) & 0.40 & \textbf{1.13}/0.82/1.31 & \textbf{2.10}/2.30/2.90 & 4.85/5.56/7.27 & 8.05/12.23/12.68 & 4.03/5.23/6.04 \\
\bottomrule
\end{tabular}
}
}
\end{table*}

\subsection{Conversational and Meeting Diarization Speaker Verification}
\label{sec:eval_diarization}
Speaker diarization pipelines cluster short conversational turns within a shared acoustic session, where within-session impostors share the exact same telephone codec or room impulse response as target turns. Evaluating our 3-corpus universal flagships zero-shot across 82,000 speaker-disjoint trials derived from \textbf{Fisher} (8\,kHz telephone) \cite{cieri2004fisher}, \textbf{CallHome} (8\,kHz telephone) \cite{canavan1997callhome}, \textbf{AMI} (16\,kHz headset and lapel meetings) \cite{carletta2005ami}, and \textbf{ICSI} (16\,kHz tabletop meetings) \cite{janin2003icsi} exposes a pronounced domain gap (Figure~\ref{fig:diarization_sv}, Table~\ref{tab:diarization_sv}): despite \flagXlVoxQmf\pct{} VoxCeleb1-O EER, \texttt{ERes2Conformer-XL} yields \zsXlFisherWsQmf\pct{} within-session EER on Fisher (\zsXlMacroWsQmf\pct{} 4-corpus macro WS, \zsXlMacroShortQmf\pct{} on $[0.8, 2.0]$\,s short turns).

Because raw diarization labels (\texttt{A}/\texttt{B}/\texttt{C}/\texttt{D}) are recording-local, speaker IDs are resolved via official corpus tables (\texttt{calldata.tbl} caller PINs in Fisher; \texttt{meetings.xml} participant IDs in AMI; global participant codes in ICSI) or strictly session-scoped (\texttt{callhome:<call>:<tag>}), never merging local tags across recordings and guaranteeing zero train/dev/test speaker overlap. Adding \diarUtts{} overlap-subtracted turns (\diarSpks{} speakers; $0.10$\,s collar) across four \texttt{v0.8.0} flagships and a 7-arm adaptation study (Table~\ref{tab:diar_ablation}, Appendix~\ref{app:ablations}) yields three findings:
\begin{enumerate}[leftmargin=*,nosep,label=(\arabic*)]
    \item \textbf{$4.5$--$5.1\times$ telephone EER reduction with wideband gains:} Overlap-free 7-corpus training slashes Fisher within-session QMF EER from \zsXlFisherWsQmf\pct{} to \textbf{\flagXlDiarPfasFisherWsQmf--\flagXlAdaptFisherWsQmf\pct{}} (\flagXlDiarPfasFisherStdQmf--\flagXlAdaptFisherStdQmf\pct{} standard QMF) and CallHome from \zsXlCallhomeWsQmf\pct{} to \textbf{\flagXlDiarPfasCallhomeWsQmf\pct{}}, while driving \texttt{XL-Diar-Adapt} to our best standalone VoxCeleb1-O EER of \textbf{\flagXlAdaptVoxQmf\pct{} QMF} (\flagXlAdaptVoxRaw\pct{} raw, $\minDCF_{0.01}{=}\flagXlAdaptVoxDcf$).
    \item \textbf{Classifier-aligned adaptation vs.\ from-scratch 72,330-class training:} Training \texttt{XL-Diar} from scratch for 162,000 steps across all \sevenCorpClasses{} speed-perturbed classes achieves strong telephone EER (\flagXlDiarFisherWsQmf\pct{} Fisher WS, \flagXlDiarCallhomeWsQmf\pct{} CallHome WS) and \flagXlDiarCnMulti\pct{} CN-Celeb-E, whereas two-phase \textbf{Classifier-Aligned Continual Adaptation} (\texttt{XL-Diar-Adapt}: 3,000 frozen-trunk prototype-alignment steps over $216{,}990$ sub-centers $+$ 65,000 5-domain SGD steps $+$ 10,000 bimodal $2.4$\,s/$5.6$\,s Clean-$K_{\text{sc}}{=}3$ LMFT steps) preserves cleaner wideband and meeting margins (\flagXlAdaptVoxQmf\pct{} vs.\ \flagXlDiarVoxQmf\pct{} Vox1-O; \flagXlAdaptAmiWsQmf\pct{} vs.\ \flagXlDiarAmiWsQmf\pct{} AMI WS; \flagXlAdaptMacroWsQmf\pct{} vs.\ \flagXlDiarMacroWsQmf\pct{} 4-corpus macro WS) in half the steps.
    \item \textbf{100\pct{} frozen trunk is critical for diarization Hybrid-PFAS:} Unfreezing the 7-corpus trunk during episodic PFAS training ($\text{LR mult.}\in\{0.02, 0.004\}$; Arms~4--5 in Table~\ref{tab:diar_ablation}) degrades Vox1-O QMF from \flagXlAdaptVoxQmf\pct{} to $0.83$--$0.85\pct$ and Fisher WS to $2.22$--$2.38\pct$, whereas keeping the 78k \texttt{XL-Diar-Adapt} trunk \textbf{100\pct{} frozen} (\texttt{XL-Diar-PFAS}, Arm~7) achieves \textbf{\flagXlDiarPfasMacroWsQmf/\flagXlDiarPfasMacroStdQmf/\flagXlDiarPfasMacroShortQmf\pct{}} 4-corpus macro WS/Std/Short QMF EER ($-35.4\pct$ relative vs.\ best zero-shot \zsVtwoPfasMacroWsQmf\pct{} on \texttt{V2-PFAS}) while retaining \flagXlDiarPfasVoxQmf\pct{} Vox1-O and \flagXlDiarPfasCnMulti\pct{} CN-Celeb-E.
\end{enumerate}

\begin{figure*}[!t]
    \centering
    \includegraphics[width=0.98\textwidth]{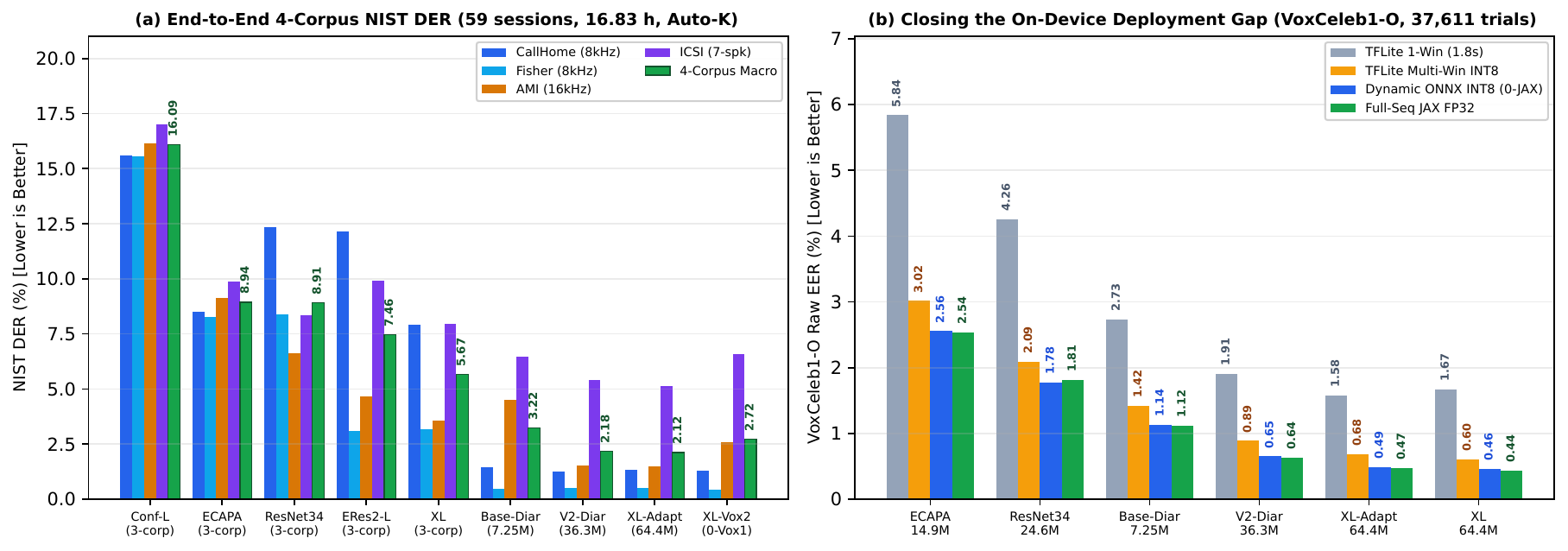}
    \caption{\texttt{v0.9.0} production diarization and edge deployment benchmarks. \textbf{(a)} End-to-end 4-corpus NIST DER across 59 held-out recordings (16.83\,h, Oracle-VAD Auto-$K$, 0.25\,s collar, no overlap); \textbf{(b)} closing the on-device VoxCeleb1-O deployment gap via overlapping multi-window TFLite and true dynamic-length $(B,T,80)$ zero-JAX ONNX.}
    \label{fig:v090_prod}
\end{figure*}

\paragraph{End-to-end 4-corpus NIST DER (\codeid{flaxspeaker.diarization}).}
To validate real-world diarization impact beyond segment-pair SV, \texttt{v0.9.0} ships an end-to-end diarization module (\codeid{flaxspeaker.diarization}) combining sliding-window embedding extraction ($1.5$\,s window / $0.75$\,s hop), P95 energy speech detection, adaptive spectral clustering (\codeid{spectralcluster} with \codeid{EigenGapType.NormalizedDiff} and adaptive $p$-percentile pruning $p_{\max} = \min(0.98, \max(0.85, 1 - 8/\min(N, 1200)))$ to prevent eigengap ratio blow-up on well-separated long meetings), NIST RTTM serialization, and Hungarian-matched DER scoring. Table~\ref{tab:diarization_der} and Figure~\ref{fig:v090_prod}(a) benchmark all \vNineDerNumModels{} cosine flagships across 59 held-out recordings ($16.83$\,h: 20 CallHome, 20 Fisher, 16 AMI, 3 ICSI; standard $0.25$\,s collar, no overlap, Oracle-VAD Auto-$K$): \texttt{XL-Diar-Adapt} slashes 4-corpus Macro Auto-$K$ DER to \textbf{\derXlAdaptMacroAuto\pct{}} (\derXlAdaptCh\pct{} CallHome, \derXlAdaptFi\pct{} Fisher, \textbf{\derXlAdaptAmi\pct{}} AMI, \textbf{\derXlAdaptIcsi\pct{}} ICSI)---$4.2\times$ lower than \texttt{ECAPA-c1024} (\derEcapaMacroAuto\pct{}) and $2.7\times$ lower than 3-corpus \texttt{XL} (\derXlZsMacroAuto\pct{}). Strict zero-Vox1 \texttt{XL-Vox2-Diar} achieves \textbf{\derXlVoxTwoMacroAuto\pct{}} (\derXlVoxTwoFi\pct{} Fisher), and compact \flagBaseDiarParamsM\,M \texttt{Base-Diar} reaches \textbf{\derBaseDiarMacroAuto\pct{}} ($2.8\times$ lower DER than $14.9$\,M \texttt{ECAPA-c1024} at half the parameters).

\begin{table*}[!t]
\centering
\caption{End-to-end 4-corpus NIST Diarization Error Rate (DER in \pct; \codeid{flaxspeaker.diarization}) across 59 held-out recordings (16.83\,h: 20 CallHome, 20 Fisher, 16 AMI, 3 ICSI; Oracle-VAD, 0.25\,s collar, no-overlap for Auto-$K$ and Oracle-$K$, plus strict 0.00\,s collar with overlap).}
\label{tab:diarization_der}
{\scriptsize
\resizebox{0.99\textwidth}{!}{
\begin{tabular}{@{}lccccccc@{}}
\toprule
\textbf{Speaker Encoder} & \textbf{CallHome} & \textbf{Fisher} & \textbf{AMI} & \textbf{ICSI} & \textbf{Macro Auto-$K$} & \textbf{Macro Oracle-$K$} & \textbf{Strict 0.00s} \\
 & (20 conv.) & (20 conv.) & (16 mtg.) & (3 mtg.) & (0.25s, no-ovl) & (0.25s, no-ovl) & (w/ overlap) \\
\midrule
\href{https://huggingface.co/wq2012/univ_full_conformer_large_arcface}{Conformer-Large (3-corp)} & 15.61 & 15.56 & 16.15 & 17.02 & 16.09 & 8.62 & 32.23 \\
\href{https://huggingface.co/wq2012/univ_full_ecapa_c1024_arcface}{ECAPA-c1024 (3-corp)} & 8.49 & 8.26 & 9.15 & 9.86 & 8.94 & 5.87 & 27.02 \\
\href{https://huggingface.co/wq2012/univ_full_resnet34_arcface}{SE-ResNet-34 (3-corp)} & 12.33 & 8.37 & 6.61 & 8.33 & 8.91 & 4.79 & 26.34 \\
\href{https://huggingface.co/wq2012/univ_full_eres2conformer_large}{ERes2Conf-Large (3-corp)} & 12.16 & 3.11 & 4.65 & 9.93 & 7.46 & 4.33 & 25.18 \\
\href{https://huggingface.co/wq2012/univ_full_eres2conformer_v2_large}{ERes2Conf-V2-Large (3-corp)} & 5.86 & 1.18 & 3.55 & 8.20 & 4.70 & 3.70 & 22.25 \\
\href{https://huggingface.co/wq2012/univ_full_eres2conformer_xl}{ERes2Conf-XL (3-corp)} & 7.92 & 3.19 & 3.58 & 7.97 & 5.67 & 3.45 & 23.53 \\
\midrule
\href{https://huggingface.co/wq2012/univ_full_eres2conformer_base_diar}{ERes2Conf-Base-Diar (7-corp, 0-Vox1, 7.25M)} & 1.44 & 0.48 & 4.50 & 6.47 & 3.22 & 3.75 & 20.59 \\
\href{https://huggingface.co/wq2012/univ_full_eres2conformer_v2_diar}{ERes2Conf-V2-Diar (7-corp)} & 1.27 & 0.50 & 1.54 & 5.41 & 2.18 & \textbf{3.36} & 19.70 \\
\href{https://huggingface.co/wq2012/univ_full_eres2conformer_xl_diar}{ERes2Conf-XL-Diar (7-corp)} & \textbf{1.20} & \textbf{0.44} & 3.30 & 18.81 & 5.94 & 4.35 & 22.59 \\
\href{https://huggingface.co/wq2012/univ_full_eres2conformer_xl_diar_adapt}{ERes2Conf-XL-Diar-Adapt (7-corp)} & 1.35 & 0.49 & \textbf{1.48} & \textbf{5.14} & \textbf{2.12} & 3.45 & 19.62 \\
\href{https://huggingface.co/wq2012/univ_full_eres2conformer_xl_vox2_diar}{ERes2Conf-XL-Vox2-Diar (7-corp, 0-Vox1)} & 1.29 & \textbf{0.44} & 2.59 & 6.57 & 2.72 & 3.69 & 20.05 \\
\bottomrule
\end{tabular}
}
}
\end{table*}

\begin{figure*}[!t]
    \centering
    \includegraphics[width=0.90\textwidth]{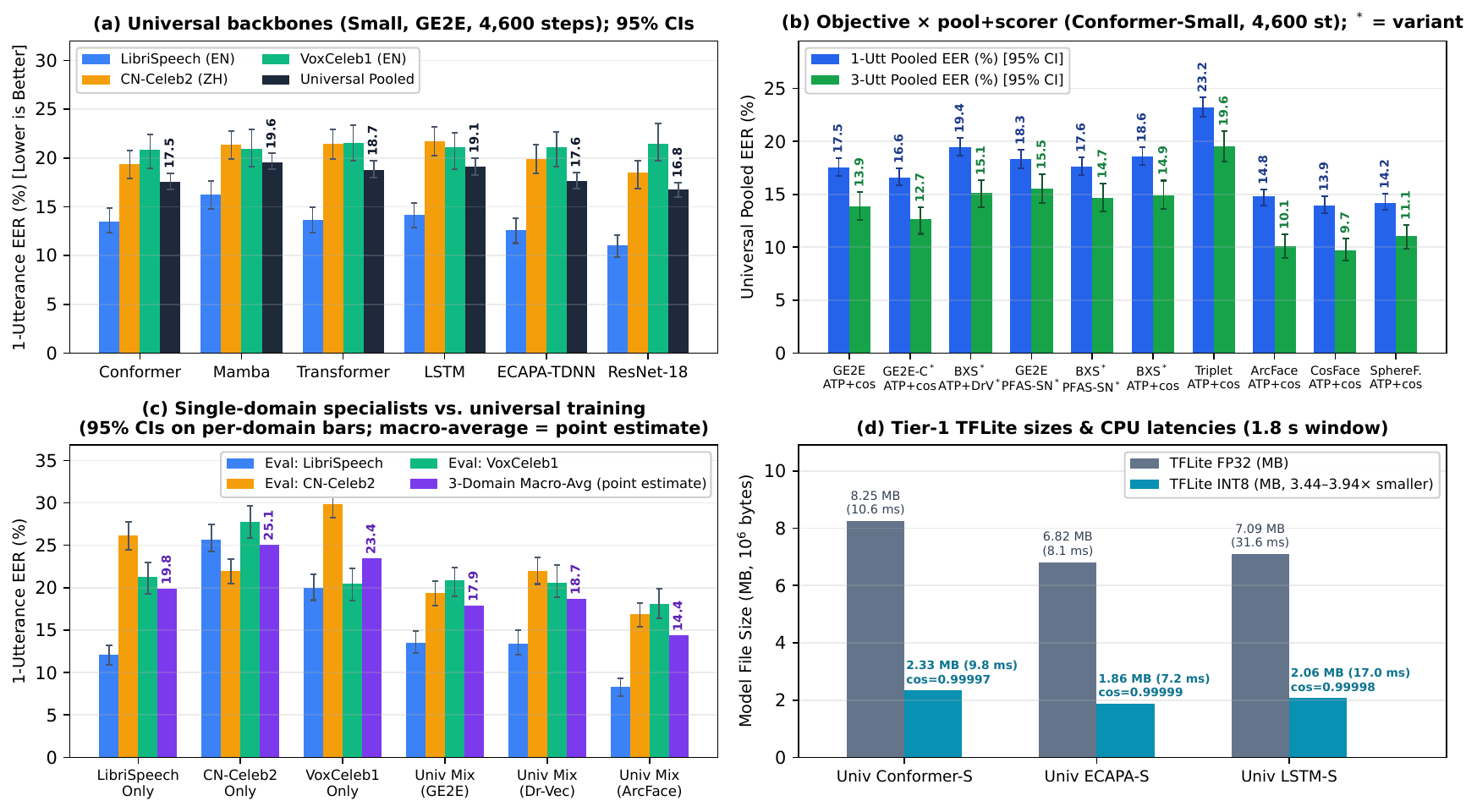}
    \caption{Summary of the \numModels-model Tier-1 controlled benchmark (seed 42; 95\pct{} bootstrap CIs). \textbf{(a)} Universal Small backbones under GE2E softmax (4,600 steps); \textbf{(b)} objective $\times$ scorer comparison on Universal Conformer-Small; \textbf{(c)} single-domain specialists vs.\ universal multi-domain training; \textbf{(d)} TFLite FP32 vs.\ INT8 size, x86 CPU latency, and cosine fidelity on three Tier-1 Small encoders (the \tfliteRatioMin--\tfliteRatioMax$\times$ legend ratio spans all \numExportedModels{} exported models in Table~\ref{tab:tflite}).}
    \label{fig:benchmarks}
\end{figure*}

\begin{table*}[!t]
\centering
\caption{Representative single-domain specialists and converged Tier-1 universal models (raw EER in \pct; complete \numTotalModels-model tables in Appendix~\ref{app:model_zoo}).}
\label{tab:univ_highlights}
{\scriptsize
\setlength{\tabcolsep}{3pt}
\begin{tabular}{@{}lrrccccc@{}}
\toprule
\textbf{Model ID (\texttt{wq2012/*})} & \textbf{Steps} & \textbf{M par.} & \textbf{LS 1-utt} & \textbf{CN 1-utt} & \textbf{VOX 1-utt} & \textbf{Macro 1 / 3-utt} & \textbf{Pooled 1 / 3-utt} \\
\midrule
\texttt{ls\_conformer\_small\_arcface} & 2,400 & 2.03 & 8.13 & 21.80 & 17.65 & 15.86 / 12.00 & 16.23 / 12.40 \\
\texttt{ls\_conformer\_small\_ge2e} & 2,400 & 2.03 & 12.07 & 26.20 & 21.25 & 19.84 / 16.40 & 20.20 / 16.93 \\
\texttt{cn\_conformer\_small\_ge2e} & 1,600 & 2.03 & 25.63 & 21.93 & 27.75 & 25.11 / 20.97 & 25.68 / 21.23 \\
\texttt{vox\_conformer\_small\_ge2e} & 1,000 & 2.03 & 20.00 & 29.83 & 20.50 & 23.44 / 20.27 & 23.64 / 20.70 \\
\midrule
\texttt{univ\_conformer\_small\_arcface} & 4,600 & 2.03 & 8.27 & 16.93 & 18.05 & 14.42 / 9.83 & 14.80 / 10.10 \\
\texttt{univ\_conformer\_small\_sphereface} & 4,600 & 2.03 & 8.00 & 17.00 & 18.40 & 14.47 / 10.13 & 14.20 / 11.07 \\
\texttt{univ\_conformer\_small\_cosface} & 4,600 & 2.03 & \textbf{7.67} & \textbf{16.73} & \textbf{17.05} & \textbf{13.82} / \textbf{9.17} & \textbf{13.94} / \textbf{9.67} \\
\texttt{univ\_conformer\_small\_ge2e\_contrast} & 4,600 & 2.03 & 10.00 & 18.63 & 19.25 & 15.96 / 12.33 & 16.56 / 12.67 \\
\texttt{univ\_conformer\_small\_pfas\_ge2e} & 4,600 & 2.16 & 12.57 & 20.60 & 20.40 & 17.86 / 14.70 & 18.31 / 15.53 \\
\texttt{univ\_lstm\_small\_ge2e} & 4,600 & 1.71 & 14.17 & 21.73 & 21.10 & 19.00 / 14.37 & 19.14 / 14.87 \\
\texttt{univ\_conformer\_small\_pfas} & 4,600 & 2.16 & 11.73 & 20.93 & 19.45 & 17.37 / 14.37 & 17.60 / 14.70 \\
\texttt{univ\_resnet\_small\_ge2e} & 4,600 & 2.24 & 11.03 & 18.47 & 21.45 & 16.98 / 12.10 & 16.79 / 12.57 \\
\texttt{univ\_conformer\_small\_ext\_softmax} & 4,600 & 2.03 & 13.03 & 20.80 & 21.50 & 18.44 / 13.90 & 18.61 / 14.93 \\
\texttt{univ\_conformer\_small\_ge2e} & 4,600 & 2.03 & 13.47 & 19.40 & 20.85 & 17.91 / 13.97 & 17.54 / 13.87 \\
\texttt{univ\_conformer\_small\_dr\_vectors} & 4,600 & 2.09 & 13.43 & 21.93 & 20.60 & 18.66 / 14.50 & 19.43 / 15.13 \\
\texttt{univ\_conformer\_tiny\_ge2e} & 4,600 & 0.69 & 12.10 & 18.73 & 20.60 & 17.14 / 13.07 & 16.93 / 13.03 \\
\texttt{univ\_conformer\_base\_ge2e} & 4,600 & 4.55 & 12.83 & 19.53 & 21.90 & 18.09 / 13.77 & 17.90 / 14.40 \\
\texttt{univ\_ecapa\_tdnn\_small\_ge2e} & 4,600 & 1.68 & 12.60 & 19.93 & 21.10 & 17.88 / 14.00 & 17.62 / 14.07 \\
\texttt{univ\_transformer\_small\_ge2e} & 4,600 & 1.24 & 13.63 & 21.43 & 21.55 & 18.87 / 14.40 & 18.73 / 14.87 \\
\texttt{univ\_mamba\_small\_ge2e} & 4,600 & 1.03 & 16.23 & 21.37 & 20.95 & 19.52 / 15.87 & 19.57 / 16.57 \\
\bottomrule
\end{tabular}

}
\end{table*}

\subsection{Controlled \numModels-Model Multi-Domain Findings}
\label{sec:eval_controlled}

Figure~\ref{fig:benchmarks} and Table~\ref{tab:univ_highlights} summarize key trends across the \numModels{} Tier-1 models (full tables and seven ablation studies in Appendices~\ref{app:model_zoo}--\ref{app:controls}):
\begin{enumerate}[leftmargin=*,nosep,label=(\arabic*)]
    \item \textbf{Multi-domain training wins all \univWinsPooledOne/\numMatchedPairs{} augmentation-matched pairs.} Single-domain models excel in domain (\codeid{ls\_conformer\_small\_cosface}: \lsCosLsOne\pct{} on LibriSpeech) but degrade severely out of domain (\lsArcCnOne\pct{} on CN-Celeb2). Trained under the identical \codeid{controlled\_v050} MUSAN+RIR shard pipeline, universal models beat matched LibriSpeech specialists across pooled 1-utt, macro 1-utt, and pooled 3-utt EER in \textbf{all \univWinsPooledOne/\numMatchedPairs{} pairs} by \univGainPooledOneMin--\univGainPooledOneMax{} percentage points (Table~\ref{tab:univ_vs_ls}). An auxiliary \matchedUtts-utterance subsample trained at matched 2,400 steps via un-reverberated \texttt{FeatureCache} likewise lowers pooled 1-utt EER from \lsSmallPooledOne\pct{} to \matchedTwentyFourPooledOne\pct{} ($-\matchedGainPooledOne$\,pp; pipeline difference analyzed in Appendix~\ref{app:controls}).
    \item \textbf{Objectives, backbones, and rank stability.} With linear margin warm-up ($T_{\text{mw}}{=}500$), angular-margin classifiers lead Tier~1 (\texttt{cosface}: \univCosPooledOne/\univCosPooledThree\pct{}; \texttt{sphereface}: \univSpherePooledOne\pct{}; Sub-Center \texttt{arcface}: \univArcPooledOne\pct{}), ahead of hybrid \codeid{ge2e\_contrast} (\univContrastPooledOne\pct{}), \codeid{ge2e\_softmax} (\univSmallPooledOne\pct{}), PFAS-SN (\univPfasPooledOne\pct{}), and Dr-Vectors (\univDrPooledOne\pct{}). Among Small GE2E backbones, 2-D SE-ResNet-18 (\univResnetPooledOne\pct{}), Conformer (\univSmallPooledOne\pct{}), and BatchNorm ECAPA-TDNN (\univEcapaSPooledOne\pct{}) lead. Pooled 1-utt rankings correlate significantly with the disjoint VoxCeleb1-O 10-speaker subset both within Tier~1 ($\rho = \spearmanPooledVox$, $p = \spearmanPooledVoxP$) and across all \numTotalModels{} models ($\rho = \spearmanAllPooledVox$, $p = \spearmanAllPooledVoxP$), with 3-seed standard deviation of \univSeedPooledOneStd--\ecapaSeedPooledOneStd\pct{} on Universal models (Table~\ref{tab:seed_floor}).
\end{enumerate}

\subsection{Production Deployment: Dynamic ONNX, Multi-Window TFLite, and Bundled Calibration}
\label{sec:eval_tflite}
In \texttt{v0.8.0}, non-XLA \texttt{jax2tf} lowering to pure \codeid{TFLITE\_BUILTINS} over a fixed \tfliteWindowFrames-frame (\tfliteWindowSec\,s) window achieved tight INT8 fidelity ($\cos{=}\tfliteCosMeanMin$--$\tfliteCosMeanMax$, $\le \tfliteEerDeltaMax$\,pp FP32$\to$INT8 shift, \tfliteRatioMin--\tfliteRatioMax$\times$ compression across all \numExportedModels{} exported encoders / \numTflite{} binaries in Table~\ref{tab:tflite}, Appendix~\ref{app:tflite}), but restricting $\sim$7--8\,s VoxCeleb1-O recordings to a single \tfliteWindowSec\,s crop raised EER by $2.2$--$3.8\times$ vs.\ full-utterance masked JAX. \texttt{FlaxSpeaker v0.9.0} closes this deployment gap through three mechanisms (Table~\ref{tab:onnx_tflite_v090} and Figure~\ref{fig:v090_prod}(b)):
\begin{enumerate}[leftmargin=*,nosep,label=(\arabic*)]
    \item \textbf{True dynamic-length $(B,T,80)$ ONNX export (\codeid{ONNXSpeakerRunner}):} Lowering JAX encoders to ONNX opset~17 with dynamic batch and time axes enables zero-JAX deployment via \codeid{onnxruntime} with exact numerical parity ($\cos(\text{JAX}, \text{ONNX FP32}) = 1.000000$ across all \vNineOnnxNumModels{} benchmarked flagships): \texttt{ERes2Conformer-XL} achieves \textbf{\edgeXlOnnxFpEer\pct{} FP32 / \edgeXlOnnxIntEer\pct{} INT8} (\edgeXlOnnxIntMB\,MB), \texttt{XL-Diar-Adapt} achieves \textbf{\edgeXlAdaptOnnxFpEer\pct{} / \edgeXlAdaptOnnxIntEer\pct{}}, \texttt{V2-Diar} achieves \textbf{\edgeVtwoDiarOnnxFpEer\pct{} / \edgeVtwoDiarOnnxIntEer\pct{}} (\edgeVtwoDiarOnnxIntMB\,MB), and compact \flagBaseDiarParamsM\,M \texttt{Base-Diar} achieves \textbf{\edgeBaseDiarOnnxFpEer\pct{} / \edgeBaseDiarOnnxIntEer\pct{}} in just \textbf{\edgeBaseDiarOnnxIntMB\,MB} ($71.1$\,ms CPU).
    \item \textbf{Overlapping multi-window TFLite averaging:} Averaging $L_2$-normalized embeddings over 50\pct{}-overlapping \tfliteWindowSec\,s TFLite windows (\codeid{TFLiteSpeakerRunner(..., multi\_window=True)}) slashes TFLite VoxCeleb1-O EER by $2.2$--$2.8\times$ without changing the TFLite graph: \edgeXlTflSwFpEer\pct{} $\to$ \textbf{\edgeXlTflMwFpEer\pct{} FP32 / \edgeXlTflMwIntEer\pct{} INT8} on \texttt{XL}, \edgeXlAdaptTflSwFpEer\pct{} $\to$ \textbf{\edgeXlAdaptTflMwFpEer\pct{} / \edgeXlAdaptTflMwIntEer\pct{}} on \texttt{XL-Diar-Adapt}, and \edgeBaseDiarTflSwFpEer\pct{} $\to$ \textbf{\edgeBaseDiarTflMwFpEer\pct{} / \edgeBaseDiarTflMwIntEer\pct{}} on \texttt{Base-Diar}.
    \item \textbf{Zero-config bundled calibration (\vNineCalibNumModels{} flagships):} Every cosine flagship repository ships an 1,800-speaker strictly zero-VoxCeleb1 AS-Norm cohort (\codeid{cohort\_centroids.npz}, $\sim$830\,KB) and a pure-NumPy QMF calibrator (\codeid{calibration.json}, 670\,B) loaded automatically by \codeid{from\_pretrained()} and invoked via \codeid{model.verify(..., calibrate=True)}, lowering VoxCeleb1-O EER across all \vNineCalibNumModels/\vNineCalibNumModels{} flagships (\flagXlVoxRaw\pct{} $\to$ \textbf{\edgeXlCalibQmfEer\pct{}} on \texttt{XL}; \flagXlAdaptVoxRaw\pct{} $\to$ \textbf{\edgeXlAdaptCalibQmfEer\pct{}} on \texttt{XL-Diar-Adapt}; \flagXlVoxTwoVoxORaw\pct{} $\to$ \textbf{\edgeXlVoxTwoCalibQmfEer\pct{}} on \texttt{XL-Vox2-Diar}; \flagBaseDiarVoxORaw\pct{} $\to$ \textbf{\edgeBaseDiarCalibQmfEer\pct{}} on \texttt{Base-Diar}).
\end{enumerate}

\begin{table*}[!t]
\centering
\caption{Closing the on-device deployment gap on official VoxCeleb1-O (37,611 trials; EER in \pct): full-sequence JAX vs.\ fixed 1.8\,s single-window TFLite vs.\ 50\pct{}-overlap multi-window TFLite vs.\ true dynamic-length $(B,T,80)$ zero-JAX ONNX.}
\label{tab:onnx_tflite_v090}
{\scriptsize
\resizebox{0.99\textwidth}{!}{
\begin{tabular}{@{}lcccccc@{}}
\toprule
\textbf{Model (Params)} & \textbf{JAX} & \textbf{TFLite 1-Win} & \textbf{TFLite Multi-Win} & \textbf{ONNX Dynamic} & \textbf{cos(JAX,ONNX)} & \textbf{ONNX Size} \\
 & (Raw) & (FP32) & (FP32/INT8) & (FP32/INT8) & (FP32/INT8) & (FP32/INT8 MB) \\
\midrule
\href{https://huggingface.co/wq2012/univ_full_ecapa_c1024_arcface}{ECAPA-c1024 (14.9M)} & 2.54 & 5.84 & 2.95/3.02 & \textbf{2.54}/2.56 & 1.000000/0.9961 & 56.9/14.7 \\
\href{https://huggingface.co/wq2012/univ_full_resnet34_arcface}{SE-ResNet-34 (24.6M)} & 1.81 & 4.26 & 2.07/2.09 & \textbf{1.81}/1.78 & 1.000000/0.9985 & 94.0/24.0 \\
\href{https://huggingface.co/wq2012/univ_full_eres2conformer_base_diar}{ERes2Conf-Base-Diar (7.25M)} & 1.12 & 2.73 & 1.41/1.42 & \textbf{1.12}/1.14 & 1.000000/0.9976 & 28.3/8.2 \\
\href{https://huggingface.co/wq2012/univ_full_eres2conformer_v2_diar}{ERes2Conf-V2-Diar (36.3M)} & 0.64 & 1.91 & 0.87/0.89 & \textbf{0.63}/0.65 & 1.000000/0.9980 & 139.6/36.7 \\
\href{https://huggingface.co/wq2012/univ_full_eres2conformer_xl}{ERes2Conf-XL (64.4M)} & 0.44 & 1.67 & 0.59/0.60 & \textbf{0.44}/0.46 & 1.000000/0.9975 & 246.8/63.9 \\
\href{https://huggingface.co/wq2012/univ_full_eres2conformer_xl_diar_adapt}{ERes2Conf-XL-Diar-Adapt (64.4M)} & 0.47 & 1.58 & 0.69/0.68 & \textbf{0.47}/0.49 & 1.000000/0.9977 & 246.8/63.9 \\
\bottomrule
\end{tabular}
}
}
\end{table*}

\section{Limitations}
\label{sec:limitations}
\begin{itemize}[leftmargin=*,nosep]
    \item \textbf{From-scratch supervision vs.\ SSL frontends:} All \numTotalModels{} checkpoints train from scratch on labeled speech ($\le \allParamsMaxM$\,M parameters) without $>300$\,M-parameter self-supervised pretraining \cite{chen2022wavlm}; integrating SSL frontends is left to future work.
    \item \textbf{\texttt{VoxCeleb1-dev} training scope on earlier models:} While earlier \texttt{v0.5}--\texttt{v0.8} Tier-2 models included speaker-disjoint \texttt{VoxCeleb1-dev} (1,211 speakers; precluding Vox1-E/H on those checkpoints), \texttt{v0.9.0} resolves this for strict apples-to-apples comparison by releasing \texttt{Base-Diar} (\flagBaseDiarParamsM\,M) and \texttt{XL-Vox2-Diar} (\flagXlVoxTwoParamsM\,M) trained with zero VoxCeleb1 exposure and evaluated across all $1.17\text{M}$ VoxCeleb1-O/E/H trials (Table~\ref{tab:vox1_oeh}).
    \item \textbf{Low-FAR calibration under QMF:} Balanced-prior logistic QMF improves EER across all \numFlagshipModels{} flagships but can raise $\minDCF_{0.01}$ at the extreme $P_{\text{target}}{=}0.01$ tail; raw or AS-Norm scores (or prior-weighted calibration) remain preferable for high-security low-FAR operating points.
    \item \textbf{Edge export scope \& neural VAD:} Dynamic ONNX and multi-window TFLite resolve the single-window truncation gap for cosine-scored encoders (including \flagBaseDiarParamsM\,M \texttt{Base-Diar} at \edgeBaseDiarOnnxIntMB\,MB), while pair-dependent \texttt{Dr-Vectors} and \texttt{Hybrid-PFAS} scorers currently execute in JAX; our end-to-end diarizer ships an energy VAD (Oracle-VAD Auto-$K$ DER in Table~\ref{tab:diarization_der}) and can be paired with an external neural VAD for reverberant far-field rooms.
    \item \textbf{Single-seed Tier-2 runs:} Tier-2 accelerator runs use a single random seed (\texttt{seed=42}); multi-seed variance is measured on Tier-1 CPU models (Table~\ref{tab:seed_floor}).
\end{itemize}

\section{Conclusion}
\label{sec:conclusion}
FlaxSpeaker (\texttt{v0.9}) provides a production-ready Apache-2.0 JAX/Flax speaker verification and diarization framework alongside a \numTotalModels-checkpoint multi-domain model zoo. Uniting \texttt{SimAM-ERes2Conformer} (\flagBaseDiarParamsM\,M \texttt{Base} to \flagXlParamsM\,M \texttt{XL}), \texttt{Context-ATP}, Inter-TopK Sub-Center ArcFace with Clean-$K_{\text{sc}}{=}3$ LMFT, overlap-subtracted 7-corpus diarization adaptation, frozen-trunk \texttt{Hybrid-PFAS}, end-to-end spectral diarization, zero-config bundled calibration, and dynamic-length zero-JAX ONNX deployment enables unified open-source models to achieve \flagXlAdaptVoxQmf\pct{} VoxCeleb1-O QMF EER and \derXlAdaptMacroAuto\pct{} 4-corpus NIST DER (\texttt{XL-Diar-Adapt}), \flagXlVoxTwoVoxQmf\pct/\flagXlVoxTwoVoxEAsn\pct/\flagXlVoxTwoVoxHRaw\pct{} strict zero-Vox1 VoxCeleb1-O/E/H EER and \flagXlVoxTwoCnMulti\pct{} CN-Celeb-E Multi-Enroll (\texttt{XL-Vox2-Diar}), \flagBaseDiarVoxQmf\pct/\flagBaseDiarVoxEAsn\pct/\flagBaseDiarVoxHRaw\pct{} and \derBaseDiarMacroAuto\pct{} NIST DER in \edgeBaseDiarOnnxIntMB\,MB (\texttt{Base-Diar}), \flagXlDiarPfasMacroWsQmf\pct{} 4-corpus diarization SV (\texttt{XL-Diar-PFAS}), and \flagVtwoPfasCnMulti\pct{} CN-Celeb-E Multi-Enroll (\texttt{V2-PFAS}), with lossless dynamic ONNX (\edgeXlOnnxFpEer\pct/\edgeXlOnnxIntEer\pct{} on \texttt{XL}) and multi-window TFLite (\edgeXlTflMwFpEer\pct/\edgeXlTflMwIntEer\pct{}) deployment.

\FloatBarrier
\bibliographystyle{plainnat}
\bibliography{references}

\clearpage
\onecolumn
\appendix
\makeatletter
\newcommand{\@seccntformat@section}[1]{Appendix~\csname the#1\endcsname.\quad}
\renewcommand{\@seccntformat}[1]{%
  \ifcsname @seccntformat@#1\endcsname
    \csname @seccntformat@#1\endcsname{#1}%
  \else
    \csname the#1\endcsname\quad
  \fi}
\makeatother
\newcolumntype{L}[1]{>{\raggedright\arraybackslash}p{#1}}

\section{Codebase, Deviations from Source Papers, CLI Workflow, and Verification Suite}
\label{app:codebase}

\textbf{FlaxSpeaker} (\texttt{v0.9}) is released under the Apache License 2.0:

\vspace{0.4em}
\noindent{\footnotesize
\begin{tabular}{@{}L{4.4cm}L{12.2cm}@{}}
\toprule
\textbf{Resource} & \textbf{Public URL / identifier} \\
\midrule
GitHub code repository & \url{https://github.com/wq2012/FlaxSpeaker} \\
PyPI package & \url{https://pypi.org/project/flaxspeaker/} (\texttt{pip install -U flaxspeaker}) \\
Hugging Face core flagships (6 models) & \url{https://huggingface.co/collections/wq2012/flaxspeaker} \\
Hugging Face ablation \& baseline zoo (55 models) & \url{https://huggingface.co/collections/wq2012/flaxspeaker-ablation-zoo} \\
Recommended flagship checkpoints & \href{https://huggingface.co/wq2012/univ_full_eres2conformer_xl_diar_adapt}{\codeid{xl\_diar\_adapt}} (\flagXlAdaptParamsM\,M; \flagXlAdaptVoxQmf\pct{} Vox1-O / \derXlAdaptMacroAuto\pct{} DER), \href{https://huggingface.co/wq2012/univ_full_eres2conformer_xl_vox2_diar}{\codeid{xl\_vox2\_diar}} (\flagXlVoxTwoParamsM\,M; strict 0-Vox1 Vox1-O/E/H), \href{https://huggingface.co/wq2012/univ_full_eres2conformer_base_diar}{\codeid{base\_diar}} (\flagBaseDiarParamsM\,M; \edgeBaseDiarOnnxIntMB\,MB ONNX INT8), \href{https://huggingface.co/wq2012/univ_full_eres2conformer_xl_diar_pfas}{\codeid{xl\_diar\_pfas}} (\flagXlDiarPfasParamsM\,M; Hybrid-PFAS) \\
Gradio demo (real live inference) & \codeid{hf\_space/app.py} in the GitHub repository (runs full-utterance JAX inference; \texttt{auto\_threshold} uses raw-score operating points from the 80-speaker controlled \codeid{universal\_pooled} split) \\
Result archives & \codeid{pretrained\_models/*.json} (\numTotalModels-model benchmark, Tier-2 flagship results, \texttt{v0.9.0} 4-corpus NIST DER, dynamic ONNX / multi-window TFLite \& bundled zero-Vox1 calibration, strict zero-Vox1 VoxCeleb1-O/E/H, \texttt{v0.8.0} 7-corpus diarization SV \& 7-arm adaptation ablation, \texttt{v0.7.0} 7-arm + horizon ablation, 3-arm \texttt{SimAM-ERes2Conformer} ablation, 16-config PFAS sweep, 7-group ablations, Phase-1 5,000-step pilot, Vox1-O subset, 3-seed / own-horizon / matched-data controls, step-0 fingerprints) \\
Table \& figure generators & \codeid{scripts/generate\_paper\_tables.py}, \codeid{scripts/generate\_report\_tables.py}, \codeid{scripts/generate\_figures.py} \\
\bottomrule
\end{tabular}}
\vspace{0.5em}

\subsection{Deviations from the Source Papers}
\label{app:deviations}
Table~\ref{tab:arch_alignment} contrasts what the four source papers \cite{wan2018generalized,pelecanos2021dr,wang2022attentive,pelecanos2022parameter} specify in their public text, what the released \texttt{v0.9} FlaxSpeaker checkpoints configure, and which preset recovers the exact paper architecture (all four \texttt{pure\_paper\_mode=True} presets are benchmarked at 4,600 steps in Table~\ref{tab:ablations}, Study~7).

\begin{table}[ht]
\centering
\caption{Source papers (public text) versus released \texttt{v0.9} FlaxSpeaker checkpoints versus paper-faithful presets. $^{*}$ marks FlaxSpeaker variants.}
\label{tab:arch_alignment}
{\scriptsize
\renewcommand{\arraystretch}{0.95}
\begin{tabular}{@{}L{2.3cm}L{4.4cm}L{5.6cm}L{3.9cm}@{}}
\toprule
\textbf{Component} & \textbf{Source paper (public text)} & \textbf{Released \texttt{v0.9} zoo checkpoints} & \textbf{Paper-faithful preset} \\
\midrule
Training budget / data & GE2E: $\sim$36\,M utterances, 18\,K speakers, $N{=}64$, $M{=}10$ \cite{wan2018generalized}; Dr-Vectors / PFAS: 16 speakers $\times$ 8 utterances, 500\,k steps \cite{pelecanos2021dr,pelecanos2022parameter} & Tier~1: 4,600 steps (Univ, 381 spk), 2,400--2,600 (LS, 232 spk), 1,600--1,800 (CN, 119 spk), 1,000 (VOX, 30 spk); Tier~2: 16,000--162,000 \texttt{jax.pmap} steps on 4--8 TPU devices across \flagshipSpks--\sevenCorpSpks{} speakers (\flagConfUttsM--\flagXlAdaptUttsM\,M clean utts / up to \sevenCorpItems{} augmented items, incl.\ 3.6\,s \texttt{v0.5.0} or 5.0--5.8\,s / bimodal Clean-$K_{\text{sc}}{=}3$ LMFT); $T \sim \mathcal{U}(90,180)$ / $\mathcal{U}(120,240)$; seed 42 & Tested at 4,600 steps on Universal in Table~\ref{tab:ablations} (Study~7) \\
GE2E encoder & 3 $\times$ LSTM-768 with 256-D projections, linear output \cite{wan2018generalized} & \texttt{*\_lstm\_*}: 3 $\times$ LSTM-256, no projection, per-layer LayerNorm + residual, ASP pooling, nonlinear bottleneck (\univLstmPooledOne\pct{} EER) & \path{icassp2018_ge2e_config(pure_paper_mode=True)} (\pfGePooledOne\pct{} EER) \\
GE2E contrast loss & Eq.~7 & \texttt{*\_ge2e\_contrast}: hybrid contrast surrogate$^{*}$ (value Eq.~7; gradient $0.25$\,Eq.~7 $+ 0.25$\,BCE $+ 0.50$\,softmax-CE), $b_0{=}{-1}$, $b$ grad scale 0.5 & \path{ge2e_contrast_surrogate=false} (default) \\
Extended-set softmax & Eq.~2 (pure) \cite{pelecanos2021dr} & \texttt{*\_ext\_softmax}, \texttt{*\_dr\_vectors}, \texttt{*\_pfas}: blended$^{*}$ $0.5$ row + $0.5$ extended-set with $-\log N$ shift (\xsBlendPooledOne\pct{} vs.\ \xsPurePooledOne\pct{} pure) & \path{pure_extended_set=true} \\
Dr-Vector scorer & 256-D = 200 base + 56 side dims; 3 $\times$ 256 leaky-ReLU(0.2); weighted sum; score = cosine + net; trainable affine \cite{pelecanos2021dr} & Tier~1 \texttt{*\_dr\_vectors}: cosine over all 192 dims, hidden $(128, 64)$ ReLU + LayerNorm, linear readout, $\lambda_{\text{res}}{=}0.25$$^{*}$ (\univDrPooledOne\pct{} EER); Tier~2 \codeid{univ\_full\_conformer\_large\_dr\_vectors}: 3-term cosine expansion, $(256, 128)$ ReLU + LN, $\lambda_{\text{res}}{=}0.20$, trainable affine (\flagDrVoxQmf\pct{} Vox1-O QMF) & \path{interspeech2021_dr_vectors_config(pure_paper_mode=True)} (\pfDrPooledOne\pct{} EER) \\
ATP / Context-ATP pooling & single head, linear-sigmoid frame weights, weighted mean and std \cite{wang2022attentive,pelecanos2022parameter} & $d_a{=}128$ tanh bottleneck, $N_h{=}4$ channel-subspace heads$^{*}$; \texttt{catp} ($N_h{=}16$, global $[\bar{\mu};\bar{\varsigma}]$ context + BN-neck) on \texttt{SimAM-ERes2Conformer} & \path{attention_dim=0}, \path{num_heads=1}, \path{subspace_heads=false} \\
PFAS / Hybrid-PFAS head & ATP $\to$ affine + ReLU (512) $\to$ linear; best tied system 32 keys, 2,048-D total \cite{pelecanos2022parameter} & Tier~1 PFAS-SN$^{*}$: $4\times(32+128)=640$\,D (\univPfasPooledOne\pct{} EER); Tier~2 \texttt{Hybrid-PFAS}$^{*}$ (\texttt{xl\_diar\_pfas}, \texttt{v2\_pfas}, \texttt{xl\_pfas}, \texttt{large\_pfas}): frozen $256$-D cosine + $8\times(32+96)$ PFAS-SN (\textbf{\flagXlDiarPfasMacroWsQmf\pct{}} 4-corp.\ Diar SV, \textbf{\flagVtwoPfasCnMulti\pct{}} CN-E Multi, \textbf{\flagXlDiarPfasVoxQmf\pct{}} Vox1-O QMF) & \path{odyssey2022_pfas_config(pure_paper_mode=True)}: 32 $\times$ (16 + 48) (\pfPfasPooledOne\pct{} EER) \\
Conformer / Backbones & 12 blocks $\times$ 512, 4 heads, kernel 32, relative PE \cite{pelecanos2022parameter}; stacked frames \cite{wang2022attentive} & Tier~1: 2--4 blocks $\times$ 128--256; Tier~2: \texttt{SimAM-ERes2Conformer} \texttt{XL-Diar-Adapt} (\flagXlAdaptParamsM\,M, \textbf{\flagXlAdaptVoxQmf\pct{}} Vox1-O / \textbf{\derXlAdaptMacroAuto\pct{}} DER), \texttt{XL-Vox2-Diar} (\flagXlVoxTwoParamsM\,M, 0-Vox1), \texttt{Base-Diar} (\flagBaseDiarParamsM\,M, 0-Vox1), \texttt{XL} (\flagXlVoxQmf\pct{}), \texttt{V2-Diar}/\texttt{V2-Large}, \texttt{Large}, SE-ResNet-34 (\flagResnetVoxQmf\pct{}), Conformer-Large (\flagConfVoxQmf\pct{}), ECAPA \texttt{c1024} (\flagEcapaVoxQmf\pct{}) & \path{odyssey2022_conformer_atp_config(pure_paper_mode=True)}$^{\P}$ (\pfAtpPooledOne\pct{} EER) \\
Frontend & 128-D stacked log-Mel with AGC \cite{pelecanos2022parameter}; 40-D log-Mel \cite{wan2018generalized} & 80-D natural-log Mel, peak AGC, 26\,dB energy VAD, CMVN (AGC/VAD ablated in Study~6) & --- \\
Augmentation & waveform multi-style training with room simulation & Released Tier~1 (\codeid{controlled\_v050}) \& Tier~2 (\flagEresShards--\sevenCorpShards{} \texttt{float16} shards in \texttt{v0.6.0}--\texttt{v0.9.0}): MUSAN (0--20\,dB) + RIRs + 3-way speed perturb + SpecAugment; un-sharded \texttt{FeatureCache} runs: online feature-domain noise (SNR 12--20\,dB) or SpecAugment & --- \\
Evaluation & large non-public multi-enrollment sets & Full-utterance masked eval ($\le 3{,}000$ frames = 30\,s); Tier~1: 80 held-out speakers + Vox1-O 10-spk subset; Tier~2: official VoxCeleb1-O/E/H (37,611 / 579,818 / 550,894), CN-Celeb-E (3,484,292), LibriSpeech \texttt{test-clean} (10,000 / 3,000), 4-corpus Diarization SV (82,000), and 59-session NIST DER (16.83\,h) & --- \\
\bottomrule
\end{tabular}%
\vspace{0.2em}

\noindent\parbox{\textwidth}{\scriptsize $^{\P}$Sets \texttt{subsample\_after\_layer = 3}, placing $2\times$ frame stacking mid-stack on $\ge 4$-layer variants (\texttt{base}/\texttt{large}/\texttt{xl}, matching the 12-layer Odyssey 2022 encoder) and after the 3rd block on 3-layer \texttt{small}.}
}
\end{table}

\clearpage
\subsection{Module Reference, CLI Workflow, and Automated Quality Control}
Table~\ref{tab:module_map} maps every module in the \texttt{flaxspeaker} (\texttt{v0.9}) package to its paper section and functionality. Automated unit tests in \texttt{tests.py} (100 tests) verify padding-mask invariance ($\le 5\times10^{-5}$) across all seven backbones, RTTM/CTM/JSONL overlap-collar subtraction and pause merging in \texttt{diarization\_prep.py}, end-to-end spectral diarization and NIST DER scoring in \texttt{diarization.py}, zero-JAX dynamic ONNX export and \texttt{ONNXSpeakerRunner}, multi-window \texttt{TFLiteSpeakerRunner}, bundled zero-Vox1 AS-Norm/QMF calibration, \texttt{flaxspeaker} CLI and \texttt{Trainer}, clean-room open-source isolation, and step-0 loss fingerprints across all \numTotalModels{} checkpoints.

\begin{table}[ht]
\centering
\caption{Module-by-module mapping of the \texttt{flaxspeaker} (\texttt{v0.9}) package.}
\label{tab:module_map}
{\footnotesize
\begin{tabular}{@{}L{4.8cm}L{1.6cm}L{10.4cm}@{}}
\toprule
\textbf{Package module} & \textbf{Section} & \textbf{Functionality} \\
\midrule
\texttt{configs.py}, \texttt{resources.py}, \texttt{\_\_main\_\_.py} & \S\ref{sec:arch} & Typed dataclasses (\texttt{ExperimentConfig}, \texttt{ERes2ConformerConfig}, \ldots), strict YAML/dict key validation, paper presets with \texttt{pure\_paper\_mode}, polite CPU/RSS guardrails, and \texttt{flaxspeaker} CLI (\texttt{verify}, \texttt{embed}, \texttt{diarize}, \texttt{models}, \texttt{export}). \\
\texttt{dataset.py}, \texttt{generate\_csv.py}, \texttt{diarization\_prep.py}, \texttt{diarization.py} & \S\ref{sec:eval_setup}, \S\ref{sec:eval_diarization} & Multi-corpus loaders, RTTM/CTM/JSONL $0.10$\,s overlap-collar subtraction \& pause merging (\texttt{extract\_clean\_speaker\_segments}), end-to-end sliding-window spectral speaker diarization (\texttt{diarize\_audio}, \texttt{EigenGapType.NormalizedDiff}), NIST RTTM I/O, and Hungarian-matched DER scoring (\texttt{compute\_diarization\_error\_rate} / \texttt{compute\_der}). \\
\texttt{vad.py}, \texttt{feature\_extraction.py}, \texttt{waveform\_aug.py}, \texttt{shard\_cache.py}, \texttt{specaug.py} & \S\ref{sec:frontend} & Peak AGC, adaptive energy/spectral VAD (Eq.~\ref{eq:vad_thresh}), 80-D log-Mel + CMVN, MUSAN + RIR + speed perturbation, \texttt{float16} \texttt{ShardedFeatureStore} \& \texttt{WindowedMultiDomainSampler} (with \texttt{exclude\_speaker\_prefixes}), and narrowband/tilt SpecAugment. \\
\texttt{backbones.py} & \S\ref{sec:backbones} & \texttt{ModernSpeakerEncoder}; \texttt{SimAM-ERes2Conformer} (\texttt{Base-7.25M}, \texttt{Large}, \texttt{V2-Large}, \texttt{XL}), Conformer, Transformer, Mamba, BN ECAPA-TDNN, SE-ResNet-18/34, (Bi)LSTM; BN-neck / FFN bottleneck. \\
\texttt{pooling.py} & \S\ref{sec:pooling} & ATP (Eqs.~\ref{eq:atp_weights}--\ref{eq:atp_stats}), Context-ATP (\texttt{catp}), \texttt{Hybrid-PFAS} (\texttt{hybrid\_pfas}), PFAS heads (\texttt{atp\_ffn}, PFAS-SN \texttt{shared\_nonlinear} / \texttt{dot} / \texttt{maxpool}), ASP, SAP, stats, mean, last, cumulative stats. \\
\texttt{losses.py}, \texttt{neural\_net.py}, \texttt{trainer.py} & \S\ref{sec:losses} & All 10 losses: Sub-Center ArcFace ($K_{\text{sc}}{=}3$) + Inter-TopK (Eq.~\ref{eq:subcenter_intertopk}), ArcFace, CosFace, SphereFace, softmax, GE2E, extended-set softmax \& BXS, pairwise, triplet; unified \texttt{Trainer}, \texttt{make\_pmap\_train\_step}, Clean-$K_{\text{sc}}{=}3$ LMFT, SWA, and exact population \texttt{BatchNorm} recalibration. \\
\texttt{scoring.py} & \S\ref{sec:losses} & Cosine, \texttt{DecisionResidualNetwork} (Eq.~\ref{eq:dr_vectors}), PFAS / \texttt{Hybrid-PFAS} scoring (Eqs.~\ref{eq:pfas_attn}--\ref{eq:pfas_score}), length-weighted multi-enroll aggregation, Top-180 / Top-200 / Top-300 AS-Norm, pure-NumPy \texttt{QualityMeasureCalibrator} (QMF-v1 \& QMF-v2), and \texttt{fuse\_scores}. \\
\texttt{evaluation.py}, \texttt{export.py}, \texttt{onnx\_runtime.py}, \texttt{hf\_compat.py}, \texttt{model\_card.py} & \S\ref{sec:eval}, \S\ref{sec:eval_tflite} & Length-bucketed full-utterance inference (\texttt{extract\_embeddings\_batch}), bundled zero-Vox1 calibration auto-loading, true dynamic-length $(B,T,80)$ ONNX export \& zero-JAX \texttt{ONNXSpeakerRunner}, single-/multi-window \texttt{TFLiteSpeakerRunner}, and HF Hub integration. \\
\bottomrule
\end{tabular}%
}
\end{table}

{\scriptsize
\begin{verbatim}
pip install -U flaxspeaker
flaxspeaker verify --model wq2012/univ_full_eres2conformer_xl_diar_adapt --calibrate a.wav b.wav
flaxspeaker diarize --model wq2012/univ_full_eres2conformer_xl_diar_adapt meeting.wav --rttm out.rttm
flaxspeaker export --model wq2012/univ_full_eres2conformer_base_diar --output_dir ./out --onnx --int8
bash recipes/voxceleb/run.sh --stage 1 --stop_stage 5
\end{verbatim}
}

\FloatBarrier
\section{Configuration Flags, Symbols, and Defaults}
\label{app:flags}
Table~\ref{tab:flags} maps the fields of \texttt{ExperimentConfig} to the unified mathematical symbols in Section~\ref{sec:arch} and the exact values used across all \numTotalModels{} released \texttt{v0.9} checkpoints versus paper-faithful presets.

\begin{table}[ht]
\centering
\caption{Mapping between \texttt{ExperimentConfig} fields, paper symbols, and values across the \numTotalModels{} released \texttt{v0.9} checkpoints.}
\label{tab:flags}
{\scriptsize
\setlength{\tabcolsep}{2.8pt}
\begin{tabular}{@{}L{5.3cm}L{3.8cm}L{4.3cm}L{3.0cm}@{}}
\toprule
\textbf{Field} & \textbf{Symbol / meaning} & \textbf{Released \texttt{v0.9} value} & \textbf{Paper preset} \\
\midrule
\texttt{vad.energy\_db\_threshold}, \texttt{apply\_agc} & dynamic-range term in Eq.~\ref{eq:vad_thresh}, peak AGC & 26\,dB, true & 26\,dB, true \\
\texttt{model.variable\_length\_training} & crop regime: $T \sim \mathcal{U}(\texttt{min\_seq\_len}, \texttt{seq\_len})$ if true & true across all \fpTotal{} checkpoints (\fpNumVariableExact{} \texttt{variable} + \fpNumVariableApprox{} \texttt{variable\_approx} + \fpNumBothApprox{} \texttt{both\_approx}) & true (default) \\
\texttt{model.min\_seq\_len}, \texttt{seq\_len} & Stage-1 variable-crop range + Stage-2 LMFT length (frames) & 90, 180 (Tier~1); 120--140 (168 on \texttt{Hybrid-PFAS}), 200--240 + 360 (\texttt{v0.5.0}) / 500--580 or bimodal 240/560 (\texttt{v0.6.0}--\texttt{v0.9.0}) LMFT & 90, 180 \\
\texttt{model.max\_eval\_seq\_len}, \texttt{eval.max\_eval\_frames\_cap} & evaluation center-crop cap ($0$ = unclipped up to cap) & $0$, $3{,}000$ frames (30\,s) across all \numTotalModels{} checkpoints & $0$, $3{,}000$ \\
\texttt{model.ecapa\_tdnn.use\_batch\_norm}, \texttt{norm\_after\_activation} & ECAPA-TDNN normalization & true, true & --- \\
\texttt{model.eres2conformer.width\_mult}, \texttt{num\_conformer\_layers} & SimAM-ERes2Conformer width, global blocks & 2.0; \texttt{Large}: 2 blocks (\texttt{1D-SE}, Stage 3+4 MFA); \texttt{Base}/\texttt{V2}/\texttt{XL}: 2/3/4 blocks (\texttt{use\_fwse}, Stage 2+3+4 MFA) & --- \\
\texttt{data.sharded\_cache\_dir}, \texttt{train.waveform\_aug.snr\_*} & offline MUSAN+RIR shards vs.\ online \texttt{FeatureCache} SNR & \codeid{controlled\_v050} (Tier~1) \& \codeid{universal\_full} / \codeid{diar\_full\_v080} (Tier~2) shards; 12--20\,dB if \texttt{sharded\_cache\_dir=""} & 12, 20 \\
\texttt{train.specaug.apply\_prob}, \texttt{narrowband\_prob}, \texttt{spectral\_tilt\_prob} & SpecAugment \& channel aug.\ probabilities & 0.5 (0.6 on ERes2Conf; 0.25 on Hybrid-PFAS); narrowband/tilt 0.20/0.25 on \texttt{InterAug} (\texttt{Base}/\texttt{V2}/\texttt{XL}) & 0.5, 0, 0 \\
\texttt{data.within\_domain\_prob}, \texttt{domain\_temp\_alpha} & $p_{\text{within}}$, $\alpha_{\text{dom}}$ in $p_d \propto |\mathcal{S}_d|^{\alpha_{\text{dom}}}$ & 0.75, 0.35 (Tier~1); Tier~2 weights $(0.52,0.36,0.12)$ (3-corp.) / $(0.33,0.24,0.08,0.20,0.15)$ (7-corp.), $p_{\text{within}}{=}1.0$ metric & --- \\
\texttt{loss.num\_speakers\_per\_batch}, \texttt{num\_utts\_per\_speaker} & episodic batch $N$, $M$ & 8, 4 (Tier~1); 64, 4 (\texttt{v0.5.0} metric); 128, 4 (\texttt{Hybrid-PFAS}) & 8, 4 (paper: 16--64 / 8--10) \\
\texttt{loss.ge2e\_init\_w}, \texttt{ge2e\_init\_b}, \texttt{ge2e\_grad\_scale} & initial $(w_0, b_0)$ and $(w,b)$ gradient scale & 10, $-5$ ($-1$ contrast; 15, $-3.5$ \texttt{v0.5.0} metric; 18, $-4$ \texttt{Hybrid-PFAS}); 0.01 & 10, $-5$, 0.01 \\
\texttt{loss.pure\_extended\_set}, \texttt{ext\_softmax\_row\_softmax\_weight} & Eq.~\ref{eq:ext_softmax} vs.\ BXS (Eq.~\ref{eq:bxs}) & false, 0.5 & true, 0.0 \\
\texttt{loss.scale}, \texttt{margin}, \texttt{subcenter\_k} & scale $s$, margin $\gamma$, sub-centers $K_{\text{sc}}$ & $s{=}30$--$32$, $\gamma{=}0.20$--$0.32$ ($\to 0.25$ \texttt{v0.5.0} / $0.40$--$0.45$ \texttt{v0.6.0+} LMFT), $K_{\text{sc}}{=}3$ & --- \\
\texttt{loss.inter\_topk}, \texttt{inter\_margin} & $K_{\text{neg}}$, $\gamma_{\text{inter}}$ (Eq.~\ref{eq:subcenter_intertopk}) & $5$, $0.06$ on \texttt{V2-Large} \& \texttt{XL}; $0$, $0.0$ elsewhere & --- \\
\texttt{loss.margin\_warmup\_steps} & linear ramp $T_{\text{mw}}$ (Eq.~\ref{eq:margin_warmup}) & 8,000--12,000 (Tier~2), 500 (Univ), 300 (LS), 250 (CN); 0 elsewhere & 0 \\
\texttt{loss.sphereface\_m}, \texttt{sphereface\_lambda\_*} & multiplicative margin $m_{\text{sf}}$; annealing $\lambda(\tau)$ & $m_{\text{sf}}{=}1.35$; $\lambda_{\min}{=}5$, $\lambda_0{=}1000$, $g{=}0.12$ & --- \\
\texttt{pooling.attention\_dim}, \texttt{num\_heads}, \texttt{subspace\_heads} & $d_a$, $N_h$, channel-subspace split & 128 (160 on \texttt{XL}), 4 (16 on \texttt{catp}/\texttt{hybrid\_pfas}), true & 0, 1, false \\
\texttt{pfas.num\_keys}, \texttt{key\_dim}, \texttt{value\_dim} & $K$, $d_k$, $d_v$ & 4, 32, 128 (Tier~1); 8, 32, 128 (\texttt{v0.5.0} PFAS); 8, 32, 96 (\texttt{Hybrid-PFAS}) & 32, 16, 48 \\
\texttt{pfas.hybrid\_alpha}, \texttt{multi\_enroll\_max\_weight}, \texttt{scale\_factor} & $\alpha_{\text{hyb}}$, multi-enroll cap $w_{\max}$, $\beta$ ($\beta_0$) & $\alpha_{\text{hyb}} \in \{0.350, 0.402, 0.437, 0.407\}$, $w_{\max}{=}0.20$, $\beta_0{=}16$ & ---, ---, 16 \\
\texttt{dr\_vector.hidden\_dims}, \texttt{residual\_weight}, \texttt{num\_cosine\_terms} & decision net, $\lambda_{\text{res}}$, cosine terms & $(128,64), 0.25, 1$ (Tier~1); $(256,128), 0.20, 3$ (Tier~2) & $(256,256,256), 1.0, 1$ \\
\texttt{train.learning\_rate}, \texttt{optimizer} & peak LR & $1.2$--$1.5{\times}10^{-3}$ AdamW (Tier~1); $2.5$--$8.0{\times}10^{-4}$ AdamW (Tier~2 metric/1-D); $0.16$ (\texttt{XL}) / $0.18$--$0.20$ (\texttt{Base}/\texttt{Large}/\texttt{V2}/\texttt{ResNet-34}) SGD & --- \\
\texttt{train.num\_steps}$^{\star}$, \texttt{decay\_class\_weights} & total step budget, prototype weight decay & 1,000--4,600 (Tier~1); 16k--24k (Tier~2 metric); $75\text{k}{+}6\text{k}{=}81\text{k}$ to $150\text{k}{+}12\text{k}{=}162\text{k}$ (Tier~2 angular); \texttt{decay\_class\_weights=true} on ERes2Conf & --- \\
\texttt{eval.as\_norm\_top\_k}, \texttt{as\_norm\_cohort\_size}, \texttt{qmf\_use\_cohort\_stats}, \texttt{multi\_enroll\_length\_gamma} & AS-Norm Top-$k$ / cohort, QMF-v2, $\gamma_{\text{len}}$ & $300 / 600$, false, $0.0$ (\texttt{v0.5.0}); $180 / 1{,}800$ ($300 / 1{,}800$ zero-Vox1 in \texttt{v0.9.0}), true (9-feat.\ QMF-v2), $\gamma_{\text{len}}{=}0.4$ & --- \\
\texttt{export.sequence\_length} & TFLite fixed window (frames) & 180 (1.8\,s) & --- \\
\bottomrule
\end{tabular}%
\vspace{0.2em}

\noindent\parbox{\textwidth}{\scriptsize $^{\star}$Shipped Tier-2 angular-margin YAML configs (\codeid{configs/univ\_full\_*.yml}) store Stage-1 pre-LMFT steps ($75{,}000$, $85{,}000$, $150{,}000$, $135{,}000$), whereas \texttt{eval\_results.json} and Table~\ref{tab:flagships} report total Stage-1 $+$ Stage-2 LMFT steps ($81{,}000$, $93{,}000$, $162{,}000$, $145{,}000$).}
}
\end{table}

\clearpage
\begin{landscape}
\section{Complete \numTotalModels-Model Zoo and Pairwise Multi-Domain Gains}
\label{app:model_zoo}
All \numTotalModels{} converged \texttt{v0.9} checkpoints (\numFlagshipModels{} Tier-2 full-data flagships in Table~\ref{tab:flagships}, \numUnivTierOne{} Tier-1 universal models in Table~\ref{tab:app_univ_all}, and \numSingleTierOne{} Tier-1 single-domain models in Table~\ref{tab:app_single_all}) are hosted under \url{https://huggingface.co/wq2012} with \texttt{model.safetensors}, \texttt{flax\_model.msgpack}, \texttt{config.json}, \texttt{eval\_results.json}, and a generated model card; \numExportedModels{} repositories ($^{\dagger}$) additionally include \texttt{model\_fp32.tflite} and \texttt{model\_int8.tflite} (\numTflite{} pure-\texttt{TFLITE\_BUILTINS} binaries total), all 11 cosine Tier-2 flagships ship bundled zero-Vox1 calibration (\texttt{cohort\_centroids.npz}, \texttt{calibration.json}), and seven key cosine flagships (all four core cosine flagships plus \texttt{XL}, \texttt{SE-ResNet-34}, and \texttt{ECAPA-c1024}) additionally ship dynamic-length FP32/INT8 ONNX exports.

\begin{table}[ht]
\centering
\caption{All \numUnivTierOne{} Tier-1 universal multi-domain models sorted by pooled 1-utt EER (raw 1-utt / 3-utt EER, \pct).}
\label{tab:app_univ_all}
{\scriptsize
\setlength{\tabcolsep}{3pt}
\begin{tabular}{@{}lrllrccccc@{}}
\toprule
\textbf{Hugging Face repo (\texttt{wq2012/\ldots})} & \textbf{Steps} & \textbf{Backbone (size)} & \textbf{Pool / objective / scorer} & \textbf{Params} & \textbf{LS 1/3-utt} & \textbf{CN 1/3-utt} & \textbf{VOX 1/3-utt} & \textbf{Macro 1/3-utt} & \textbf{Pooled 1/3-utt} \\
\midrule
\href{https://huggingface.co/wq2012/univ_conformer_small_cosface}{\texttt{univ\_conformer\_small\_cosface}} & 4,600 & \texttt{conformer (small)} & atp / CosFace / cos & 2,029,892 & \textbf{7.67} / \textbf{3.80} & \textbf{16.73} / \textbf{11.90} & \textbf{17.05} / \textbf{11.80} & \textbf{13.82} / \textbf{9.17} & \textbf{13.94} / \textbf{9.67} \\
\href{https://huggingface.co/wq2012/univ_conformer_small_sphereface}{\texttt{univ\_conformer\_small\_sphereface}} & 4,600 & \texttt{conformer (small)} & atp / SphereFace / cos & 2,029,892 & 8.00 / 4.20 & 17.00 / 12.00 & 18.40 / 14.20 & 14.47 / 10.13 & 14.20 / 11.07 \\
\href{https://huggingface.co/wq2012/univ_conformer_small_arcface}{\texttt{univ\_conformer\_small\_arcface}} & 4,600 & \texttt{conformer (small)} & atp / ArcFace / cos & 2,029,892 & 8.27 / 4.60 & 16.93 / 12.60 & 18.05 / 12.30 & 14.42 / 9.83 & 14.80 / 10.10 \\
\href{https://huggingface.co/wq2012/univ_conformer_small_ge2e_contrast}{\texttt{univ\_conformer\_small\_ge2e\_contrast}} & 4,600 & \texttt{conformer (small)} & atp / GE2E-C$^{*}$ / cos & 2,029,894 & 10.00 / 6.90 & 18.63 / 14.10 & 19.25 / 16.00 & 15.96 / 12.33 & 16.56 / 12.67 \\
\href{https://huggingface.co/wq2012/univ_resnet_small_ge2e}{\texttt{univ\_resnet\_small\_ge2e}} & 4,600 & \texttt{resnet (small)} & asp / GE2E / cos & 2,239,922 & 11.03 / 5.70 & 18.47 / 12.70 & 21.45 / 17.90 & 16.98 / 12.10 & 16.79 / 12.57 \\
\href{https://huggingface.co/wq2012/univ_conformer_tiny_ge2e}{\texttt{univ\_conformer\_tiny\_ge2e}} & 4,600 & \texttt{conformer (tiny)} & atp / GE2E / cos & 693,126 & 12.10 / 7.80 & 18.73 / 15.00 & 20.60 / 16.40 & 17.14 / 13.07 & 16.93 / 13.03 \\
\href{https://huggingface.co/wq2012/univ_ecapa_tdnn_base_ge2e}{\texttt{univ\_ecapa\_tdnn\_base\_ge2e}} & 4,600 & \texttt{ecapa\_tdnn (base)} & asp / GE2E / cos & 3,190,626 & 11.73 / 7.90 & 20.10 / 15.70 & 20.20 / 17.20 & 17.34 / 13.60 & 17.25 / 14.00 \\
\href{https://huggingface.co/wq2012/univ_conformer_small_ge2e}{\texttt{univ\_conformer\_small\_ge2e}}$^{\dagger}$ & 4,600 & \texttt{conformer (small)} & atp / GE2E / cos & 2,029,894 & 13.47 / 9.20 & 19.40 / 16.30 & 20.85 / 16.40 & 17.91 / 13.97 & 17.54 / 13.87 \\
\href{https://huggingface.co/wq2012/univ_conformer_small_pfas}{\texttt{univ\_conformer\_small\_pfas}} & 4,600 & \texttt{conformer (small)} & pfas / BXS$^{*}$ / PFAS$^{*}$ & 2,162,187 & 11.73 / 8.10 & 20.93 / 18.80 & 19.45 / 16.20 & 17.37 / 14.37 & 17.60 / 14.70 \\
\href{https://huggingface.co/wq2012/univ_ecapa_tdnn_small_ge2e}{\texttt{univ\_ecapa\_tdnn\_small\_ge2e}}$^{\dagger}$ & 4,600 & \texttt{ecapa\_tdnn (small)} & asp / GE2E / cos & 1,684,418 & 12.60 / 8.60 & 19.93 / 15.40 & 21.10 / 18.00 & 17.88 / 14.00 & 17.62 / 14.07 \\
\href{https://huggingface.co/wq2012/univ_ecapa_tdnn_tiny_ge2e}{\texttt{univ\_ecapa\_tdnn\_tiny\_ge2e}} & 4,600 & \texttt{ecapa\_tdnn (tiny)} & asp / GE2E / cos & 626,722 & 13.00 / 8.50 & 20.17 / 16.00 & 20.10 / 16.30 & 17.76 / 13.60 & 17.80 / 14.20 \\
\href{https://huggingface.co/wq2012/univ_conformer_base_ge2e}{\texttt{univ\_conformer\_base\_ge2e}} & 4,600 & \texttt{conformer (base)} & atp / GE2E / cos & 4,551,558 & 12.83 / 8.70 & 19.53 / 15.60 & 21.90 / 17.00 & 18.09 / 13.77 & 17.90 / 14.40 \\
\href{https://huggingface.co/wq2012/univ_conformer_small_pfas_ge2e}{\texttt{univ\_conformer\_small\_pfas\_ge2e}} & 4,600 & \texttt{conformer (small)} & pfas / GE2E / PFAS$^{*}$ & 2,162,187 & 12.57 / 9.80 & 20.60 / 17.90 & 20.40 / 16.40 & 17.86 / 14.70 & 18.31 / 15.53 \\
\href{https://huggingface.co/wq2012/univ_conformer_small_ext_softmax}{\texttt{univ\_conformer\_small\_ext\_softmax}} & 4,600 & \texttt{conformer (small)} & atp / BXS$^{*}$ / cos & 2,029,894 & 13.03 / 9.00 & 20.80 / 16.30 & 21.50 / 16.40 & 18.44 / 13.90 & 18.61 / 14.93 \\
\href{https://huggingface.co/wq2012/univ_transformer_small_ge2e}{\texttt{univ\_transformer\_small\_ge2e}} & 4,600 & \texttt{transformer (small)} & atp / GE2E / cos & 1,239,622 & 13.63 / 10.10 & 21.43 / 16.50 & 21.55 / 16.60 & 18.87 / 14.40 & 18.73 / 14.87 \\
\href{https://huggingface.co/wq2012/univ_lstm_small_ge2e}{\texttt{univ\_lstm\_small\_ge2e}}$^{\dagger}$ & 4,600 & \texttt{lstm (small)} & asp / GE2E / cos & 1,710,914 & 14.17 / 9.60 & 21.73 / 16.20 & 21.10 / 17.30 & 19.00 / 14.37 & 19.14 / 14.87 \\
\href{https://huggingface.co/wq2012/univ_conformer_small_dr_vectors}{\texttt{univ\_conformer\_small\_dr\_vectors}} & 4,600 & \texttt{conformer (small)} & atp / BXS$^{*}$ / DrV$^{*}$ & 2,088,007 & 13.43 / 10.20 & 21.93 / 16.40 & 20.60 / 16.90 & 18.66 / 14.50 & 19.43 / 15.13 \\
\href{https://huggingface.co/wq2012/univ_mamba_small_ge2e}{\texttt{univ\_mamba\_small\_ge2e}} & 4,600 & \texttt{mamba (small)} & asp / GE2E / cos & 1,028,674 & 16.23 / 12.20 & 21.37 / 18.00 & 20.95 / 17.40 & 19.52 / 15.87 & 19.57 / 16.57 \\
\href{https://huggingface.co/wq2012/univ_conformer_small_triplet}{\texttt{univ\_conformer\_small\_triplet}} & 4,600 & \texttt{conformer (small)} & atp / Triplet / cos & 2,029,892 & 20.70 / 17.20 & 24.87 / 20.00 & 22.30 / 17.80 & 22.62 / 18.33 & 23.23 / 19.57 \\
\bottomrule
\end{tabular}

}
\end{table}

\begin{table}[ht]
\centering
\caption{All \numSingleTierOne{} Tier-1 single-domain models (raw 1-utt / 3-utt EER, \pct), grouped by training corpus and sorted by in-domain 1-utt EER.}
\label{tab:app_single_all}
{\scriptsize
\setlength{\tabcolsep}{1.7pt}
\begin{tabular}{@{}llllrccccc@{}}
\toprule
\textbf{Hugging Face repo (\texttt{wq2012/\ldots})} & \textbf{Train (steps)} & \textbf{Backbone (size)} & \textbf{Pool / objective / scorer} & \textbf{Params} & \textbf{LS 1/3-utt} & \textbf{CN 1/3-utt} & \textbf{VOX 1/3-utt} & \textbf{Macro 1/3-utt} & \textbf{Pooled 1/3-utt} \\
\midrule
\href{https://huggingface.co/wq2012/ls_conformer_small_cosface}{\texttt{ls\_conformer\_small\_cosface}} & \texttt{librispeech} (2,400) & \texttt{conformer (small)} & atp / CosFace / cos & 2,029,892 & \textbf{8.03} / \textbf{4.10} & 24.30 / 19.40 & 19.00 / 13.60 & 17.11 / 12.37 & 17.62 / 13.67 \\
\href{https://huggingface.co/wq2012/ls_conformer_small_arcface}{\texttt{ls\_conformer\_small\_arcface}} & \texttt{librispeech} (2,400) & \texttt{conformer (small)} & atp / ArcFace / cos & 2,029,892 & 8.13 / 4.20 & 21.80 / 18.20 & 17.65 / 13.60 & \textbf{15.86} / 12.00 & \textbf{16.23} / 12.40 \\
\href{https://huggingface.co/wq2012/ls_conformer_small_sphereface}{\texttt{ls\_conformer\_small\_sphereface}} & \texttt{librispeech} (2,400) & \texttt{conformer (small)} & atp / SphereFace / cos & 2,029,892 & 8.40 / \textbf{4.10} & 23.17 / 18.60 & \textbf{16.40} / \textbf{12.80} & 15.99 / \textbf{11.83} & 16.60 / \textbf{12.13} \\
\href{https://huggingface.co/wq2012/ls_conformer_small_ge2e_contrast}{\texttt{ls\_conformer\_small\_ge2e\_contrast}} & \texttt{librispeech} (2,400) & \texttt{conformer (small)} & atp / GE2E-C$^{*}$ / cos & 2,029,894 & 9.47 / 5.60 & 26.27 / 22.00 & 20.50 / 15.60 & 18.74 / 14.40 & 18.65 / 14.27 \\
\href{https://huggingface.co/wq2012/ls_resnet_small_ge2e}{\texttt{ls\_resnet\_small\_ge2e}} & \texttt{librispeech} (2,600) & \texttt{resnet (small)} & asp / GE2E / cos & 2,239,922 & 9.53 / 6.00 & 26.90 / 20.20 & 22.60 / 19.10 & 19.68 / 15.10 & 20.12 / 15.87 \\
\href{https://huggingface.co/wq2012/ls_ecapa_tdnn_base_ge2e}{\texttt{ls\_ecapa\_tdnn\_base\_ge2e}} & \texttt{librispeech} (2,600) & \texttt{ecapa\_tdnn (base)} & asp / GE2E / cos & 3,190,626 & 10.60 / 6.20 & 26.87 / 22.10 & 22.10 / 17.80 & 19.86 / 15.37 & 20.12 / 16.47 \\
\href{https://huggingface.co/wq2012/ls_conformer_tiny_ge2e}{\texttt{ls\_conformer\_tiny\_ge2e}} & \texttt{librispeech} (2,400) & \texttt{conformer (tiny)} & atp / GE2E / cos & 693,126 & 11.07 / 6.30 & 26.00 / 22.10 & 20.90 / 17.70 & 19.32 / 15.37 & 19.76 / 15.73 \\
\href{https://huggingface.co/wq2012/ls_conformer_small_pfas}{\texttt{ls\_conformer\_small\_pfas}} & \texttt{librispeech} (2,400) & \texttt{conformer (small)} & pfas / BXS$^{*}$ / PFAS$^{*}$ & 2,162,187 & 11.20 / 7.80 & 26.87 / 23.80 & 22.05 / 18.00 & 20.04 / 16.53 & 20.43 / 16.67 \\
\href{https://huggingface.co/wq2012/ls_ecapa_tdnn_small_ge2e}{\texttt{ls\_ecapa\_tdnn\_small\_ge2e}}$^{\dagger}$ & \texttt{librispeech} (2,400) & \texttt{ecapa\_tdnn (small)} & asp / GE2E / cos & 1,684,418 & 11.37 / 6.10 & 26.47 / 21.10 & 21.10 / 18.10 & 19.64 / 15.10 & 20.05 / 15.77 \\
\href{https://huggingface.co/wq2012/ls_conformer_small_pfas_ge2e}{\texttt{ls\_conformer\_small\_pfas\_ge2e}} & \texttt{librispeech} (2,400) & \texttt{conformer (small)} & pfas / GE2E / PFAS$^{*}$ & 2,162,187 & 11.60 / 9.20 & 27.53 / 26.20 & 20.90 / 17.00 & 20.01 / 17.47 & 20.57 / 17.70 \\
\href{https://huggingface.co/wq2012/ls_ecapa_tdnn_tiny_ge2e}{\texttt{ls\_ecapa\_tdnn\_tiny\_ge2e}} & \texttt{librispeech} (2,400) & \texttt{ecapa\_tdnn (tiny)} & asp / GE2E / cos & 626,722 & 11.63 / 6.60 & 27.80 / 22.50 & 20.95 / 18.90 & 20.13 / 16.00 & 20.55 / 16.13 \\
\href{https://huggingface.co/wq2012/ls_conformer_small_ge2e}{\texttt{ls\_conformer\_small\_ge2e}}$^{\dagger}$ & \texttt{librispeech} (2,400) & \texttt{conformer (small)} & atp / GE2E / cos & 2,029,894 & 12.07 / 7.50 & 26.20 / 23.20 & 21.25 / 18.50 & 19.84 / 16.40 & 20.20 / 16.93 \\
\href{https://huggingface.co/wq2012/ls_conformer_base_ge2e}{\texttt{ls\_conformer\_base\_ge2e}} & \texttt{librispeech} (2,600) & \texttt{conformer (base)} & atp / GE2E / cos & 4,551,558 & 12.13 / 8.90 & 27.30 / 22.50 & 21.10 / 18.50 & 20.18 / 16.63 & 20.32 / 16.73 \\
\href{https://huggingface.co/wq2012/ls_conformer_small_dr_vectors}{\texttt{ls\_conformer\_small\_dr\_vectors}} & \texttt{librispeech} (2,400) & \texttt{conformer (small)} & atp / BXS$^{*}$ / DrV$^{*}$ & 2,088,007 & 13.20 / 8.90 & 27.93 / 22.60 & 21.80 / 17.90 & 20.98 / 16.47 & 21.40 / 16.93 \\
\href{https://huggingface.co/wq2012/ls_transformer_small_ge2e}{\texttt{ls\_transformer\_small\_ge2e}} & \texttt{librispeech} (2,400) & \texttt{transformer (small)} & atp / GE2E / cos & 1,239,622 & 13.53 / 8.10 & 28.20 / 24.20 & 21.50 / 17.70 & 21.08 / 16.67 & 21.35 / 17.00 \\
\href{https://huggingface.co/wq2012/ls_lstm_small_ge2e}{\texttt{ls\_lstm\_small\_ge2e}}$^{\dagger}$ & \texttt{librispeech} (2,400) & \texttt{lstm (small)} & asp / GE2E / cos & 1,710,914 & 14.00 / 10.20 & 29.07 / 25.20 & 22.20 / 19.00 & 21.76 / 18.13 & 21.73 / 18.27 \\
\href{https://huggingface.co/wq2012/ls_conformer_small_ext_softmax}{\texttt{ls\_conformer\_small\_ext\_softmax}} & \texttt{librispeech} (2,400) & \texttt{conformer (small)} & atp / BXS$^{*}$ / cos & 2,029,894 & 14.00 / 9.20 & 29.40 / 25.80 & 22.80 / 20.40 & 22.07 / 18.47 & 22.32 / 18.23 \\
\href{https://huggingface.co/wq2012/ls_mamba_small_ge2e}{\texttt{ls\_mamba\_small\_ge2e}} & \texttt{librispeech} (2,400) & \texttt{mamba (small)} & asp / GE2E / cos & 1,028,674 & 14.43 / 10.40 & 27.60 / 23.80 & 21.15 / 18.20 & 21.06 / 17.47 & 21.38 / 17.63 \\
\href{https://huggingface.co/wq2012/ls_conformer_small_triplet}{\texttt{ls\_conformer\_small\_triplet}} & \texttt{librispeech} (2,400) & \texttt{conformer (small)} & atp / Triplet / cos & 2,029,892 & 17.87 / 14.20 & 32.10 / 28.70 & 20.55 / 17.60 & 23.51 / 20.17 & 24.15 / 20.50 \\
\midrule
\href{https://huggingface.co/wq2012/cn_ecapa_tdnn_small_arcface}{\texttt{cn\_ecapa\_tdnn\_small\_arcface}} & \texttt{cnceleb2} (1,800) & \texttt{ecapa\_tdnn (small)} & asp / ArcFace / cos & 1,684,416 & 14.13 / 8.80 & \textbf{17.63} / \textbf{13.00} & 18.10 / 15.00 & 16.62 / 12.27 & 17.32 / 12.83 \\
\href{https://huggingface.co/wq2012/cn_conformer_small_ge2e}{\texttt{cn\_conformer\_small\_ge2e}} & \texttt{cnceleb2} (1,600) & \texttt{conformer (small)} & atp / GE2E / cos & 2,029,894 & 25.63 / 20.70 & 21.93 / 17.50 & 27.75 / 24.70 & 25.11 / 20.97 & 25.68 / 21.23 \\
\href{https://huggingface.co/wq2012/cn_conformer_small_pfas}{\texttt{cn\_conformer\_small\_pfas}} & \texttt{cnceleb2} (1,600) & \texttt{conformer (small)} & pfas / BXS$^{*}$ / PFAS$^{*}$ & 2,162,187 & 25.57 / 22.40 & 22.20 / 20.70 & 28.45 / 26.80 & 25.41 / 23.30 & 27.65 / 25.47 \\
\href{https://huggingface.co/wq2012/cn_conformer_small_dr_vectors}{\texttt{cn\_conformer\_small\_dr\_vectors}} & \texttt{cnceleb2} (1,600) & \texttt{conformer (small)} & atp / BXS$^{*}$ / DrV$^{*}$ & 2,088,007 & 29.47 / 23.40 & 24.53 / 20.80 & 28.00 / 26.10 & 27.33 / 23.43 & 28.91 / 25.57 \\
\midrule
\href{https://huggingface.co/wq2012/vox_conformer_small_ge2e}{\texttt{vox\_conformer\_small\_ge2e}} & \texttt{voxceleb1} (1,000) & \texttt{conformer (small)} & atp / GE2E / cos & 2,029,894 & 20.00 / 15.20 & 29.83 / 29.60 & 20.50 / 16.00 & 23.44 / 20.27 & 23.64 / 20.70 \\
\href{https://huggingface.co/wq2012/vox_ecapa_tdnn_small_ext_softmax}{\texttt{vox\_ecapa\_tdnn\_small\_ext\_softmax}} & \texttt{voxceleb1} (1,000) & \texttt{ecapa\_tdnn (small)} & asp / BXS$^{*}$ / cos & 1,684,418 & 19.83 / 16.80 & 30.97 / 30.00 & 22.40 / 16.80 & 24.40 / 21.20 & 25.10 / 21.73 \\
\bottomrule
\end{tabular}

}
\end{table}
\end{landscape}

\clearpage
\begin{table}[ht]
\centering
\caption{Universal minus LibriSpeech-specialist EER (percentage points; negative = universal better; $\Delta$ computed from unrounded EERs) across all \numMatchedPairs{} augmentation-matched Tier-1 \texttt{univ\_*} / \texttt{ls\_*} shard pairs in \texttt{v0.9}, sorted by $\Delta$ pooled 1-utt EER ($^{*}$ = FlaxSpeaker variant). Universal training wins all \univWinsPooledOne/\numMatchedPairs{} pairs across all three columns.}
\label{tab:univ_vs_ls}
{\scriptsize
\setlength{\tabcolsep}{3.5pt}
\begin{tabular}{@{}lccccc@{}}
\toprule
\textbf{Backbone / objective} & \textbf{\texttt{ls\_*} pooled 1-utt} & \textbf{\texttt{univ\_*} pooled 1-utt} & \textbf{$\Delta$ pooled 1-utt} & \textbf{$\Delta$ macro 1-utt} & \textbf{$\Delta$ pooled 3-utt} \\
\midrule
Conformer-S/\allowbreak BXS$^{*}$ & 22.32 & 18.61 & -3.71 & -3.63 & -3.30 \\
Conformer-S/\allowbreak CosFace & 17.62 & 13.94 & -3.69 & -3.29 & -4.00 \\
ResNet-18-S/\allowbreak GE2E & 20.12 & 16.79 & -3.34 & -2.70 & -3.30 \\
ECAPA-TDNN-B/\allowbreak GE2E & 20.12 & 17.25 & -2.88 & -2.52 & -2.47 \\
Conformer-T/\allowbreak GE2E & 19.76 & 16.93 & -2.84 & -2.18 & -2.70 \\
Conformer-S/\allowbreak PFAS-SN$^{*}$/\allowbreak BXS & 20.43 & 17.60 & -2.82 & -2.67 & -1.97 \\
ECAPA-TDNN-T/\allowbreak GE2E & 20.55 & 17.80 & -2.75 & -2.37 & -1.93 \\
Conformer-S/\allowbreak GE2E & 20.20 & 17.54 & -2.66 & -1.93 & -3.07 \\
Transformer-S/\allowbreak GE2E & 21.35 & 18.73 & -2.62 & -2.21 & -2.13 \\
LSTM-S/\allowbreak GE2E & 21.73 & 19.14 & -2.59 & -2.76 & -3.40 \\
ECAPA-TDNN-S/\allowbreak GE2E & 20.05 & 17.62 & -2.43 & -1.76 & -1.70 \\
Conformer-B/\allowbreak GE2E & 20.32 & 17.90 & -2.43 & -2.09 & -2.33 \\
Conformer-S/\allowbreak SphereFace & 16.60 & 14.20 & -2.40 & -1.52 & -1.07 \\
Conformer-S/\allowbreak PFAS-SN$^{*}$/\allowbreak GE2E & 20.57 & 18.31 & -2.26 & -2.15 & -2.17 \\
Conformer-S/\allowbreak GE2E-C$^{*}$ & 18.65 & 16.56 & -2.09 & -2.78 & -1.60 \\
Conformer-S/\allowbreak Dr-Vec$^{*}$ & 21.40 & 19.43 & -1.97 & -2.32 & -1.80 \\
Mamba-S/\allowbreak GE2E & 21.38 & 19.57 & -1.80 & -1.54 & -1.07 \\
Conformer-S/\allowbreak ArcFace & 16.23 & 14.80 & -1.43 & -1.44 & -2.30 \\
Conformer-S/\allowbreak triplet & 24.15 & 23.23 & -0.92 & -0.89 & -0.93 \\
\bottomrule
\end{tabular}

}
\end{table}

\subsection{Operating-Point Metrics (\texorpdfstring{$\minDCF_{0.01}$}{minDCF0.01}, ROC-AUC) and VoxCeleb1-O Subset}
\label{app:dcf_vox}
Table~\ref{tab:app_dcf_vox} reports macro-averaged NIST $\minDCF_{0.01}$ ($C_{\text{miss}}{=}C_{\text{fa}}{=}1$, $P_{\text{target}}{=}0.01$) \cite{nist2018sre}, pooled ROC-AUC, and verification EER / $\minDCF_{0.01}$ on the 10-speaker VoxCeleb1-O subset (\voxSubsetTrials{} trials, \voxSubsetTargetPct\pct{} target, \voxSubsetVadDb\,dB VAD) across all \numTotalModels{} released checkpoints. On official CN-Celeb-E (3,484,292 trials), where Table~\ref{tab:flagships} prints EER to preserve column readability, balanced-prior single-enrollment QMF similarly raises $\minDCF_{0.01}$ across all \numFlagshipModels{} Tier-2 flagships relative to uncalibrated single-enrollment and AS-Norm multi-enrollment scores (e.g., \flagVtwoPfasCnDcf{} raw $\to$ \flagVtwoPfasCnDcfQmf{} QMF vs.\ \flagVtwoPfasCnMultiDcf{} multi-enroll AS-Norm on \codeid{univ\_full\_eres2conformer\_v2\_pfas}, and \flagXlCnDcf{} raw $\to$ \flagXlCnDcfQmf{} QMF vs.\ \flagXlCnMultiDcf{} multi-enroll AS-Norm on \codeid{univ\_full\_eres2conformer\_xl}), reinforcing the calibration operating-point guidance in Section~\ref{sec:eval_flagships}.

\begin{table}[ht]
\centering
\caption{Macro-averaged $\minDCF_{0.01}$ \cite{nist2018sre}, pooled ROC-AUC, and the VoxCeleb1-O 10-speaker subset (\voxSubsetTrials{} trials, \voxSubsetTargetPct\pct{} target, \voxSubsetVadDb\,dB VAD; \textbf{not comparable to 40-speaker VoxCeleb1-O}) across all \numTotalModels{} models.}
\label{tab:app_dcf_vox}
{\scriptsize
\setlength{\tabcolsep}{4pt}
\begin{tabular}{@{}lcccc@{}}
\toprule
\textbf{Model} & \textbf{Macro minDCF 1/3} & \textbf{Pooled AUC 1/3} & \textbf{Vox1-O subset EER [95\% CI]} & \textbf{Subset minDCF} \\
\midrule
\texttt{univ\_full\_conformer\_large\_dr\_vectors} & 0.2493 / 0.1040 & 0.9832 / 0.9952 & 2.27 [1.77, 2.99] & 0.2544 \\
\texttt{univ\_full\_conformer\_large\_pfas} & 0.2508 / 0.1413 & 0.9834 / 0.9940 & 2.37 [1.65, 2.99] & 0.1213 \\
\texttt{univ\_full\_ecapa\_c1024\_arcface} & 0.2079 / 0.0973 & 0.9803 / 0.9934 & 1.53 [1.08, 2.20] & 0.0576 \\
\texttt{univ\_full\_conformer\_large\_arcface} & 0.2245 / 0.0873 & 0.9780 / 0.9924 & 2.37 [1.64, 2.89] & 0.1917 \\
\texttt{univ\_full\_resnet34\_arcface} & 0.1812 / 0.0767 & 0.9866 / 0.9954 & 1.07 [0.78, 1.69] & 0.0721 \\
\texttt{univ\_full\_eres2conformer\_large} & 0.1173 / 0.0527 & 0.9904 / 0.9966 & \textbf{0.15} [0.03, 0.42] & \textbf{0.0050} \\
\texttt{univ\_full\_eres2conformer\_large\_pfas} & 0.1058 / \textbf{0.0320} & 0.9945 / 0.9972 & 0.41 [0.14, 0.69] & 0.0106 \\
\texttt{univ\_full\_eres2conformer\_v2\_large} & 0.1002 / 0.0647 & 0.9881 / 0.9961 & 0.41 [0.15, 0.98] & 0.0179 \\
\texttt{univ\_full\_eres2conformer\_v2\_pfas} & 0.1260 / 0.0493 & 0.9951 / 0.9983 & 0.56 [0.32, 0.85] & 0.0162 \\
\texttt{univ\_full\_eres2conformer\_xl\_pfas} & 0.1023 / 0.0420 & \textbf{0.9960} / 0.9978 & 0.84 [0.42, 1.21] & 0.0235 \\
\texttt{univ\_full\_eres2conformer\_xl} & \textbf{0.0962} / 0.0473 & 0.9899 / 0.9957 & 0.31 [0.15, 0.73] & 0.0123 \\
\texttt{univ\_full\_eres2conformer\_v2\_diar} & 0.1041 / 0.0447 & 0.9922 / \textbf{0.9985} & 0.31 [0.15, 0.81] & 0.0101 \\
\texttt{univ\_full\_eres2conformer\_xl\_diar} & 0.1039 / 0.0500 & 0.9914 / 0.9975 & 0.43 [0.15, 0.74] & 0.0073 \\
\texttt{univ\_full\_eres2conformer\_xl\_diar\_pfas} & 0.1070 / 0.0740 & 0.9950 / 0.9969 & 0.34 [0.15, 0.74] & 0.0089 \\
\texttt{univ\_full\_eres2conformer\_xl\_diar\_adapt} & 0.1092 / 0.0867 & 0.9909 / 0.9949 & 0.25 [0.03, 0.45] & \textbf{0.0050} \\
\texttt{univ\_full\_eres2conformer\_base\_diar} & 0.0993 / 0.0507 & 0.9925 / 0.9980 & 0.90 [0.45, 1.28] & 0.0447 \\
\texttt{univ\_full\_eres2conformer\_xl\_vox2\_diar} & 0.1258 / 0.0407 & 0.9931 / 0.9978 & 0.31 [0.15, 0.74] & 0.0184 \\
\midrule
\texttt{univ\_conformer\_small\_cosface} & 0.7159 / 0.5180 & 0.9391 / 0.9690 & 18.69 [17.00, 20.23] & 0.7949 \\
\texttt{univ\_conformer\_small\_sphereface} & 0.7021 / 0.5100 & 0.9359 / 0.9645 & 20.55 [18.81, 22.29] & 0.8211 \\
\texttt{univ\_conformer\_small\_arcface} & 0.6943 / 0.6440 & 0.9381 / 0.9661 & 19.53 [17.83, 21.14] & 0.7390 \\
\texttt{univ\_conformer\_small\_ge2e\_contrast} & 0.7788 / 0.6440 & 0.9168 / 0.9511 & 20.19 [18.08, 21.90] & 0.9094 \\
\texttt{univ\_resnet\_small\_ge2e} & 0.7926 / 0.8053 & 0.9138 / 0.9482 & 24.23 [22.30, 26.60] & 0.8273 \\
\texttt{univ\_conformer\_tiny\_ge2e} & 0.9275 / 0.7800 & 0.9097 / 0.9428 & 23.96 [21.62, 25.74] & 0.9614 \\
\texttt{univ\_ecapa\_tdnn\_base\_ge2e} & 0.9028 / 0.7533 & 0.9098 / 0.9440 & 22.64 [20.76, 24.38] & 0.9217 \\
\texttt{univ\_conformer\_small\_ge2e} & 0.9139 / 0.8227 & 0.9027 / 0.9385 & 23.86 [21.43, 25.75] & 0.9486 \\
\texttt{univ\_conformer\_small\_pfas} & 0.8726 / 0.7607 & 0.9066 / 0.9364 & 22.52 [20.73, 24.71] & 0.9542 \\
\texttt{univ\_ecapa\_tdnn\_small\_ge2e} & 0.9548 / 0.8473 & 0.9025 / 0.9374 & 23.85 [21.70, 25.63] & 0.9290 \\
\texttt{univ\_ecapa\_tdnn\_tiny\_ge2e} & 0.9285 / 0.8100 & 0.9035 / 0.9423 & 22.46 [20.45, 24.17] & 0.8541 \\
\texttt{univ\_conformer\_base\_ge2e} & 0.9341 / 0.7893 & 0.9030 / 0.9397 & 24.48 [22.40, 26.54] & 0.9899 \\
\texttt{univ\_conformer\_small\_pfas\_ge2e} & 0.8347 / 0.7593 & 0.9053 / 0.9315 & 23.36 [21.04, 25.23] & 0.9212 \\
\texttt{univ\_conformer\_small\_ext\_softmax} & 0.9206 / 0.7707 & 0.8972 / 0.9344 & 24.04 [22.04, 25.78] & 0.9609 \\
\texttt{univ\_transformer\_small\_ge2e} & 0.8972 / 0.8613 & 0.8933 / 0.9342 & 24.45 [21.96, 26.22] & 0.9726 \\
\texttt{univ\_lstm\_small\_ge2e} & 0.9560 / 0.9040 & 0.8917 / 0.9286 & 23.45 [21.48, 25.52] & 0.9843 \\
\texttt{univ\_conformer\_small\_dr\_vectors} & 0.9531 / 0.7827 & 0.8937 / 0.9324 & 24.11 [21.98, 26.24] & 0.9687 \\
\texttt{univ\_mamba\_small\_ge2e} & 0.9644 / 0.9180 & 0.8865 / 0.9193 & 24.63 [22.70, 26.85] & 0.9978 \\
\texttt{univ\_conformer\_small\_triplet} & 0.9720 / 0.9213 & 0.8556 / 0.8934 & 23.99 [22.09, 25.82] & 0.9916 \\
\midrule
\texttt{ls\_conformer\_small\_cosface} & 0.7907 / 0.6393 & 0.9100 / 0.9431 & 20.88 [19.09, 22.70] & 0.8759 \\
\texttt{ls\_conformer\_small\_arcface} & 0.7692 / 0.5893 & 0.9244 / 0.9553 & 21.11 [18.91, 22.85] & 0.8513 \\
\texttt{ls\_conformer\_small\_sphereface} & 0.7606 / 0.5847 & 0.9224 / 0.9551 & 20.80 [18.86, 22.67] & 0.9335 \\
\texttt{ls\_conformer\_small\_ge2e\_contrast} & 0.8649 / 0.6987 & 0.8952 / 0.9374 & 22.52 [20.59, 24.22] & 0.8742 \\
\texttt{ls\_resnet\_small\_ge2e} & 0.8864 / 0.7700 & 0.8841 / 0.9250 & 24.38 [22.34, 26.12] & 0.9229 \\
\texttt{ls\_ecapa\_tdnn\_base\_ge2e} & 0.9307 / 0.7900 & 0.8836 / 0.9182 & 25.00 [22.60, 26.74] & 0.9637 \\
\texttt{ls\_conformer\_tiny\_ge2e} & 0.9593 / 0.8687 & 0.8849 / 0.9217 & 24.02 [22.01, 25.91] & 0.9614 \\
\texttt{ls\_conformer\_small\_pfas} & 0.8693 / 0.7700 & 0.8862 / 0.9164 & 24.02 [21.94, 25.73] & 0.8910 \\
\texttt{ls\_ecapa\_tdnn\_small\_ge2e} & 0.9735 / 0.8720 & 0.8842 / 0.9177 & 25.09 [22.92, 27.08] & 0.9620 \\
\texttt{ls\_conformer\_small\_pfas\_ge2e} & 0.9380 / 0.7407 & 0.8807 / 0.9124 & 23.97 [21.69, 26.11] & 0.9279 \\
\texttt{ls\_ecapa\_tdnn\_tiny\_ge2e} & 0.9490 / 0.8447 & 0.8810 / 0.9142 & 23.96 [22.14, 25.78] & 0.9407 \\
\texttt{ls\_conformer\_small\_ge2e} & 0.9472 / 0.8620 & 0.8778 / 0.9135 & 24.32 [22.40, 26.70] & 0.9821 \\
\texttt{ls\_conformer\_base\_ge2e} & 0.9287 / 0.8873 & 0.8826 / 0.9148 & 23.45 [21.87, 25.73] & 0.9877 \\
\texttt{ls\_conformer\_small\_dr\_vectors} & 0.9711 / 0.8387 & 0.8729 / 0.9098 & 24.30 [22.72, 26.14] & 0.9737 \\
\texttt{ls\_transformer\_small\_ge2e} & 0.9372 / 0.8900 & 0.8683 / 0.9095 & 26.44 [24.14, 28.73] & 0.9894 \\
\texttt{ls\_lstm\_small\_ge2e} & 0.9287 / 0.8880 & 0.8620 / 0.9014 & 24.91 [22.90, 27.03] & 0.9860 \\
\texttt{ls\_conformer\_small\_ext\_softmax} & 0.9547 / 0.9500 & 0.8585 / 0.8991 & 24.52 [22.21, 26.09] & 0.9799 \\
\texttt{ls\_mamba\_small\_ge2e} & 0.9622 / 0.9407 & 0.8673 / 0.9008 & 25.22 [22.91, 27.08] & 0.9855 \\
\texttt{ls\_conformer\_small\_triplet} & 0.9838 / 0.8920 & 0.8464 / 0.8746 & 22.64 [20.66, 24.67] & 0.9799 \\
\texttt{cn\_ecapa\_tdnn\_small\_arcface} & 0.8084 / 0.6147 & 0.9107 / 0.9497 & 19.81 [18.27, 21.81] & 0.8776 \\
\texttt{cn\_conformer\_small\_ge2e} & 0.9845 / 0.9767 & 0.8253 / 0.8721 & 29.43 [27.51, 31.07] & 0.9687 \\
\texttt{cn\_conformer\_small\_pfas} & 0.9543 / 0.9093 & 0.8093 / 0.8366 & 27.98 [25.87, 29.71] & 0.9726 \\
\texttt{cn\_conformer\_small\_dr\_vectors} & 0.9912 / 0.9427 & 0.7860 / 0.8330 & 30.46 [28.49, 32.44] & 0.9748 \\
\texttt{vox\_conformer\_small\_ge2e} & 0.9866 / 0.9387 & 0.8396 / 0.8774 & 18.41 [16.71, 20.12] & 0.9676 \\
\texttt{vox\_ecapa\_tdnn\_small\_ext\_softmax} & 0.9808 / 0.9593 & 0.8355 / 0.8782 & 21.58 [19.28, 23.36] & 0.9793 \\
\bottomrule
\end{tabular}

}
\end{table}

\clearpage
\begin{landscape}
\subsection{TFLite Exports}
\label{app:tflite}
Table~\ref{tab:tflite} evaluates all \numExportedModels{} FP32 / dynamic-range-INT8 TFLite pairs (\numTflite{} binaries total: 11 Tier-2 flagships evaluated on official 37,611-trial VoxCeleb1-O and six Tier-1 models evaluated on their primary 1-utt trial list, \codeid{scripts/eval\_tflite\_models.py}) with a fixed, unmasked \tfliteWindowFrames-frame (\tfliteWindowSec\,s) center crop, alongside full-sequence masked JAX inference of the identical checkpoint (multi-window TFLite and dynamic ONNX appear in Table~\ref{tab:onnx_tflite_v090}).

\begin{table}[ht]
\centering
\caption{TFLite FP32 vs.\ dynamic-range INT8 across all \numExportedModels{} exported models (\numTflite{} pure-\texttt{TFLITE\_BUILTINS} binaries; EER in \pct{} with 95\pct{} CI; $\Delta = \text{INT8} - \text{FP32}$ computed from unrounded EERs; $\minDCF_{0.01}$ archived for the six Tier-1 models; utterance-level $\cos(\text{FP32},\text{INT8})$ mean / min; per-utterance x86 CPU latency in ms).}
\label{tab:tflite}
{\scriptsize
\setlength{\tabcolsep}{1.4pt}
\begin{tabular}{@{}llccccccc@{}}
\toprule
\textbf{Model} & \textbf{Eval set} & \textbf{JAX EER} & \textbf{FP32 EER [95\% CI]} & \textbf{INT8 EER [95\% CI]} & \textbf{$\Delta$} & \textbf{minDCF FP32/INT8} & \textbf{cos mean/min} & \textbf{Lat.\ FP32/INT8 (ms)} \\
\midrule
\texttt{univ\_full\_conformer\_large\_arcface} & \texttt{voxceleb1\_o} & 2.66 & 5.98 [5.74, 6.24] & 6.01 [5.76, 6.24] & +0.02 & --- & 0.999580 / 0.998910 & 56.52 / 49.31 \\
\texttt{univ\_full\_ecapa\_c1024\_arcface} & \texttt{voxceleb1\_o} & 2.54 & 5.84 [5.60, 6.07] & 5.83 [5.58, 6.08] & -0.02 & --- & 0.999187 / 0.995276 & 59.43 / 51.95 \\
\texttt{univ\_full\_resnet34\_arcface} & \texttt{voxceleb1\_o} & 1.81 & 4.26 [4.08, 4.47] & 4.29 [4.10, 4.51] & +0.03 & --- & 0.999603 / 0.998747 & 346.72 / 315.27 \\
\texttt{univ\_full\_eres2conformer\_large} & \texttt{voxceleb1\_o} & 0.84 & 2.38 [2.21, 2.54] & 2.41 [2.24, 2.56] & +0.02 & --- & 0.999707 / 0.998887 & 495.29 / 475.38 \\
\texttt{univ\_full\_eres2conformer\_v2\_large} & \texttt{voxceleb1\_o} & 0.66 & 2.11 [1.96, 2.25] & 2.14 [1.99, 2.28] & +0.03 & --- & 0.999355 / 0.997561 & 497.50 / 483.57 \\
\texttt{univ\_full\_eres2conformer\_xl} & \texttt{voxceleb1\_o} & 0.44 & 1.67 [1.54, 1.83] & 1.70 [1.55, 1.83] & +0.04 & --- & 0.999556 / 0.996425 & 860.11 / 803.73 \\
\texttt{univ\_full\_eres2conformer\_v2\_diar} & \texttt{voxceleb1\_o} & 0.64 & 1.91 [1.78, 2.05] & 1.96 [1.80, 2.09] & +0.05 & 0.1901 / 0.1897 & 0.999495 / 0.998374 & 520.90 / 493.14 \\
\texttt{univ\_full\_eres2conformer\_xl\_diar} & \texttt{voxceleb1\_o} & 0.57 & 1.61 [1.49, 1.74] & 1.62 [1.50, 1.75] & +0.01 & 0.2054 / 0.2011 & 0.999352 / 0.997949 & 858.25 / 799.61 \\
\texttt{univ\_full\_eres2conformer\_xl\_diar\_adapt} & \texttt{voxceleb1\_o} & 0.47 & 1.58 [1.45, 1.69] & 1.57 [1.45, 1.69] & -0.01 & 0.1767 / 0.1687 & 0.999639 / 0.998364 & 942.10 / 863.21 \\
\texttt{univ\_full\_eres2conformer\_base\_diar} & \texttt{voxceleb1\_o} & 1.12 & 2.73 [2.55, 2.88] & 2.74 [2.59, 2.91] & +0.01 & 0.3155 / 0.3080 & 0.999403 / 0.998442 & 76.35 / 80.37 \\
\texttt{univ\_full\_eres2conformer\_xl\_vox2\_diar} & \texttt{voxceleb1\_o} & 0.87 & 2.20 [2.05, 2.35] & 2.16 [2.02, 2.32] & -0.04 & 0.2614 / 0.2629 & 0.999269 / 0.997110 & 851.87 / 795.14 \\
\midrule
\texttt{univ\_conformer\_small\_ge2e} & \texttt{universal\_pooled} & 17.54 & 20.26 [19.39, 21.14] & 20.40 [19.48, 21.17] & +0.14 & 0.9975 / 0.9975 & 0.999974 / 0.999853 & 10.61 / 9.79 \\
\texttt{univ\_ecapa\_tdnn\_small\_ge2e} & \texttt{universal\_pooled} & 17.62 & 19.93 [19.14, 20.80] & 19.96 [19.12, 20.82] & +0.03 & 0.9600 / 0.9625 & 0.999988 / 0.999968 & 8.05 / 7.18 \\
\texttt{univ\_lstm\_small\_ge2e} & \texttt{universal\_pooled} & 19.14 & 21.94 [21.11, 22.84] & 22.02 [21.12, 22.86] & +0.08 & 0.9890 / 0.9888 & 0.999978 / 0.999889 & 31.59 / 17.02 \\
\texttt{ls\_conformer\_small\_ge2e} & \texttt{librispeech} & 12.07 & 14.57 [13.52, 15.93] & 14.70 [13.42, 15.93] & +0.13 & 0.9913 / 0.9913 & 0.999980 / 0.999910 & 9.61 / 10.13 \\
\texttt{ls\_ecapa\_tdnn\_small\_ge2e} & \texttt{librispeech} & 11.37 & 13.40 [12.40, 14.67] & 13.40 [12.40, 14.65] & +0.00 & 0.9653 / 0.9653 & 0.999987 / 0.999955 & 7.54 / 7.94 \\
\texttt{ls\_lstm\_small\_ge2e} & \texttt{librispeech} & 14.00 & 16.80 [15.57, 18.27] & 16.80 [15.58, 18.27] & +0.00 & 0.9733 / 0.9727 & 0.999972 / 0.999896 & 32.16 / 16.62 \\
\bottomrule
\end{tabular}

}
\end{table}

\clearpage
\section{Controlled Ablations, SimAM-ERes2Conformer 3-Arm Study, 7-Corpus Diarization Adaptation Study, and 16-Configuration PFAS Sweep}
\label{app:ablations}
Table~\ref{tab:ablations} reports all seven Tier-1 ablation groups from \codeid{pretrained\_models/ablation\_results.json} and \codeid{r2\_seed\_and\_control\_results.json} (4,600 steps on Universal except Study~5's 2,400-step LibriSpeech Mamba pair; seed 42), while Table~\ref{tab:pfas_sweep} archives the \pfasSweepNumCands-configuration PFAS warm-start sweep (\codeid{pretrained\_models/pfas\_hparam\_sweep.json}), Table~\ref{tab:eres2conf_ablation} archives the 27,500-step 3-arm TPU study on \texttt{SimAM-ERes2Conformer}, and Table~\ref{tab:diar_ablation} archives the 7-arm \texttt{v0.8.0} 7-corpus adaptation vs.\ from-scratch and frozen- vs.\ unfrozen-\texttt{Hybrid-PFAS} study (\codeid{pretrained\_models/v080\_diarization\_ablation\_results.json}). Key findings:
\begin{itemize}[leftmargin=*,nosep]
    \item \emph{Stratified batching, objectives, crops, and horizon (Studies 1--4):} Increasing $p_{\text{within}}$ from $0.00$ to $0.75$ and $1.00$ monotonically improves pooled 1-/3-utt EER (\mixZeroPooledOne/\mixZeroPooledThree\pct{} $\to$ \mixDefaultPooledOne/\mixDefaultPooledThree\pct{} $\to$ \mixOnePooledOne/\mixOnePooledThree\pct); BXS beats pure Eq.~\ref{eq:ext_softmax} at $N{=}8$ (\xsBlendPooledOne\pct{} vs.\ \xsPurePooledOne\pct{}); variable $T \sim \mathcal{U}(90,180)$ crops improve 1.0\,s short-utterance EER (\vlVarShortPooledOne\pct{} vs.\ \vlFixedShortPooledOne\pct{} under full-sequence $\le 3{,}000$-frame evaluation); and dedicated cosine schedules from 400 to 4,600 steps improve pooled 1-utt EER monotonically (\ownFourPooledOne\pct{} $\to$ \ownFortySixPooledOne\pct{}).
    \item \emph{Mamba directionality, ECAPA norm, VAD/AGC pipeline note, and paper presets (Studies 5--7):} Bidirectional Mamba improves Universal pooled EER (\mambaUnivBiPooledOne/\mambaUnivBiPooledThree\pct{} vs.\ \mambaUnivUniPooledOne/\mambaUnivUniPooledThree\pct{}); running-stats BatchNorm after activation in ECAPA-TDNN beats LayerNorm before activation (\ecapaLnAfterPooledOne/\ecapaLnAfterPooledThree\pct{} vs.\ \ecapaLnBeforePooledOne/\ecapaLnBeforePooledThree\pct{}); and among 4,600-step \texttt{pure\_paper\_mode=True} presets, \codeid{interspeech2021\_dr\_vectors} reaches \pfDrPooledOne/\pfDrPooledThree\pct{} while unnormalized $3\times 768$ \codeid{icassp2018\_ge2e} stalls at \pfGePooledOne/\pfGePooledThree\pct{} on 381 speakers. \emph{Pipeline disclosure on Study~6 (\texttt{vad\_and\_agc}):} Row~3 (\vadDefaultPooledOne\pct{} pooled 1-utt, \vadDefaultLsOne\pct{} LS; final loss \univSmallFinalLoss) evaluates the \codeid{controlled\_v050} MUSAN+RIR shard checkpoint, whereas the two \texttt{no\_agc} diagnostic runs (\vadNoAgcPooledOne\pct{} and \vadTwentyNoAgcPooledOne\pct{} pooled 1-utt, \vadNoAgcLsOne\pct{} and \vadTwentyNoAgcLsOne\pct{} LS; final loss $0.33$--$0.35$) set \texttt{sharded\_cache\_dir=""} (un-reverberated \texttt{FeatureCache} with 12--20\,dB feature noise), so their lower clean-speech EER reflects removing offline MUSAN+RIR reverberation rather than disabling AGC alone; comparing the two matched \texttt{FeatureCache} rows isolates the 26\,dB vs.\ 20\,dB VAD threshold (\vadNoAgcPooledOne\pct{} vs.\ \vadTwentyNoAgcPooledOne\pct{}).
    \item \emph{16-configuration PFAS warm-start sweep (Table~\ref{tab:pfas_sweep}):} Warm-starting a 7.08--7.63\,M \texttt{Conformer-Large} pre-LMFT trunk over \codeid{universal\_full\_v050} for \pfasSweepSteps{} steps (\pfasSweepWarmup{} frozen-trunk warmup $+$ \pfasSweepJoint{} joint fine-tuning), paper-style un-anchored \texttt{atp\_ffn} ($16\times(32,64)$, \pfasWinnerValComp\pct{} composite val EER) adapts fastest at 400 steps because it projects directly from pretrained ATP statistics. Over full 4,600--24,000-step training, however, retaining the $0.25$ global ATP anchor in \texttt{PFAS-SN} prevents multi-key slot collapse (Study~2: \pfasMlpAnchorPooledOne\pct{} with anchor vs.\ \pfasMlpNoAnchorPooledOne\pct{} un-anchored and \pfPfasPooledOne\pct{} on 32-key \texttt{atp\_ffn}), while $K{=}8$ keys ($8\times(32,128)$ at \pfasRankFourComp\pct{} in \codeid{univ\_full\_conformer\_large\_pfas}; $8\times(32,96)$ at \pfasRankSevenComp\pct{} in \texttt{Hybrid-PFAS}) cuts $O(K K_e)$ multi-enrollment scoring cost by $4$--$16\times$ relative to $16$--$32$ keys.
\end{itemize}

\begin{table}[ht]
\centering
\caption{Controlled ablations at converged Tier-1 step budgets (raw 1-utt / 3-utt EER in \pct; pooled 1-utt with 95\pct{} bootstrap CI). $^{\S}$ = released \codeid{controlled\_v050} MUSAN+RIR shard checkpoint; $^{\sharp}$ = trained via un-reverberated \texttt{FeatureCache} (\texttt{sharded\_cache\_dir=""}); $^{*}$ = FlaxSpeaker variant.}
\label{tab:ablations}
{\scriptsize
\renewcommand{\arraystretch}{0.94}
\setlength{\tabcolsep}{2.4pt}
\begin{tabular}{@{}l>{\raggedright\arraybackslash}p{6.5cm}ccccc@{}}
\toprule
\textbf{Study} & \textbf{Variant} & \textbf{LS 1/3-utt} & \textbf{CN 1/3-utt} & \textbf{VOX 1/3-utt} & \textbf{Macro 1/3-utt} & \textbf{Pooled 1-utt [95\% CI] / 3-utt} \\
\midrule
\multirow{3}{*}{\textbf{1. Stratified batching}}
 & $p_{\text{within}} = 0.00$ (pure cross-domain, 4,600 steps) & 14.33 / 8.20 & 19.77 / 16.90 & 22.10 / 17.60 & 18.73 / 14.23 & 18.98 [18.14, 19.90] / 15.27 \\
 & $p_{\text{within}} = 0.75$ (default hybrid, 4,600 steps)$^{\S}$ & 13.47 / 9.20 & 19.40 / 16.30 & 20.85 / 16.40 & 17.91 / 13.97 & 17.54 [16.76, 18.42] / 13.87 \\
 & $p_{\text{within}} = 1.00$ (pure within-domain, 4,600 steps) & 11.47 / 7.20 & 20.00 / 15.50 & 20.90 / 16.00 & 17.46 / 12.90 & 17.44 [16.66, 18.32] / 13.27 \\
\midrule
\multirow{10}{*}{\textbf{2. Objectives \& heads}}
 & Pure ext.-set softmax (paper Eq.~2), cosine & 12.47 / 8.20 & 20.60 / 16.00 & 21.90 / 15.70 & 18.32 / 13.30 & 18.80 [17.99, 19.71] / 14.30 \\
 & Blended ext.-set softmax (BXS$^{*}$), cosine$^{\S}$ & 13.03 / 9.00 & 20.80 / 16.30 & 21.50 / 16.40 & 18.44 / 13.90 & 18.61 [17.79, 19.46] / 14.93 \\
 & 3-term Dr-Vec$^{*}$ + pure ext.-set (Eq.~2) & 13.40 / 8.10 & 21.77 / 16.60 & 21.75 / 16.70 & 18.97 / 13.80 & 19.32 [18.52, 20.24] / 14.80 \\
 & 1-term down-scaled Dr-Vec$^{*}$ + BXS$^{*}$$^{\S}$ & 13.43 / 10.20 & 21.93 / 16.40 & 20.60 / 16.90 & 18.66 / 14.50 & 19.43 [18.66, 20.35] / 15.13 \\
 & 3-term Dr-Vec$^{*}$ sym.\ skip + BXS$^{*}$ & 12.90 / 9.10 & 20.73 / 16.40 & 22.55 / 16.80 & 18.73 / 14.10 & 18.80 [18.00, 19.74] / 14.50 \\
 & Hybrid \texttt{ge2e\_contrast} surrogate$^{*}$$^{\S}$ & 10.00 / 6.90 & 18.63 / 14.10 & 19.25 / 16.00 & 15.96 / 12.33 & 16.56 [15.84, 17.44] / 12.67 \\
 & PFAS-SN$^{*}$ \texttt{shared\_nonlinear} + ATP anchor$^{\S}$ & 11.73 / 8.10 & 20.93 / 18.80 & 19.45 / 16.20 & 17.37 / 14.37 & 17.60 [16.80, 18.50] / 14.70 \\
 & PFAS-SN$^{*}$ \texttt{shared\_nonlinear}, no anchor & 14.50 / 10.60 & 21.40 / 17.80 & 21.85 / 17.90 & 19.25 / 15.43 & 19.15 [18.38, 20.12] / 16.00 \\
 & PFAS-SN$^{*}$ \texttt{dot} attention + ATP anchor & 12.67 / 9.40 & 20.77 / 17.50 & 20.30 / 16.50 & 17.91 / 14.47 & 18.38 [17.55, 19.23] / 15.40 \\
 & PFAS-SN$^{*}$ \texttt{maxpool} + ATP anchor & 14.83 / 12.80 & 22.73 / 19.20 & 22.15 / 17.70 & 19.91 / 16.57 & 19.59 [18.74, 20.52] / 17.17 \\
\midrule
\multirow{4}{*}{\textbf{3. Training crops}}
 & $T \sim \mathcal{U}(90,180)$, full-seq ($\le 3{,}000$f) eval$^{\S}$ & 13.47 / 9.20 & 19.40 / 16.30 & 20.85 / 16.40 & 17.91 / 13.97 & 17.54 [16.76, 18.42] / 13.87 \\
 & Fixed $T{=}180$, full-seq ($\le 3{,}000$f) eval & 12.40 / 7.80 & 18.47 / 14.10 & 20.75 / 16.70 & 17.21 / 12.87 & 17.09 [16.24, 17.94] / 12.93 \\
 & $T \sim \mathcal{U}(90,180)$, short 1.0\,s (100f) eval$^{\S}$ & 18.73 / 12.80 & 25.60 / 21.30 & 26.50 / 21.70 & 23.61 / 18.60 & 23.44 [22.52, 24.34] / 18.67 \\
 & Fixed $T{=}180$, short 1.0\,s (100f) eval & 18.00 / 13.40 & 26.20 / 20.70 & 27.95 / 22.60 & 24.05 / 18.90 & 23.69 [22.76, 24.68] / 19.27 \\
\midrule
\multirow{5}{*}{\textbf{4. Horizon (own LR)}}
 & 400 steps (own 400-step cosine schedule) & 23.57 / 19.60 & 26.47 / 24.00 & 21.45 / 18.80 & 23.83 / 20.80 & 24.25 [23.36, 25.31] / 21.27 \\
 & 800 steps (own 800-step cosine schedule) & 21.13 / 18.60 & 25.10 / 22.40 & 22.05 / 18.10 & 22.76 / 19.70 & 23.44 [22.49, 24.27] / 20.70 \\
 & 1,200 steps (own 1,200-step cosine schedule) & 21.60 / 17.80 & 25.03 / 22.10 & 20.60 / 17.20 & 22.41 / 19.03 & 23.16 [22.21, 24.04] / 19.43 \\
 & 2,400 steps (own 2,400-step cosine schedule) & 14.80 / 11.50 & 20.90 / 16.50 & 20.40 / 18.20 & 18.70 / 15.40 & 18.65 [17.84, 19.45] / 16.07 \\
 & 4,600 steps ($S_{\text{safe}}$, own 4,600-step schedule)$^{\S}$ & 13.47 / 9.20 & 19.40 / 16.30 & 20.85 / 16.40 & 17.91 / 13.97 & 17.54 [16.76, 18.42] / 13.87 \\
\midrule
\multirow{4}{*}{\textbf{5. Mamba direction}}
 & Mamba unidirectional on LibriSpeech (2,400 steps)$^{\S}$ & 14.43 / 10.40 & 27.60 / 23.80 & 21.15 / 18.20 & 21.06 / 17.47 & 21.38 [20.43, 22.28] / 17.63 \\
 & Mamba bidirectional on LibriSpeech (2,400 steps) & 15.17 / 11.70 & 32.33 / 29.40 & 23.05 / 20.60 & 23.52 / 20.57 & 23.82 [22.93, 24.77] / 20.93 \\
 & Mamba unidirectional on Universal (4,600 steps)$^{\S}$ & 16.23 / 12.20 & 21.37 / 18.00 & 20.95 / 17.40 & 19.52 / 15.87 & 19.57 [18.82, 20.46] / 16.57 \\
 & Mamba bidirectional on Universal (4,600 steps) & 14.13 / 10.80 & 21.33 / 18.10 & 20.65 / 17.30 & 18.71 / 15.40 & 18.94 [18.09, 19.73] / 15.83 \\
\midrule
\multirow{5}{*}{\textbf{6. Norm \& VAD/AGC}}
 & ECAPA-TDNN BatchNorm after activation (v0.5.0 default)$^{\S}$ & 12.60 / 8.60 & 19.93 / 15.40 & 21.10 / 18.00 & 17.88 / 14.00 & 17.62 [16.86, 18.52] / 14.07 \\
 & ECAPA-TDNN LayerNorm before activation (legacy v0.4.0) & 14.27 / 10.70 & 20.37 / 18.00 & 20.15 / 16.60 & 18.26 / 15.10 & 18.32 [17.62, 19.26] / 15.30 \\
 & Frontend VAD 26\,dB + peak AGC (MUSAN+RIR shards)$^{\S}$ & 13.47 / 9.20 & 19.40 / 16.30 & 20.85 / 16.40 & 17.91 / 13.97 & 17.54 [16.76, 18.42] / 13.87 \\
 & Frontend VAD 26\,dB, no peak AGC (\texttt{FeatureCache})$^{\sharp}$ & 8.27 / 5.00 & 18.90 / 11.60 & 19.90 / 15.60 & 15.69 / 10.73 & 15.46 [14.69, 16.25] / 11.47 \\
 & Frontend VAD 20\,dB, no peak AGC (\texttt{FeatureCache})$^{\sharp}$ & 7.87 / 5.50 & 17.93 / 13.00 & 22.70 / 16.30 & 16.17 / 11.60 & 16.16 [15.23, 16.90] / 11.90 \\
\midrule
\multirow{4}{*}{\textbf{7. Paper presets}}
 & \texttt{icassp2018\_ge2e} ($3{\times}768$ LSTM + 256 proj) & 27.60 / 24.90 & 36.83 / 36.90 & 25.45 / 25.10 & 29.96 / 28.97 & 30.52 [29.49, 31.55] / 29.13 \\
 & \texttt{interspeech2021\_dr\_vectors} ($200{+}56$, $3{\times}256$ LReLU) & 12.73 / 8.10 & 20.67 / 16.60 & 21.20 / 16.70 & 18.20 / 13.80 & 18.30 [17.53, 19.28] / 14.07 \\
 & \texttt{odyssey2022\_conformer\_atp} (conv-1st, sin PE, $\times 2$ sub) & 15.07 / 12.30 & 20.70 / 17.30 & 21.60 / 18.90 & 19.12 / 16.17 & 18.98 [18.21, 19.90] / 16.27 \\
 & \texttt{odyssey2022\_pfas} (\texttt{atp\_ffn}, $32{\times}(16{+}48)$) & 20.57 / 19.10 & 25.87 / 22.20 & 21.10 / 18.40 & 22.51 / 19.90 & 23.02 [22.12, 23.94] / 21.00 \\
\bottomrule
\end{tabular}

}
\end{table}

\clearpage
\begin{table}[ht]
\centering
\caption{\pfasSweepNumCands-configuration PFAS hyperparameter sweep (\codeid{pretrained\_models/pfas\_hparam\_sweep.json}: \pfasSweepSteps{} steps = \pfasSweepWarmup{} frozen-trunk head warmup $+$ \pfasSweepJoint{} joint fine-tuning on the warm-started 7.08--7.63\,M \texttt{Conformer-Large} pre-LMFT trunk over \codeid{universal\_full\_v050}), ranked by composite validation EER $\frac{1}{2}(\EER_{\text{1-utt}} + \EER_{\text{3-utt}})$ on \codeid{universal\_full\_val} (3,000 1-utt / 1,500 3-utt trials).}
\label{tab:pfas_sweep}
{\scriptsize
\setlength{\tabcolsep}{2.5pt}
\begin{tabular}{@{}rlllrllccc@{}}
\toprule
\textbf{Rk} & \textbf{Candidate ID} & \textbf{Attn.} & \textbf{$K{\times}(d_k,d_v)$} & \textbf{Dim} & \textbf{Anchor} & \textbf{Loss} & \textbf{Val 1-utt [95\% CI]} & \textbf{Val 3-utt [95\% CI]} & \textbf{Comp.} \\
\midrule
1 & \texttt{pfas\_paper\_atpffn\_k16\_d32\_v64\_ln} & \texttt{atp\_ffn} & $16\times(32,64)$ & 1536 & No & BXS$^{*}$ & \textbf{13.33} [12.16, 14.77] & \textbf{11.00} [9.60, 12.60] & \textbf{12.17} \\
2 & \texttt{pfas\_paper\_atpffn\_k8\_d32\_v128\_ln} & \texttt{atp\_ffn} & $8\times(32,128)$ & 1280 & No & BXS$^{*}$ & 13.93 [12.85, 15.40] & 11.53 [9.96, 13.07] & 12.73 \\
3 & \texttt{pfas\_paper\_atpffn\_k32\_d16\_v48\_pure} & \texttt{atp\_ffn} & $32\times(16,48)$ & 2048 & No & Pure ES & 14.00 [12.78, 15.43] & 11.67 [10.00, 13.17] & 12.83 \\
4 & \texttt{pfas\_sn\_k8\_d32\_v128\_anchor025} & \texttt{shared\_nonlinear} & $8\times(32,128)$ & 1280 & Yes (0.25) & BXS$^{*}$ & 14.07 [12.85, 15.42] & 12.27 [10.60, 13.77] & 13.17 \\
5 & \texttt{pfas\_local050\_k8\_d32\_v96\_pureext} & \texttt{shared\_nonlinear} & $8\times(32,96)$ & 1024 & Yes (0.50) & Pure ES & 13.77 [12.60, 15.13] & 12.67 [11.07, 14.27] & 13.22 \\
6 & \texttt{pfas\_unshared\_k8\_d32\_v96\_anchor035} & \texttt{unshared\_nonlinear} & $8\times(32,96)$ & 1024 & Yes (0.35) & BXS$^{*}$ & 14.00 [12.82, 15.23] & 12.93 [11.20, 14.53] & 13.47 \\
7 & \texttt{pfas\_sn\_k8\_d32\_v96\_anchor025} & \texttt{shared\_nonlinear} & $8\times(32,96)$ & 1024 & Yes (0.25) & BXS$^{*}$ & 14.27 [13.05, 15.47] & 12.67 [10.96, 14.34] & 13.47 \\
8 & \texttt{pfas\_pertestkey\_k8\_d32\_v96\_anchor025} & \texttt{shared\_nonlinear} & $8\times(32,96)$ & 1024 & Yes (0.25) & BXS$^{*}$ & 14.70 [13.62, 16.13] & 12.27 [10.67, 13.60] & 13.48 \\
9 & \texttt{pfas\_sn\_k32\_d16\_v48\_anchor025} & \texttt{shared\_nonlinear} & $32\times(16,48)$ & 2048 & Yes (0.25) & BXS$^{*}$ & 14.40 [13.13, 15.80] & 12.60 [11.13, 14.44] & 13.50 \\
10 & \texttt{pfas\_scale24\_k8\_d64\_v96\_anchor015} & \texttt{shared\_nonlinear} & $8\times(64,96)$ & 1280 & Yes (0.15) & BXS$^{*}$ & 14.13 [12.87, 15.48] & 12.93 [11.33, 14.53] & 13.53 \\
11 & \texttt{pfas\_noanchor\_k8\_d32\_v96\_normkv} & \texttt{shared\_nonlinear} & $8\times(32,96)$ & 1024 & No & BXS$^{*}$ & 14.60 [13.40, 16.10] & 12.67 [10.93, 14.40] & 13.63 \\
12 & \texttt{pfas\_ge2esoftmax\_k8\_d32\_v96\_anchor025} & \texttt{shared\_nonlinear} & $8\times(32,96)$ & 1024 & Yes (0.25) & GE2E & 14.33 [13.16, 15.73] & 13.00 [11.43, 14.90] & 13.67 \\
13 & \texttt{pfas\_sn\_k16\_d16\_v64\_anchor025} & \texttt{shared\_nonlinear} & $16\times(16,64)$ & 1280 & Yes (0.25) & BXS$^{*}$ & 14.57 [13.20, 15.78] & 12.87 [11.10, 14.27] & 13.72 \\
14 & \texttt{pfas\_outer\_k8\_d32\_v96\_anchor025} & \texttt{shared\_nonlinear} & $8\times(32,96)$ & 1024 & Yes (0.25) & BXS$^{*}$ & 14.47 [13.37, 15.87] & 13.07 [11.27, 14.57] & 13.77 \\
15 & \texttt{pfas\_sn\_k16\_d32\_v64\_anchor035} & \texttt{shared\_nonlinear} & $16\times(32,64)$ & 1536 & Yes (0.35) & BXS$^{*}$ & 14.53 [13.40, 15.93] & 13.60 [11.73, 14.97] & 14.07 \\
16 & \texttt{pfas\_sn\_k4\_d32\_v128\_anchor025} & \texttt{shared\_nonlinear} & $4\times(32,128)$ & 640 & Yes (0.25) & BXS$^{*}$ & 14.80 [13.57, 16.13] & 13.87 [12.20, 15.77] & 14.33 \\
\bottomrule
\end{tabular}

}
\end{table}
\end{landscape}

\clearpage
\begin{table}[ht]
\centering
\caption{Controlled 3-arm 27,500-step TPU ablation of \texttt{SimAM-ERes2Conformer + Context-ATP} ($25{,}000$ Stage-1 + $2{,}500$ 5.0\,s LMFT steps, batch 512) isolating optimizer regularization (Nesterov SGD + prototype decay vs.\ AdamW) and global Conformer blocks ($2$ vs.\ $0$).}
\label{tab:eres2conf_ablation}
{\scriptsize
\setlength{\tabcolsep}{2.0pt}
\begin{tabular}{@{}lrccccc@{}}
\toprule
\textbf{27,500-Step TPU Arm (Batch 512)} & \textbf{M par.} & \textbf{Vox1-O} & \textbf{CN-E} & \textbf{LS-clean} & \textbf{Pooled 1/3} & \textbf{Macro 1/3} \\
 & & (Raw/ASN/QMF) & (Raw/QMF/Multi) & (Raw/QMF/3u) & (Raw) & (Raw) \\
\midrule
ERes2Conformer + CATP (2 Conf., SGD) & 31.83 & 1.83/1.69/\textbf{1.61} & 10.21/\textbf{8.94}/\textbf{8.83} & 1.37/\textbf{1.01}/\textbf{0.23} & \textbf{6.14}/\textbf{3.23} & \textbf{4.31}/2.77 \\
ERes2Net + CATP (0 Conf., SGD) & 20.85 & 2.04/1.95/1.85 & 10.62/9.20/8.97 & 1.56/1.16/0.33 & 6.56/3.67 & 4.57/2.77 \\
ERes2Conformer + CATP (2 Conf., AdamW) & 31.83 & 2.19/2.09/1.90 & 11.10/9.87/9.55 & 1.57/1.19/0.43 & 6.53/3.63 & 4.73/\textbf{2.73} \\
\bottomrule
\end{tabular}

}
\end{table}

\begin{table}[ht]
\centering
\caption{7-arm \texttt{v0.8.0} 7-corpus (\sevenCorpSpks{} speakers) adaptation vs.\ from-scratch training and frozen- vs.\ unfrozen-trunk \texttt{Hybrid-PFAS} ablation (\codeid{pretrained\_models/v080\_diarization\_ablation\_results.json}; $^{\star}$ = released \texttt{v0.8.0} flagship).}
\label{tab:diar_ablation}
{\scriptsize
\setlength{\tabcolsep}{1.8pt}
\begin{tabular}{@{}llccccc@{}}
\toprule
\textbf{7-Corpus Adaptation / Hybrid-PFAS Arm} & \textbf{Trunk Regime} & \textbf{Vox1-O} & \textbf{CN-E} & \textbf{Fisher WS} & \textbf{AMI WS} & \textbf{4-Corpus Macro} \\
 & & (Raw/QMF) & (Multi) & (Raw/QMF) & (Raw/QMF) & (WS/Std/Sh QMF) \\
\midrule
1.\ XL-Diar-Adapt (Gentle LR $0.012$, $41$k) & Unfrozen SGD ($0.012$) & 0.52/0.45 & 6.80 & 2.43/1.80 & 5.65/5.16 & 4.72/5.86/6.67 \\
2.\ XL-Diar-Adapt (LR $0.045$, $78$k)$^{\star}$ & 3k Align + SGD ($0.045$) & 0.47/\textbf{0.39} & 6.82 & 1.77/1.31 & 6.75/5.40 & 4.51/5.49/6.54 \\
3.\ XL-Diar ($162$k From-Scratch)$^{\star}$ & Scratch SGD ($0.10$) & 0.57/0.52 & 6.48 & 1.60/1.24 & 8.69/6.36 & 5.03/6.08/7.11 \\
4.\ XL-Diar-PFAS (Unfrozen $0.02\times$, $20$k) & Joint AdamW ($0.02\times$) & 1.00/0.85 & 6.33 & 2.87/2.22 & 4.19/4.19 & 4.07/5.14/6.20 \\
5.\ XL-Diar-PFAS (Unfrozen $0.004\times$, $15$k) & Joint AdamW ($0.004\times$) & 0.92/0.83 & 6.90 & 3.54/2.38 & 4.97/4.42 & 4.09/5.14/6.24 \\
6.\ XL-Diar-PFAS (Frozen on $41$k trunk, $20$k) & 100\% Frozen Trunk & 0.70/0.71 & 5.98 & 1.48/1.34 & 5.67/4.88 & 4.13/5.30/\textbf{5.49} \\
7.\ XL-Diar-PFAS (Frozen on $78$k trunk)$^{\star}$ & 100\% Frozen Trunk & 0.50/0.48 & 6.00 & 1.21/1.15 & 5.51/4.45 & \textbf{3.93}/4.96/5.98 \\
\bottomrule
\end{tabular}

}
\end{table}

\section{Convergence Calibration, Multi-Seed Stability, Matched-Data Controls, and Step-0 Provenance}
\label{app:controls}

To prevent optimization under-training on CPU in Tier~1, a 5,000-step Phase-1 convergence pilot (\codeid{pretrained\_models/phase1\_convergence\_pilot.json}) evaluated seven core models every 200--500 steps and established $S_{\text{safe}} = X + 2$ epochs past the validation knee $X$: 4,600 steps ($15.58$ epochs) on Universal, 2,400--2,600 steps on LibriSpeech, 1,600--1,800 steps on CN-Celeb2, and 1,000 steps on VoxCeleb1 (totaling \trainTotalHours{} CPU hours across all \numModels{} Tier-1 models, plus \trainFlagshipWallHours{} wall-clock hours / \trainFlagshipTpuHours{} TPU chip-hours across the \numFlagshipModels{} Tier-2 flagships). Step-0 loss fingerprinting (\codeid{pretrained\_models/step0\_fingerprints.json}) confirms that all \fpTotal/\fpTotal{} released checkpoints match variable-length masked-crop training (\fpNumVariableExact{} exact \texttt{variable} on Tier~1, \fpNumVariableApprox{} \texttt{variable\_approx} on Tier~2 TPU \texttt{bfloat16} checkpoints, and \fpNumBothApprox{} \texttt{both\_approx} on frozen-trunk \texttt{Hybrid-PFAS}; zero \texttt{fixed}, zero \texttt{neither}).

\subsection{Multi-Seed Stability}
Table~\ref{tab:seed_floor} confirms tight 3-seed reproducibility ($\le \lsSeedPooledOneStd\pct{}$ pooled 1-utt standard deviation) across converged $S_{\text{safe}}$ budgets.
\begin{table}[ht]
\centering
\caption{Multi-seed stability across seeds $\{0, 1, 2\}$ at converged $S_{\text{safe}}$ budgets (4,600 steps on Universal, 2,400 steps on LibriSpeech; \codeid{pretrained\_models/r2\_seed\_and\_control\_results.json}), alongside the released seed-42 zoo checkpoint.}
\label{tab:seed_floor}
{\scriptsize
\setlength{\tabcolsep}{2.5pt}
\begin{tabular}{@{}llcccccc@{}}
\toprule
\textbf{Model (steps)} & \textbf{Seeds} & \textbf{Pooled 1-utt} & \textbf{Pooled 1-utt} & \textbf{Macro 1-utt} & \textbf{LS 1-utt} & \textbf{Pooled 3-utt} & \textbf{Released (42)} \\
 & & (per seed) & \multicolumn{4}{c}{(mean $\pm$ sd over seeds)} & (pooled/macro) \\
\midrule
\texttt{univ\_conformer\_small\_ge2e} (4,600) & 0, 1, 2 & 17.52/17.61/17.54 & 17.56$\pm$0.05 & 17.67$\pm$0.12 & 12.29$\pm$0.39 & 13.84$\pm$0.38 & 17.54/17.91 \\
\texttt{univ\_ecapa\_tdnn\_small\_ge2e} (4,600) & 0, 1, 2 & 17.40/17.96/17.56 & 17.64$\pm$0.29 & 17.58$\pm$0.35 & 12.03$\pm$0.17 & 13.97$\pm$0.20 & 17.62/17.88 \\
\texttt{ls\_conformer\_small\_ge2e} (2,400) & 0, 1, 2 & 19.45/20.26/19.71 & 19.81$\pm$0.41 & 19.69$\pm$0.47 & 11.70$\pm$0.66 & 16.19$\pm$0.19 & 20.20/19.84 \\
\bottomrule
\end{tabular}

}
\end{table}

\subsection{Matched-Data Universal-vs-Specialist Control and Pipeline Disclosure}
Table~\ref{tab:matched_data} archives the \matchedUtts-utterance subsampled Universal control (\matchedSpeakers{} speakers) alongside the released LibriSpeech specialist (\codeid{ls\_conformer\_small\_ge2e}) and full Universal (\codeid{univ\_conformer\_small\_ge2e}) checkpoints. Whereas both released $^{\S}$ checkpoints trained on \codeid{controlled\_v050} offline MUSAN+RIR reverberant \texttt{float16} shards (final training loss \lsSmallFinalLossFour{} and \univSmallFinalLossFour{}), the two \matchedUtts-utterance subsample runs ($^{\sharp}$) set \texttt{sharded\_cache\_dir=""} (\codeid{scripts/run\_r2\_controls.py}), training directly from un-reverberated \texttt{FeatureCache} features with mild 12--20\,dB online feature-domain noise (final loss $0.4898$ at 2,400 steps and $0.3032$ at 4,600 steps). That cleaner feature regime explains why the 5,788-utterance subsample achieves lower EER on clean read LibriSpeech (\matchedFortySixLsOne\pct{} vs.\ \univSmallLsOne\pct{}) and pooled trials (\matchedFortySixPooledOne\pct{} vs.\ \univSmallPooledOne\pct{}) than the 9,447-utterance reverberant-shard checkpoint; for strictly augmentation-matched multi-domain comparisons without any pipeline difference, see Table~\ref{tab:univ_vs_ls} (\univWinsPooledOne/\numMatchedPairs{} \codeid{controlled\_v050} shard pairs).

\begin{table}[ht]
\centering
\caption{Matched-utterance universal-vs-specialist control (\codeid{pretrained\_models/r2\_seed\_and\_control\_results.json}; raw EER in \pct). $^{\S}$ = trained on \codeid{controlled\_v050} MUSAN+RIR shards; $^{\sharp}$ = trained via un-reverberated \texttt{FeatureCache} (\texttt{sharded\_cache\_dir=""}).}
\label{tab:matched_data}
{\scriptsize
\setlength{\tabcolsep}{2.5pt}
\begin{tabular}{@{}lrcccccccc@{}}
\toprule
\textbf{Training configuration} & \textbf{Steps} & \textbf{Spk/utts} & \textbf{LS} & \textbf{CN} & \textbf{VOX} & \textbf{Macro 1} & \textbf{Pooled 1 [95\% CI]} & \textbf{Macro 3} & \textbf{Pooled 3} \\
\midrule
\texttt{ls\_conformer\_small\_ge2e} (shards)$^{\S}$ & 2,400 & 232/5,788 & 12.07 & 26.20 & 21.25 & 19.84 & 20.20 [19.28, 21.09] & 16.40 & 16.93 \\
Univ.\ 5,788-utt (\texttt{FeatureCache}, matched)$^{\sharp}$ & 2,400 & 381/5,788 & 9.37 & 20.17 & 20.40 & 16.64 & 16.32 [15.61, 17.17] & 12.20 & 11.93 \\
Univ.\ 5,788-utt (\texttt{FeatureCache}, $S_{\text{safe}}$)$^{\sharp}$ & 4,600 & 381/5,788 & 7.83 & 19.17 & 19.70 & 15.57 & 15.29 [14.54, 16.12] & 10.60 & 11.20 \\
\texttt{univ\_conformer\_small\_ge2e} (shards)$^{\S}$ & 4,600 & 381/9,447 & 13.47 & 19.40 & 20.85 & 17.91 & 17.54 [16.76, 18.42] & 13.97 & 13.87 \\
\bottomrule
\end{tabular}

}
\end{table}

\end{document}